%% file: main.tex
\documentclass[11pt,a4paper]{article}
\pdfoutput=1
\usepackage[margin=1in]{geometry}
\usepackage[ascii]{inputenc}
\usepackage{mathtools}
\usepackage[dvipsnames,svgnames]{xcolor}
\usepackage[bookmarksnumbered,linktocpage,hypertexnames=false,colorlinks=true,linkcolor=NavyBlue,urlcolor=NavyBlue,citecolor=ForestGreen,anchorcolor=green,breaklinks=true,pagebackref=true,pdfusetitle]{hyperref}
\usepackage{bbm,amsmath,amssymb,amsthm,amsfonts,graphicx,tikz,caption,mleftright,setspace,tocloft,enumitem,array,longfbox,authblk}
\usepackage[T1]{fontenc}
\usepackage[english]{babel}
\usepackage{textcomp}
\usepackage[capitalize,nameinlink]{cleveref}
\newcommand{\N}{\mathbb{N}}
\newcommand{\R}{\mathbb{R}}
\newcommand{\C}{\mathbb{C}}
\newcommand{\Id}{\textnormal{Id}}
\NewDocumentCommand\xDeclarePairedDelimiter{mmm}{\NewDocumentCommand#1{som}{\IfNoValueTF{##2}{\IfBooleanTF{##1}{\mleft#2##3\mright#3}{#2##3#3}}{\mathopen{##2#2}##3\mathclose{##2#3}}}}
\xDeclarePairedDelimiter{\paren}{\lparen}{\rparen}
\xDeclarePairedDelimiter{\abs}{\lvert}{\rvert}
\xDeclarePairedDelimiter{\norm}{\lVert}{\rVert}
\xDeclarePairedDelimiter{\bkt}{\lbrack}{\rbrack}
\xDeclarePairedDelimiter{\set}{\lbrace}{\rbrace}
\DeclareMathOperator*{\E}{\mathbb{E}}
\DeclareMathOperator{\sgn}{sgn}
\let\sign\sgn
\DeclareMathOperator{\bigO}{{O}}
\newtheorem{proposition}{Proposition}[section]
\newtheorem{lemma}[proposition]{Lemma}\AddToHook{env/lemma/begin}{\crefalias{proposition}{lemma}}
\newtheorem{remark}[proposition]{Remark}\AddToHook{env/remark/begin}{\crefalias{proposition}{remark}}
\newtheorem{corollary}[proposition]{Corollary}\AddToHook{env/corollary/begin}{\crefalias{proposition}{corollary}}
\newtheorem{theorem}[proposition]{Theorem}\AddToHook{env/theorem/begin}{\crefalias{proposition}{theorem}}
\theoremstyle{definition}
\newtheorem{definition}[proposition]{Definition}\AddToHook{env/definition/begin}{\crefalias{proposition}{definition}}
\numberwithin{equation}{section}
\newcommand{\sampledollar}[1]{\leftarrow\!\!\vcenter{\hbox{$\textnormal{\fontsize{0.7em}{0}\selectfont \$}$}}\!\;}
\newcommand{\sample}{\mathrel{\mathchoice{\sampledollar\displaystyle}{\sampledollar\textstyle}{\sampledollar\scriptstyle}{\sampledollar\scriptscriptstyle}}}
\newcommand{\inputsetalice}{\mathcal{X}}
\newcommand{\inputsetbob}{\mathcal{Y}}
\newcommand{\outputsetalice}{\mathcal{A}}
\newcommand{\outputsetbob}{\mathcal{B}}
\newcommand{\distributionquestions}{\pi}
\newcommand{\verificationfunction}{V}
\newcommand{\nonlocalgame}{\mathcal{G}}
\newcommand{\questionalice}{x}
\newcommand{\questionbob}{y}
\newcommand{\answeralice}{a}
\newcommand{\answerbob}{b}
\newcommand{\gamevalue}[2]{\omega\paren*{#1, #2}}
\newcommand{\quantumvalue}[1]{\omega_q\paren*{#1}}
\newcommand{\strategy}{S}
\newcommand{\povmalice}{M}
\newcommand{\povmbob}{N}
\newcommand{\distributionsampling}{\tau}
\newcommand{\functionsampling}{s}
\newcommand{\samplespace}{\Omega}
\newcommand{\inputsetsampling}{\Gamma}
\newcommand{\sampbqp}{\mathsf{SampBQP}}
\newcommand{\spectralgap}{\Delta}
\newcommand{\eigenvalue}{e}
\newcommand{\poly}{\mathsf{poly}}
\newcommand{\tracedistance}{\mathsf{TD}}
\newcommand{\totalvariationdistance}{\mathsf{TD}}
\newcommand{\verifier}{\mathcal{V}}
\newcommand{\prover}{\mathcal{P}}
\newcommand{\RV}{\mathsf}
\newcommand{\ot}{\otimes}
\newcommand{\thresholdprobability}{p_\mathrm{T}}
\usepackage{physics,quantikz}

\title{Nonlocal Sampling Games and \texorpdfstring{\\}{} Classical Verification of Quantum Sampling}
\date{}

\begin{document}
\author[1,3]{Alexander Kulpe\thanks{\url{alexander.kulpe@rub.de}}}
\author[2]{Giulio Malavolta\thanks{\url{giulio.malavolta@unibocconi.it}}}
\author[1]{Simon Schmidt\thanks{\url{s.schmidt@rub.de}}}
\author[3]{Michael Walter\thanks{\url{michael.walter@lmu.de}}}
\affil[1]{Ruhr University Bochum}
\affil[2]{Bocconi University}
\affil[3]{LMU Munich \& MCQST}
\maketitle
\begin{abstract}
We introduce and study \emph{nonlocal sampling games}, a variant of nonlocal games in which a classical verifier extracts a sample from a target distribution, rather than only an accept/reject bit.
We define \emph{sampling self-tests}, which certify that every sufficiently successful strategy induces an output distribution close in total variation distance to a prescribed target distribution.

Our main result is a universal sampling self-test for all efficiently samplable quantum distributions:
Every sampling problem in $\mathsf{SampBQP}$ admits a nonlocal sampling game such that strategies whose winning probability is at least a prescribed threshold produce samples close to the desired distribution.
Our framework captures both (information-theoretic) quantum strategies and (computational) single-prover strategies, allowing a unified analysis for both settings.
As a result, we obtain new classical verification protocols for $\mathsf{SampBQP}$ from potentially weaker computational assumptions than previously known.

As a contribution of independent interest, we provide a Gowers--Hatami theorem for approximate group representations with a simple direct proof that is fully \emph{effective}:
If an approximate group representation arises from an efficient strategy and the uniform superposition over the group can be prepared efficiently, we construct an \emph{efficient} isometry under which the approximate representation is close to an exact representation of the same group.
\end{abstract}
\tableofcontents
\input{intro}
\input{Preliminaries}
\input{sampling-game}
\input{interactive-protocol}
\input{hamiltonian-sampling-game}
\input{cvqc-sampling}

\section*{AI Statement}
OpenAI ChatGPT-6 Astra was used for proofreading.

\section*{Acknowledgments}
AK, GM, SS and MW acknowledge support by the Deutsche Forschungsgemeinschaft (DFG, German Research Foundation) under Germany's Excellence Strategy - EXC 2092 CASA - 390781972.
AK and MW acknowledge support by the Deutsche Forschungsgemeinschaft (DFG, German Research Foundation) under Germany's Excellence Strategy~--~EXC-2111~--~390814868.
GM acknowledges support by the European Union (ERC Grant ObfusQation, 101077455).
MW acknowledges support by the European Union (ERC Grant SYMOPTIC, 101040907), by the Deutsche Forschungsgemeinschaft (DFG, German Research Foundation, 556164098), by the German Federal Ministry of Research, Technology and Space (QuSol, 13N17173), and by the Klaus Tschira Foundation.

\bibliographystyle{alpha}
\bibliography{references}
\input{GH}
\end{document}

%% file: intro.tex
\section{Introduction}

Nonlocal games are a fundamental model for studying correlations generated by spatially separated systems~\cite{bell1964einstein,chsh1969proposed,cleve2004consequences}.
A classical referee samples questions, sends one question to each prover, receives answers, and decides whether they win.
The provers may agree on a strategy beforehand, but they are not allowed to communicate during the execution of the game.
One can consider classical provers, and we refer to the maximal success probability over all classical strategies as the \emph{classical value} of the game.
On the other hand, if the provers are allowed to share entanglement and can perform quantum operations, then the supremum of the success probabilities over all such strategies is the \emph{quantum value} of the game.

Nonlocal games are a central object in quantum information theory, as they give an operational language for Bell nonlocality, entanglement, and measurement incompatibility~\cite{brunner2014bell,scarani2019bell}.
They are at the foundation of a number of central results in the theory of quantum information, computer science and physics.
More recently, they have also gained an important role in cryptography and complexity theory: They underlie device-independent randomness generation~\cite{pironio2010random,vazirani2012certifiable}, delegated quantum computation and classical verification of quantum devices~\cite{reichardt2013classical,mckague2013interactive}, multi-prover interactive proofs~\cite{benor1988multi,babai1991non,ito2012multi,ji2020mip}, to mention a few.
In these settings, the verifier treats the provers as adversarial devices and seeks guarantees that hold against arbitrary strategies.

Through the lens of complexity theory, nonlocal games can also be viewed as verifiers for languages, in analogy with multi-prover interactive proofs~\cite{benor1988multi,babai1991non,cleve2004consequences}.
A family of nonlocal games \((\mathcal G_x)_{x \in \set{0,1}^*}\), specified by a uniform polynomial-time classical verifier, decides a language \(\mathcal L\) if, for every \(x \in \mathcal L\), there exists a quantum strategy that is accepted with probability at least \(2/3\), whereas, for every \(x \notin \mathcal L\), every quantum strategy is accepted with probability at most \(1/3\).
In this context, it is natural to ask:
How does the complexity of nonlocal games change when we consider \emph{search}, or more generally \emph{sampling}, rather than \emph{decision} problems?
For sampling, verifying that an output is valid is not enough: one must certify that the outputs follow the prescribed distribution, a guarantee that standard search-to-decision reductions do not by themselves provide.

Indeed, similar considerations motivated Aaronson and Arkhipov \cite{aaronson2013bosonsampling} to define the class $\mathsf{SampBQP}$, which consists of families of distributions that can be sampled approximately by measuring the output state of polynomial-size quantum circuits.
For instance, recent experiments to demonstrate quantum advantage relate to such a class; they are naturally captured by sampling rather than decision problems~\cite{arute2019quantum,zhong2020quantum,bouland2019complexity}.

Motivated by the above discussion, we consider a new class of nonlocal games, where the output of the verifier is potentially longer than a single bit:
In a \emph{nonlocal sampling game}, the verifier still interacts classically with non-communicating provers and still uses tests to decide whether to trust the interaction.
However, its output is a sample extracted from the transcript. Soundness requires that this extracted distribution be close, in total variation distance, to some target distribution.

While nonlocal sampling games have been implicitly considered in a number of works in the literature, to the best of our knowledge, no prior work studies such games as objects of interest in their own right.
The objective of this work is to place nonlocal sampling games on firm theoretical footing, understand which distributions admit sampling self-tests, and explore their connection with cryptographic protocols.

\subsection{Our Results}\label{sec:results}

In this work, we study \emph{nonlocal sampling games}: nonlocal games equipped with a scoring function that assigns a score in \([0,1]\) to each question-answer tuple, a designated set of sampling question pairs, and a sampling rule that maps the questions and answers to an output whenever a sampling question pair is selected.
The expected score of a strategy is the expectation of this score over the questions and answers.
We introduce the notion of a \emph{sampling self-test} to express certification of the resulting output distribution.
A sampling self-test guarantees that every strategy whose expected score is at least a prescribed threshold induces, conditioned on a sampling question pair, an output distribution close to the target distribution in total variation distance.
Sampling self-testing focuses on certifying an output distribution, rather than the underlying state and measurements.

We show how sampling self-tests can be turned into interactive sampling protocols through sequential repetition.
The joint distribution of the acceptance decision and output is close to that generated by an ideal experiment that preserves the acceptance probability and draws a fresh target sample upon acceptance.
This gives a general recipe to turn a one-shot sampling self-test into an interactive sampling protocol with small completeness and soundness error.
As our main technical result, we show a universal theorem for sampling self-testing:
Any distribution that admits an efficient quantum sampler admits a sampling self-test.

More formally, we consider the Feynman--Kitaev Hamiltonian~\cite{kitaev2002classical} induced by a given quantum circuit and we construct a nonlocal game that is a sampling self-test for the distribution obtained by measuring the designated output qubits of its ground state.
This game combines different subtests from the literature on nonlocal games \cite{grilo2017simple,metger2024succinct} and satisfies the following robustness property:
Any strategy which is close to optimal in the full game must result in a sample whose distribution is $\varepsilon$-close to the one obtained by measuring the output state of the quantum circuit, for any inverse-polynomial $\varepsilon$.
We refer to this game as the \emph{Hamiltonian Sampling Game}, and we can summarize our main result as follows.
\begin{theorem}[Informal]
    The Hamiltonian Sampling Game is a sampling self-test.
\end{theorem}
To establish that the game is a sampling self-test, our analysis constructs an \emph{extractor} that, given a sufficiently successful strategy, produces an approximate ground state of the Hamiltonian; measuring this state in the computational basis yields a distribution close in total variation distance to the output distribution of the Sampling Test.
Moreover, the extraction is efficient given coherent oracle access to the provers, as in \cite{broadbent2025classical}, and therefore runs in polynomial time when these oracle operations have polynomial-time implementations.
In cryptographic terms, this gives a proof-of-quantum-knowledge interpretation of our result:
a sufficiently successful strategy allows efficient extraction of a state close to the ground state.

In relation to the above discussion, we provide an effective generalization of the Gowers--Hatami \cite{gowers2017inverse} theorem for approximate representations.
In short, \cite{gowers2017inverse} show that, for any $\varepsilon$-approximate representation $f$ of a group $G$ there exists an exact representation $\pi$, up to isometry, that is $\varepsilon$-close to $f$ (for an appropriate norm).
Known proofs give explicit constructions of this isometry \cite{vidicknotes}, and efficient implementations are known in special cases \cite{vidick2021classical,broadbent2025classical}.
As an additional technical contribution, we present a simple \emph{effective} proof:
the isometry can be implemented efficiently provided this is the case for the approximate representation~$f$ and a uniform superposition over all group elements can be prepared efficiently.

\begin{theorem}[Informal]
Let $f$ be an approximate representation of a finite group $G$.
Then, there exists an exact representation $R$ of $G$ and an isometry~$V$ such that for every~$g\in G$,
\begin{align*}
f(g) \approx V^\dagger R(g)V
\end{align*}
in the relevant state-dependent norm.
Moreover, if the controlled approximate representation can be implemented efficiently and the uniform superposition over all group elements can be prepared efficiently, then $V$ can be implemented efficiently.
\end{theorem}

It is not hard to see why the above theorem can be useful for extraction:
Given that the verifier is only interacting with the provers through a series of tests, there is always a small chance that a cheating prover will not get caught.
In other words, one can only certify that the prover is honest, up to a small (but non-zero) error.
Then, the above result allows us to ``round'' an almost-honest strategy into a perfectly honest one, thereby enabling extraction.
Given that the isometry~$V$ is part of the rounded strategy, it is crucial that~$V$ is efficient.

Next, we discuss the consequences of our main theorem for cryptographic protocols.
In the information-theoretic setting, we immediately obtain a two-prover protocol with a classical verifier for \(\mathsf{SampBQP}\).

\begin{theorem}[Informal]
    There exists a 2-prover interactive protocol for \(\mathsf{SampBQP}\).
\end{theorem}

We also consider the \emph{single-prover} setting, where soundness relies on computational assumptions.
To encompass this setting, we define the notion of strongly $\mu$-signaling strategies, which capture as a special case single-prover strategies resulting from cryptographically ``compiled'' nonlocal strategies.
Thus, our framework unifies the analysis of the computational and information-theoretic protocols, which we view as a contribution of independent interest.

Known cryptographic compilers rely on computational assumptions, specifically the existence of oblivious state preparation (OSP)~\cite{bartusek2025power} or trapdoor claw-free functions (TCFs)~\cite{brakerski2021cryptographic}.
As a corollary, we obtain a single-prover classical verification protocol for \(\mathsf{SampBQP}\) from the same assumptions.

\begin{theorem}[Informal]
    Assuming the existence of OSPs or TCFs, there exists a single-prover interactive protocol for \(\mathsf{SampBQP}\).
\end{theorem}

This improves on the work of \cite{chung2022constant}, which constructs such a protocol assuming the hardness of the learning with errors (LWE) problem.
On the other hand, OSP/TCFs are known from a wider range of assumptions, such as cryptographic group actions \cite{alamati2022candidate} or the lattice isomorphism problem \cite{branco2025fully}.
Moreover, as discussed above, the protocol has an efficient extractor against efficient provers, which could plausibly be used as a building block for proofs of quantum knowledge in the framework of compiled nonlocal games \cite{broadbent2025classical}.

\subsection{Relation to Self-Testing}

Sampling self-tests are closely related to ordinary self-testing, but they certify a different object.
In a robust self-test \cite{MY}, near-optimal quantum strategies certify that the provers' shared state and measurements are close, up to local isometries, to an ideal state and ideal measurements.
This is a structural statement about the provers' state.
In contrast, in a sampling self-test, the certified object is the verifier's output distribution:
The conclusion is that a sample extracted from the interaction is statistically close to the target distribution.

Notice that, when restricted to ordinary quantum strategies, this is a \emph{weaker} guarantee:
If a nonlocal game is a self-test, then any optimal quantum strategy of the nonlocal game is equivalent to a reference optimal strategy, up to local isometry.
This implies that any optimal quantum strategy produces the same correlation.
Therefore, any robust self-test also gives a sampling self-test against ordinary quantum strategies (for a fixed sampling rule, with possible loss from conditioning on sampling question pairs).
There are nonlocal games with a unique optimal quantum correlation, but inequivalent optimal strategies, for example in \cite{tavakoli2021mutually}.
Thus, certifying the correlation does not necessarily certify the underlying state and measurements.

Operationally, sampling self-tests do not have to arise from state and measurement self-tests.
For instance, one can imagine games consisting of multiple subgames where one subgame corresponds to sampling.
Then the result is a sampling self-test for an output distribution different from those of the individual subgames.

We also mention that our results can be viewed through the lens of robust self-testing, as a new \emph{distributional self-testing theorem}:
Every efficiently samplable quantum distribution admits a nonlocal game that self-tests the distribution itself, i.e., every near-optimal quantum strategy yields a sample distribution close in total variation distance to the target distribution.

\subsection{Other Related and Concurrent Work}

Our approach is inspired by, and shares similarities with, the verification protocol from \cite{chung2022constant}.
For instance, the circuit-to-Hamiltonian reduction and the cut-and-choose procedure are common to both approaches.
Yet, there are subtle but important differences:
The starting point of \cite{chung2022constant} is a \emph{single-prover} protocol where the verifier is allowed to receive and measure single-qubit states, which is later compiled to a fully classical verifier using Mahadev's measurement protocol \cite{mahadev2018classical}.
In contrast, we start from an information-theoretic two-prover game with a fully classical verifier, which is then compiled into a single-prover protocol using the \cite{kalai2023quantum} compiler.
For the informed reader, the \cite{chung2022constant} verification protocol can be thought of as the sampling analogue of Mahadev's verification protocol \cite{mahadev2018classical}, whereas our approach follows the compiled nonlocal games framework of \cite{natarajan2023bounding}.

Besides establishing the existence of an information-theoretic two-prover protocol, which is a meaningful model on its own, a concrete advantage of our approach is that the cryptographic compilation protocol from \cite{kalai2023quantum} can be instantiated from potentially weaker cryptographic assumptions \cite{bacho2025compiled,bartusek2025power}, which is what allows us to obtain the new cryptographic implications mentioned in \cref{sec:results}.
We also mention that, on the flip side, \cite{chung2022constant} results in a protocol with a better round complexity (constant rounds vs growing with the size of the Hamiltonian).
Another approach could be to extend \cite{zhang:LIPIcs.ITCS.2025.96} to sampling.

Concurrent work by Kalai et al.\ establishes classical verification of quantum sampling with \emph{negligible} computational soundness error instead of inverse-polynomial error under the LWE assumption \cite{kalai2026entire}, improving upon the polynomial soundness error of \cite{chung2022constant}.
Instead of using a cut-and-choose approach, the single computationally bounded prover commits to a history state that can be tested sequentially and non-destructively, allowing repeated verification of the same committed state.

\subsection{Technical Outline}

Let us make the notion of nonlocal sampling games more formal.
Like a regular nonlocal game, the interaction involves two provers (Alice and Bob) and a classical verifier.
The verifier samples questions $(x,y) \sim \pi$, sends $x$ to Alice and $y$ to Bob, and receives answers $(a,b)$.
The game specifies a scoring function \(V(a,b \mid x, y) \in [0,1]\), which determines the score assigned by the verifier.
For a strategy \(\strategy\), its expected score is 
\[
    \E_{\substack{(x,y) \sim \pi \\ (a,b) \sim \strategy(\cdot \mid x,y)}} V(a,b \mid x,y).
\]
Here $(a,b)\sim S(\cdot\mid x,y)$ denotes sampling the answers $(a,b)$ from the distribution determined by the strategy $S$ and conditioned on questions $(x,y)$.
For a nonlocal game \(\nonlocalgame\) and a strategy \(\strategy\), let \(\omega(\nonlocalgame, \strategy)\) denote the strategy's expected score.
The game is additionally equipped with a \emph{sampling rule} $s(a,b,x,y)$ that outputs a sample from the transcript.
The goal is to certify that the distribution of this extracted sample is close to a prescribed target distribution $\tau$.

\paragraph{Sampling Self-Tests.}
Fix a target expected-score threshold \(\thresholdprobability\) close to the quantum value \(\omega_q(\mathcal G)\) and a set \(\Gamma\) of sampling question pairs with \(\pi(\Gamma) > 0\).
We call rounds with \((x,y) \in \Gamma\) \emph{sampling rounds}.
More precisely, we say that a nonlocal sampling game is a \emph{sampling self-test} for a target distribution $\tau$ if, for any strategy $S$ with expected score $ \omega(\nonlocalgame, \strategy) \geq \thresholdprobability - \varepsilon$, the induced distribution
\[
    \tau_S(z)
    =
    \Pr_{\substack{(x,y)\sim \pi\\
                   (a,b)\sim S(\cdot\mid x,y)}}
    \left[
        s(a,b,x,y)=z
        \,\middle|\,
        (x,y) \in \Gamma
    \right]
\]
is $\delta(\varepsilon)$-close to $\tau$ in TV-distance.
See \cref{def:sampling-self-test} for the precise definition.
Just like for regular nonlocal games, it is good to keep in mind that a sampling game may be a union of subgames:
Some subgames enforce algebraic or measurement structure, while another subgame performs the actual sampling.
A lower bound on the overall expected score, together with upper bounds on the expected scores in the other subgames, gives a lower bound for each relevant subgame.
See \cref{lem:global-to-local} for the precise statement.

\paragraph{Sequential Composition.}
A single-round sampling self-test guarantees that a strategy with sufficiently high expected score produces a sample close to the target distribution.
To make use of this guarantee in practice, we convert a one-round sampling self-test into an interactive sampling protocol for a distribution $\tau$ by sequential repetition.
The verifier plays the game $N$ times, sampling a fresh question pair independently in every round.
The players may retain quantum memory and each player may adapt its operations to its own previous questions and answers.
The verifier records all transcripts and the scores obtained in each round, and then proceeds as follows:
\begin{enumerate}
    \item Abort if there were not enough sampling rounds;
    \item Abort if the total score is below the prescribed acceptance threshold;
    \item Otherwise, choose uniformly at random one of the sampling rounds and output the sampling rule applied to that round's transcript.
\end{enumerate}
The first abort condition guarantees that the final choice is made from a large set of sampling rounds.
Since the verifier's questions are independent across rounds, a standard Chernoff bound controls the probability that this condition fails for the honest strategy.
The second condition tests whether the players accumulated a total score sufficiently high to justify invoking the single-round sampling guarantee (recall that $\tau_S$ and $\tau$ are statistically close only if we are promised that the strategy $S$ has expected score at least $\thresholdprobability - \varepsilon$).

The subtlety is that dishonest players need not use independent strategies in the different repetitions.
To analyze our protocol, consider the complete transcript before a round~$j$.
Conditioned on this history, Alice and Bob's actions in round~$j$ define a strategy~$S$.
Inspired by \cite{reichardt2013classical}, we call round $j$ \emph{good} if its conditional expected score, given the preceding history, is at least $\thresholdprobability-\varepsilon$ and \emph{bad} otherwise.
There are then two possibilities: If the number of bad rounds is small relative to the number of sampling rounds, a uniformly chosen sampling round is also good with high probability, in which case we can appeal to the statistical guarantee of our single-round game.
On the other hand, if a sufficiently large fraction of rounds is bad, then the sum of the conditional expected scores lies below the acceptance threshold.
In more detail, let
\[
    \RV M_t=\sum_{j=1}^t (\RV W_j-q_j)
\]
where $\RV W_j \in [0,1]$ is the random variable denoting the score in round \(j\) and $q_j$ is the conditional expected score in round \(j\) conditioned on the preceding history. The process $(\RV M_t)_{t=0}^N$ is a martingale: Even though the strategy may be
adaptive, each increment has conditional expectation zero and absolute value
at most one. Azuma's inequality bounds the probability that the
observed total score exceeds the sum of the conditional expected scores
by the amount needed for the verifier to accept.
Since acceptance can itself bias the selected sample, we also use the conditioning argument in \cref{lem:technical-lemma-2}.
Together, these arguments establish soundness for the joint acceptance decision and output, compared with an ideal experiment that preserves the acceptance decision and draws a fresh sample from \(\tau\) upon acceptance.

\paragraph{The Hamiltonian Sampling Game.}
Once the framework is in place, a natural question to ask is:
Which distributions are certifiable by a nonlocal sampling game?
We show that every distribution efficiently samplable by a quantum algorithm (i.e., in $\mathsf{SampBQP}$) admits a nonlocal sampling self-test.
The natural approach in this context is to start with a quantum circuit $C$ whose output distribution is the desired distribution.
The circuit-to-Hamiltonian construction used in \cite{chung2022constant} turns $C$ (padded with sufficiently many identity gates) into a local $XZ$-Hamiltonian
\[
    H=\sum_{\ell=1}^m \gamma_\ell H_\ell
\]
whose unique ground state is the history state of $C$ and whose spectral gap, after rescaling, is at least $3/4$.
Measuring the designated output qubits of the ground state in the computational basis gives a distribution close to the output distribution of $C$.  Thus, our task reduces to certifying both that the players possess a low-energy state of $H$ and that the measurement used to produce the sample is the computational-basis measurement of that same state.

To design this game, we combine the Energy Test of \cite{grilo2017simple} with the Pauli Braiding Test and Mixed-vs-Pure Basis Test used in \cite{metger2024succinct}, and add a Sampling Test.
We recall the three existing tests and describe the additional Sampling Test below, each played with some probability:
\begin{itemize}
\item (Pauli Braiding Test)
The verifier first samples $a,b\in\{0,1\}^n$ uniformly.
If $a\cdot b=0$, the verifier asks Alice for the outcomes of the two commuting observables corresponding to
$Z(a)$ and $X(b)$, and asks Bob to perform either his full $Z$-basis or his full $X$-basis measurement.
If $a\cdot b=1$, the verifier embeds the observables $Z(a)$ and $X(b)$ in the well-known Magic Square game.

Passing this subgame with high probability forces Bob's $X$- and $Z$-observables to approximately satisfy the Weyl--Heisenberg commutation relations.
In a sense, this forces Bob to perform his measurements honestly.

\item (Mixed-vs-Pure Basis Test)
The verifier samples a basis $W\in\{X,Z\}$, a Hamiltonian term $H_\ell$, and a control bit.
If the control bit is zero, both players receive the pure-basis question $W$ and the verifier checks equality of their reported outcome strings.
If the control bit is one, Alice receives $W$, Bob receives the mixed-basis question $H_\ell\in\{I,X,Z\}^n$, and the verifier checks
that their answers agree at every coordinate $i$ for which $(H_\ell)_i=W$.

This test links Bob's measurement for a Hamiltonian term to the pure $X$- and $Z$-measure\-ments certified by Pauli Braiding.

\item (Energy Test) The verifier samples $\ell\in[m]$ uniformly, sends $\mathrm{Teleport}$ to Alice and $H_\ell$ to Bob.
Alice returns two strings $u_x,u_z\in\{0,1\}^n$, interpreted as the Pauli keys produced by teleporting an $n$-qubit state to Bob.  Bob returns the outcome string $v\in\{0,1\}^n$ obtained from his $H_\ell$ measurement.
The verifier corrects Bob's outcomes using Alice's teleportation keys.
The verifier computes
\[
    \chi_\ell
    =(-1)^{
       \bigoplus_{i:(H_\ell)_i=Z}(v_i\oplus(u_x)_i)
       \oplus
       \bigoplus_{i:(H_\ell)_i=X}(v_i\oplus(u_z)_i)}
    \in\{\pm1\}
\]
and assigns the score
\[
    1-
    \frac{|\gamma_\ell|}{2\max_j|\gamma_j|}
    \bigl(1+\operatorname{sign}(\gamma_\ell)\chi_\ell\bigr).
\]
Thus, for honest measurements, the expected score is an affine
function of the energy of the teleported state.

\item (Sampling Test)
The verifier sends $\mathrm{Teleport}$ to Alice and the pure $Z$-basis question to Bob.
Alice returns $(u_x,u_z)$ and Bob returns $v\in\{0,1\}^n$.
This branch always receives score \(1\), and its sampling output is $z=v\oplus u_x$ (restricted to the designated output positions).
\end{itemize}
At a high level, near-optimal performance in the first two tests implies that Bob's observables approximately obey the Pauli relations and that his mixed-basis measurements are consistent with those observables.
This allows us to isolate an $n$-qubit register inside Bob's system on which the relevant measurements act approximately as honest Pauli measurements (more on this step later).
Then, the expected Energy Test score bounds the energy of the extracted state $\rho$ by $e_0(H)$, the ground-state energy of $H$, plus some fixed function of the subgame errors.
Because $H$ has a unique ground state and a constant spectral gap, if the estimated energy is close to the smallest eigenvalue of $H$, then $\rho$ must be close to its ground state.
Consequently, the output of the Sampling Test must be close to the distribution obtained by measuring the ground state in the computational basis.

Let us now elaborate more on the class of adversaries that we consider in our analysis.

\paragraph{Strongly $\mu$-Signaling Strategies.}
Regular two-prover nonlocal games are typically analyzed in the \emph{information-theoretic} setting against arbitrary quantum strategies.
A downside of this approach is that, once cryptographic assumptions enter into the picture \cite{kalai2023quantum}, one needs a different analysis \cite{natarajan2023bounding,metger2024succinct}.
This issue recently emerged in the context of cryptographic \emph{compilers} \cite{kalai2023quantum,bacho2025compiled,bartusek2025power}:
A two-prover information-theoretic protocol is compiled into a single-prover computational protocol, using computational assumptions.
In this work, we find a unified framework to simultaneously capture quantum strategies without computational restrictions \emph{and} compiled computational strategies.
We view this unified analysis as an important conceptual contribution of our work.

To understand the context, let us first recall what happens when we move from two provers to a single prover via cryptography:
In a regular quantum strategy, Alice's operations act on a separate register from Bob's measurement.
As a consequence, Bob's reduced state is information-theoretically independent of Alice's question.
This is no longer true when we move to the single-prover setting, where Alice's questions are only \emph{computationally hidden} from Bob's perspective.
We are now at a fork: Either we consider an information-theoretic notion that need not hold in the single-prover settings, or we specialize to a computational notion that is however too weak to imply anything in the two-prover settings (where the provers need not be computationally bounded).
To avoid analyzing the same protocol twice, we introduce the unifying notion of \emph{strongly $\mu$-signaling} strategies, inspired by a recent general result on compiled nonlocal games \cite{kulpe2025bound}, which we explain next.

In a strongly $\mu$-signaling strategy, the post-measurement states after Alice's measurement for different questions are $\mu$-indistinguishable against products of Bob's observables.
In more detail, we require that, for all Alice's questions $x_0,x_1$ and all Bob's questions $y_i$ and corresponding bitstrings \(u_i\),
\[
\left|
\tr\left[
    \left( \prod_{i=1}^{\leq 6} B_{y_i, u_i} \right)
    \rho_{x_0}
\right]
-
\tr\left[
    \left( \prod_{i=1}^{\leq 6} B_{y_i, u_i} \right)
    \rho_{x_1}
\right]
\right|
\le \mu
\]
where $B_{y,u} = \sum_b (-1)^{u \cdot b}N_{y,b}$ are the associated binary observables of Bob's projective measurements \(\set{N_{y,b}}_b\) and $\rho_x$ is Bob's reduced state after Alice receives question \(x\), averaged over her answer.
Moreover, Fourier inversion gives \(N_{y,b} = 2^{-\beta} \sum_{u} (-1)^{u \cdot b} B_{y,u}\) with outcomes \(b \in \{0,1\}^\beta\).
Thus, a \(\mu\)-bound for products of at most six of the observables \(B_{y,u}\) also implies the same \(\mu\)-bound for products of at most six POVM elements.
Operationally, this condition says that Bob's behavior (limited to his degree-at-most-six moments) cannot depend significantly on Alice's earlier question.
The degree bound six suffices because our analysis only requires controlling expectations of products of at most six of the observables \(B_{y,u}\).
For \(\mu = 0\), allowing products of arbitrary finite length would recover the strongly non-signaling condition in \cite{kulpe2025bound}.

Now, this notion is a relaxation of, and therefore it is implied by, spatial separation:
A quantum strategy satisfies the above definition with $\mu = 0$, since Alice and Bob's operators commute.
On the other hand, every QPT prover in the compiled protocol induces a strongly \(\mu\)-signaling strategy for some negligible function \(\mu\), as shown in \cref{lem:klvy-mu-signaling}.
Thus both classes of strategies (information-theoretic two-prover and compiled single-prover) are in particular strongly $\mu$-signaling, so if we can analyze our protocol against \emph{all} strongly $\mu$-signaling strategies, we cover both settings with one analysis.

Using techniques from the nonlocal games literature \cite{grilo2017simple,natarajan2023bounding,metger2024succinct}, we can indeed prove soundness of the Hamiltonian Sampling Game against all strongly $\mu$-signaling strategies, for any negligible function $\mu$.
As a final remark, the constant $6$ in the above expression comes from the fact that bounding the value of the Pauli Braiding Test requires looking at degree-6 correlations in Bob's observables \cite{cui2026computational,metger2024succinct}.
Any constant greater than $6$ would also work, but we chose a concrete number for the sake of readability.

\paragraph{Effective Gowers--Hatami.}
A key technical step in the analysis of the Pauli Braiding Test \cite{metger2024succinct} consists in \emph{rounding} an approximate representation for the Weyl--Heisenberg group (the group generated by the tensor products of $X$ and $Z$).
In more detail, a strategy that is close to optimal in the Pauli Braiding Test induces an action that is \emph{close} to applying $X$ and $Z$ operators on the internal state or, in other words, it is an approximate representation.
To obtain a strategy that \emph{actually} applies $X$ and $Z$ operators, one typically invokes a version of the Gowers--Hatami theorem \cite{gowers2017inverse,vidicknotes,natarajan2023bounding}, which guarantees the existence of such a representation, even for nonuniform distributions \cite{metger2024succinct}.
However, the Gowers--Hatami theorem only guarantees the existence of a strategy, but does not say anything about its complexity.
This is a problem when one wants to \emph{efficiently extract} the state (assuming that the strategy is efficient), i.e., for the analogue of a proof of knowledge.
For the special case of the Weyl--Heisenberg group, this issue has been addressed \cite{vidick2021classical,broadbent2025classical}.
In this work, we show that both efficient extraction and application to nonuniform distributions can be obtained for arbitrary finite groups, under the efficiency assumptions stated in \cref{app:GH}, by a conceptually simple argument inspired by an argument in \cite{vidicknotes} for the special case of the one-qubit Weyl-Heisenberg group.
That is, as a contribution of independent interest, we prove a  \emph{general and effective} version of the Gowers--Hatami theorem: If
$f:G\to \mathrm U(\mathcal H)$ is an approximate
representation whose controlled implementation is efficient, and the uniform superposition over all group elements can be prepared efficiently, then there is an efficiently implementable isometry $V$ and an exact representation~$R$ such that
\[
    f(g) \approx V^\dagger R(g)V
\]
in the relevant state-dependent norm.
The proof is simple and conceptual and gives an explicit description of the isometry $V$, which can be naturally interpreted as the \emph{purified} action of the representation.
See \cref{app:GH} for more detail.

\paragraph{Cryptographic Applications.}
We conclude this overview by discussing the applications of our results to cryptographic protocols.
As an immediate consequence, we obtain a two-prover classical interactive protocol for every $\mathsf{SampBQP}$ distribution.
Moreover, using nonlocal games compilers \cite{kalai2023quantum,bacho2025compiled,bartusek2025power}, we can turn such a protocol into a single-prover computational protocol.
Since the compiler forces every QPT prover to implement a strongly $\mu$-signaling strategy for negligible $\mu$, the above analysis suffices to establish the soundness of the approach.
Moreover, the efficient extractor could plausibly be used as a building block for proofs of quantum knowledge.
Overall, our work places $\mathsf{SampBQP}$ on similar footing as the state-of-the-art in decision problems.

%% file: Preliminaries.tex
\section{Preliminaries}

In this section, we fix some notation, recall several standard concepts and results from mathematics and computer science, and introduce new concepts such as strongly \(\mu\)-signaling strategies.

\subsection{Classical and Quantum Computing}
A function \( f \colon \N \to \R\) is called \emph{negligible} if for every \(k \in \N\) there exists an \(n_0 \in \N\) such that for every \(n\geq n_0\) it holds that \(|f(n)| \leq n^{-k}\).
We sometimes write \(\mathsf{negl}\) (resp.~\(\poly\)) for an unspecified nonnegative negligible function (resp.~polynomial), which may differ between occurrences.
Unless stated otherwise, numbers are encoded as bitstrings using their binary representation.
To encode a number in unary representation, we use the notation \(1^n\) which refers to the bitstring of length \(n\) that only consists of ones.
By \(\log\) we denote the base-two logarithm, and by \(\ln\) we denote the natural logarithm.
We use the notation \( x \leftarrow \pi\) to denote that \(x\) is drawn from a probability distribution \(\pi\), and \(x \leftarrow A(y)\) to indicate that \(x\) is obtained by running an algorithm \(A\) with input \(y\).

A \emph{probabilistic polynomial-time (PPT) algorithm} can be described by a probabilistic Turing machine with a polynomial time bound, meaning that there exists a polynomial \(p\) such that for every input \(x \in \set{0,1}^*\) the machine halts after at most \( p(\abs{x})\) steps.

Let \(\mathcal{H}\) be a Hilbert space.
A state (density operator) \(\rho \) is a positive semidefinite operator on $\mathcal{H}$ with unit trace. A state is called \emph{pure} if the operator has rank $1$. Therefore, any unit vector $\ket{v}\in \mathcal{H}$ determines a pure state $\rho=\ket{v}\bra{v}$ and any pure state can be written this way.
A collection \( \set{\povmalice_a}_{ a \in \mathcal{A}}\) of positive semidefinite operators on $\mathcal{H}$ with outcomes in \(\mathcal{A}\) such that \( \sum_a \povmalice_a = I\) is called a \emph{positive operator-valued measure} (POVM).
For quantum computations, we will use the quantum circuit model.
Here, computations correspond to the application of \emph{quantum circuits}, which are unitary operators that operate on the Hilbert space \( \mathcal{H} = (\C^2)^{\otimes k}\) of some number \( k \) of qubits and are given by the composition of unitary gates that each act nontrivially only on (for definiteness) up to three qubits (taken from some fixed universal gate set that is closed under adjoints and contains Hadamard, Toffoli, and identity gates).
The size of a quantum circuit is the number of gates used in the computation (we assume all qubits are acted upon by at least one gate).
The qubits are typically split into input qubits and auxiliary qubits, which are assumed to be initialized in the \(\ket{0}\) state, unless stated otherwise.
If a classical outcome is desired, a subset of the qubits is measured after the unitary circuit has been applied.
A \emph{quantum polynomial-time (QPT) algorithm} consists of a family of quantum circuits \( \set{C_\lambda}_{\lambda\in\N}\) and a deterministic polynomial-time Turing machine that on input \( 1^\lambda\) outputs a description of \(C_\lambda\).
A \emph{nonuniform QPT algorithm} is a family of quantum circuits \(\set{C_\lambda}_{\lambda \in \N}\) of size polynomial in \(\lambda\), without requiring a polynomial-time algorithm that generates their descriptions.
When quantum advice is allowed, the circuit additionally receives a state on polynomially many qubits, which may depend on \(\lambda\) and need not be efficiently preparable.
We can often interpret \(\lambda\) as a problem size or as a security parameter.
A family of (pure) states \( \set{\rho_\lambda}_{\lambda \in \N}\) is called \emph{QPT-preparable} if there exists a QPT algorithm which, on input \(1^\lambda\), outputs the state \( \rho_\lambda\).
A family of POVMs \(\set{M^{(\lambda)}}_{\lambda \in \N}\) where \( M^{(\lambda)} = \set{M^{(\lambda)}_\beta}_\beta\) is called \emph{QPT-measurable} if there exists a QPT algorithm such that, for every input state \(\rho\), measuring some of the output qubits and applying efficient classical post-processing gives rise to the same probabilities as the POVM.
A binary observable is called \emph{QPT-measurable} if this is the case for the corresponding projective POVM.
A family of isometries \( \set{V^{(\lambda)}} \) is called \emph{efficient} if there exists a QPT algorithm which, given \(1^\lambda\) and any input state \(\rho\), outputs \(V^{(\lambda)}\rho (V^{(\lambda)})^\dagger\).
Any PPT algorithm can be converted into a QPT algorithm (with \(C_\lambda\) a quantum circuit with \(\lambda\) input qubits that when given as input \( \ket{x}\) and if a suitable number of qubits is measured, reproduces the same output distribution as the PPT algorithm on any bitstring \(x\) of length \(\abs{x} = \lambda\)).

\subsection{Nonlocal Games}

In the following, let \(\inputsetalice\), \(\inputsetbob\), \(\outputsetalice\), and \(\outputsetbob\) be finite sets, \(\distributionquestions \colon \inputsetalice \times \inputsetbob \to [0,1]\) be a probability distribution, and \(\verificationfunction \colon \outputsetalice \times \outputsetbob \times \inputsetalice \times \inputsetbob \to [0,1]\) be a function.

\begin{definition}\label{def:nonlocal-game}
    A \emph{(two-player) nonlocal game} is a tuple \(\nonlocalgame = (\inputsetalice, \inputsetbob, \outputsetalice, \outputsetbob,  \verificationfunction, \distributionquestions)\) describing a scenario consisting of two non-communicating players, Alice and Bob, interacting with a referee.
    In the game, the referee samples a pair of questions \( (\questionalice, \questionbob) \in \inputsetalice \times \inputsetbob\) according to \(\distributionquestions\), sending the question~\(\questionalice\) to Alice and \(\questionbob\) to Bob.
    Then, Alice (resp.~Bob) returns answer~\(\answeralice\) (resp.~\(\answerbob\)) to the referee and the players obtain the score $V(a,b|x,y)$. The goal of the players is to maximize their expected score.
\end{definition}

\begin{remark}
    It is common in the literature to define nonlocal games with \(\verificationfunction \colon \outputsetalice \times \outputsetbob \times \inputsetalice \times \inputsetbob \to \{0,1\}\).
    In that case, we say that they win if \(\verificationfunction \paren*{\answeralice, \answerbob \mid \questionalice, \questionbob}=1\), otherwise they lose.
    We need the more general definition for the game in \Cref{sec:HSamplingGame}.
    When a game is described through a randomized acceptance rule, \(\verificationfunction \paren*{\answeralice, \answerbob \mid \questionalice, \questionbob}\) denotes the probability of acceptance conditioned on the questions and answers.
\end{remark}

All information about the game~\(\nonlocalgame\) is available to the players before the game begins.
This allows them to decide on a strategy beforehand.
However, once the game begins, the players are not allowed to communicate anymore.
For the referee, the behavior of the players can be modeled by the probabilities~\(p_\strategy(\answeralice, \answerbob \mid \questionalice, \questionbob)\) of the answers~\(\answeralice, \answerbob\) determined by the strategy~\(\strategy\) given questions~\(\questionalice, \questionbob\).
The collection of numbers
\[
    \set*{p_\strategy(\answeralice, \answerbob \mid \questionalice, \questionbob)}_{\answeralice \in \outputsetalice, \answerbob \in \outputsetbob, \questionalice \in \inputsetalice, \questionbob \in \inputsetbob} \in \mathbb{R}^{\outputsetalice \times \outputsetbob \times \inputsetalice \times \inputsetbob}
\]
is called a \emph{(bipartite) correlation}.
Thus, the expected score for the game~\(\nonlocalgame\) under a strategy~\(\strategy\), with correlation~\(p_\strategy\), is given by
\[
    \gamevalue{\nonlocalgame}{\strategy} = \gamevalue{\nonlocalgame}{p_\strategy} = \sum_{\substack{\questionalice \in \inputsetalice, \questionbob \in \inputsetbob \\ \answeralice \in \outputsetalice, \answerbob \in \outputsetbob}} \distributionquestions\paren*{\questionalice, \questionbob} \verificationfunction\paren*{\answeralice, \answerbob \mid \questionalice, \questionbob} p_\strategy\paren*{\answeralice, \answerbob \mid \questionalice, \questionbob}.
\]
Observe that the expected score of a strategy is simply a linear function of the corresponding correlation that it realizes.

In the following, we state the usual definition of quantum strategies for a nonlocal game.
Afterwards, we state a more general definition that includes quantum strategies but also strategies where Alice is allowed to partially signal to Bob.
This framework gives a common soundness analysis for nonlocal quantum strategies and computational single-prover strategies.

\begin{definition}\label{def:quantum-strategy}
    A \emph{quantum strategy}~\(\strategy\) for a nonlocal game~\(\nonlocalgame\) consists of
    \begin{enumerate}[label=(\roman*)]
        \item finite-dimensional Hilbert spaces~\(\mathcal{H}_A\) and \(\mathcal{H}_B\),
        \item a (without loss of generality) pure quantum state \(\ket{\psi} \in \mathcal{H}_A \otimes \mathcal{H}_B\), along with
        \item POVMs \( \set*{ \set*{ L_{\questionalice,\answeralice}}_{a \in \outputsetalice} \mid \questionalice \in \inputsetalice}\) acting on \(\mathcal{H}_A\) and POVMs \( \set*{ \set*{\povmbob_{\questionbob, \answerbob}}_{b \in \outputsetbob} \mid \questionbob \in \inputsetbob}\) acting on \(\mathcal{H}_B\). 
    \end{enumerate}
\end{definition}
A correlation \( \set*{p_\strategy(\answeralice, \answerbob \mid \questionalice, \questionbob)}\) for which there exists a quantum strategy such that
\[
    p_\strategy\paren*{\answeralice, \answerbob \mid \questionalice, \questionbob} = \bra{\psi}\! L_{\questionalice, \answeralice} \otimes \povmbob_{\questionbob, \answerbob} \!\ket{\psi}
\]
for all \( \answeralice \in \outputsetalice, \answerbob \in \outputsetbob, \questionalice \in \inputsetalice, \questionbob \in \inputsetbob\) is called a \emph{quantum correlation}.
The set of quantum correlations is denoted by \(C_q(\inputsetalice, \inputsetbob, \outputsetalice, \outputsetbob)\) or simply \(C_q\).

Next, we define strongly \(\mu\)-signaling strategies motivated by the concept of (computationally) strong non-signaling introduced in \cite{kulpe2025bound} for sequential games.
There, a strategy is called computationally strong non-signaling if for all constant-degree polynomials in Bob's POVM elements the prover's state after the first round is computationally indistinguishable, that is, for all (constant-degree) polynomials \(P = P(\set{N_{y,b}})\) and for all questions in the first round, it holds that 
\[
    \left|\tr[ \rho^{(\lambda)}_{x} P(\set{N_{y,b}})] - \tr[\rho_{x^\prime}^{(\lambda)} P(\set{N_{y,b}})]\right|\leq \mathsf{negl}(\lambda).
\]

In the definition below, we adapt this concept to the two-prover setting without imposing efficiency constraints.
After averaging over Alice's answer, we require Bob's states for different Alice questions to be nearly indistinguishable with respect to the expectation values of monomials in the associated binary observables \(B_{y,u}\) defined below.
For our purposes, degree at most six suffices, but the definition can be generalized to any fixed degree bound.

\begin{definition}
Let \(\mu \geq 0\).
A \emph{strongly $\mu$-signaling (quantum) strategy \( \strategy\)} for a nonlocal game \(\nonlocalgame\) consists of:
\begin{itemize}
        \item A density operator \( \rho\) on \( \mathcal{H}_A \otimes \mathcal{H}_B\) where \(\mathcal H_A, \mathcal H_B\) are finite-dimensional Hilbert spaces.
        \item For every \(x \in \inputsetalice\), a unitary \( U_x\) acting on \( \mathcal{H}_A \otimes \mathcal{H}_B\).
        For each \( a \in \outputsetalice\), define
        \[
            \povmalice_{x,a} \coloneq (\ket{a}\!\bra{a} \otimes \Id) U_x
        \]
        where the projection \( \ket{a}\!\bra{a}\) is applied to some specified sub-register of \( \mathcal{H}_A\). 
        \item For every \( y \in \inputsetbob\), a projective measurement \( \set*{\povmbob_{y,b}}_{b \in \outputsetbob}\) acting on \( \mathcal{H}_B\).
\end{itemize}
Without loss of generality, assume that \(\outputsetbob = \set{0,1}^{\beta}\).
For every \(u \in \{0,1\}^\beta\), define the associated binary observable \( B_{y,u} \coloneq \sum_{b \in \set{0,1}^\beta} (-1)^{u \cdot b}\povmbob_{y,b}\).
We require that, for every \( x_0, x_1 \in \inputsetalice\), every \(1 \leq k \leq 6\), every $y_1,\dots, y_k\in\mathcal{Y}$, and every \(u_1, \dots, u_k \in \set{0,1}^{\beta}\),
    \[
    \abs{
        \sum_a \tr[\paren*{\prod_{i=1}^k B_{y_i,u_i}}\povmalice_{x_0, a} \rho \paren*{\povmalice_{x_0, a}}^\dagger] - \sum_a \tr[\paren*{\prod_{i=1}^k B_{y_i, u_i}}\povmalice_{x_1, a} \rho \paren*{ \povmalice_{x_1, a}}^\dagger]
    } \leq \mu.
    \]
\end{definition}

A correlation \( p_S(a,b \mid x,y)\) for which there exists a strongly \(\mu\)-signaling strategy such that
\[
    p_S(a,b \mid x,y) = \tr[\povmbob_{y,b}\povmalice_{x,a}\rho \povmalice_{x,a}^\dagger]
\]
for all questions \(x,y\) and answers \(a,b\) is called a \emph{strongly \(\mu\)-signaling correlation}.
The set of strongly \( \mu\)-signaling correlations is denoted by \( C_\mu(\inputsetalice, \inputsetbob, \outputsetalice, \outputsetbob)\) or simply \(C_\mu\).
For a family of games \( \set*{ \nonlocalgame^{(\lambda)}}_{\lambda \in \N}\) and a function \(\mu \colon \N \to [0, \infty)\), a strongly \(\mu\)-signaling strategy is a family \( \set*{\strategy^{(\lambda)}}_{\lambda \in \N}\) such that \(\strategy^{(\lambda)}\) is strongly \(\mu(\lambda)\)-signaling for \(\nonlocalgame^{(\lambda)}\) for every \(\lambda\in \N\).

Every quantum strategy induces a strongly \(0\)-signaling strategy.
We will later argue that \emph{computational non-local strategies}, introduced in \cite{bartusek2025power} to capture strategies used in nonlocal games compiled under a general KLVY compiler, also satisfy the definition of strongly \(\mu\)-signaling for a negligible function \( \mu\).

Additionally, we define the usual quantum value of a nonlocal game as well as a strongly \(\mu\)-signaling (quantum) value.

\begin{definition}\label{def:quantum-value}
    Given a nonlocal game~\(\nonlocalgame\) and \(\mu \geq 0\), we define the \emph{quantum value~\(\omega_q(\nonlocalgame)\) of~\(\nonlocalgame\)} and the \emph{strongly \(\mu\)-signaling quantum value~\(\omega_\mu(\nonlocalgame)\) of~\(\nonlocalgame\)} as
    \[
        \quantumvalue{\nonlocalgame} = \sup_{p \in C_q} \gamevalue{\nonlocalgame}{p}, \quad \omega_\mu(\nonlocalgame) = \sup_{p \in C_\mu} \omega(\nonlocalgame, p).
    \]
\end{definition}

\subsection{Hamiltonians and SampBQP}
A Hamiltonian is a Hermitian operator \(H\) acting on a system of \(n\) qubits.
The spectral gap \(\spectralgap(H)\) of a Hamiltonian \(H\) is defined as the difference between the two smallest eigenvalues of \(H\) including multiplicities, i.e. \(\spectralgap(H) = \eigenvalue_1(H) - \eigenvalue_0(H)\) where \(\eigenvalue_0,\eigenvalue_1\) denote the two smallest eigenvalues.
A prominent subclass of Hamiltonians consists of \(k\)-local XZ-Hamiltonians. They can be written as a sum of local terms. We write
\begin{align}\label{eq:Paulis}
\sigma_I =
\begin{pmatrix}
    1 & 0 \\
    0 & 1
\end{pmatrix},
\sigma_X =
\begin{pmatrix}
    0 & 1 \\
    1 & 0
\end{pmatrix}
\text{ and }
\sigma_Z =
\begin{pmatrix}
    1 & 0 \\
    0 & -1
\end{pmatrix}.
\end{align}
For \(W \in \{X,Z\}\), \(H_\ell \in \{I,X,Z\}^n\), and \(a \in \{0,1\}^n\), we use the notation
\[
    \sigma_W(a) \coloneq \bigotimes_{i = 1}^n \sigma_W^{a_i}, \qquad H_\ell(a) \coloneq \bigotimes_{i = 1}^n \sigma_{(H_\ell)_i}^{a_i}.
\]
By a slight abuse of notation, we also denote by \(H_\ell\) the corresponding tensor-product operator \(H_\ell(\vec 1)\).
Thus, \((H_\ell)_i\) denotes a Pauli label, while \(\sigma_{(H_\ell)_i}\) denotes the corresponding Pauli matrix.
For every \(v \in \set{0,1}^n\), we define the corresponding Pauli projections by
\begin{align*}
    \pi_{W, v} &= \bigotimes_{i = 1}^n \paren*{ \frac{I + (-1)^{v_i} \sigma_W}{2} } = \E_{a \in \set{0,1}^n} (-1)^{v \cdot a} \sigma_W(a), \\
    \pi_{H_\ell, v} &= \bigotimes_{i = 1}^n \paren*{\frac{I + (-1)^{v_i} \sigma_{(H_\ell)_i}}{2} } = \E_{a \in \set{0,1}^n} (-1)^{v \cdot a} H_\ell(a).
\end{align*}

\begin{definition}[\(k\)-local XZ-Hamiltonian]
    An operator \(H_\ell\) acting on \(n\) qubits is called a \emph{\(k\)-local XZ term} if
    \[
        H_\ell = \bigotimes_{j = 1}^n W_\ell^{(j)}, \quad W_\ell^{(j)} \in \set*{\sigma_I, \sigma_X, \sigma_Z},
    \]
    with at most \(k\) nonidentity factors.
    A Hamiltonian \(H = \sum_{\ell = 1}^m \gamma_\ell H_\ell\) is called a \emph{\(k\)-local XZ-Hamiltonian} if \(\gamma_\ell \in \R\) and each \(H_\ell\) is a \(k\)-local XZ term.
\end{definition}

A \emph{sampling problem} is a collection of probability distributions \((D_x)_{x \in \{0,1\}^*}\), where \(D_x\) is a distribution over \(\set{0,1}^{p(\abs{x})}\) for some fixed polynomial \(p\).

\begin{definition}[{\cite[Definition 2.3]{aaronson2013bosonsampling}}]\label{def:SampBQP}
    \(\sampbqp\) is the class of sampling problems \( (D_x)_{x \in \{0,1\}^*} \) that can be (approximately) sampled by a QPT algorithm.
    Namely, there exists a Turing machine \( M \) such that, for every \( n \in \mathbb{N} \) and \(\kappa \in (0,1)\), \(M(1^n, 1^{\lceil1/\kappa\rceil})\) outputs a quantum circuit \(C\) with \(p(n)\) designated output qubits in \(\poly(n, 1/\kappa)\) time such that for every \( x \in \{0,1\}^n \), applying \(C\) to \(\ket{x}\) with all auxiliary qubits initialized to \(\ket{0}\), and measuring only the designated output qubits in the computational basis, yields a distribution that is \(\kappa\)-close to \(D_x\) in the total variation distance.
\end{definition}

For every \(\sampbqp\)-instance, one can construct a local XZ-Hamiltonian such that the history state is the unique ground state.
For a circuit \(C = U_T \dots U_1\) with input \(x\), the history state is given by
\[
    \ket{\psi_{C(x)}^\mathrm{hist}} \coloneq \frac{1}{\sqrt {T+1}}\sum_{t = 0}^T U_T \dots U_1 \ket{0 \dots 0} \otimes \ket{1^t0^{T-t}}.
\]
Subsequently, if one measures the ground state and the measurement of the clock register corresponds to the state after applying the quantum circuit, then one can extract a sample of the corresponding \(\sampbqp\)-instance.
Without loss of generality, we take the sampling circuits to use only Toffoli, Hadamard, and identity gates \cite{aharonov2003simple}.

\begin{theorem}[{\cite[Theorem~\(A.1\)]{chung2022constant}}]\label{thm:circuit-to-hamiltonian}
    Given any quantum circuit \(C = U_T \cdots U_1\) of \(T\) gates from the gate set consisting of Toffoli, Hadamard, and identity gates and input \(x \in \{0,1\}^n\), one can construct a \(6\)-local XZ-Hamiltonian \(H\) in polynomial time such that
    \begin{enumerate}[label=(\roman*)]
        \item \(H = \sum_\ell \gamma_\ell H_\ell\) with at most \(\bigO(T)\) non-zero terms, where each \(H_\ell\) is a \(6\)-local XZ term and \(\abs{\gamma_\ell} \in \bigO(T^9)\).
        \item \(H\) has the history state \(\ket{\psi_{C(x)}^\mathrm{hist}}\) as the unique ground state with eigenvalue \(0\) and a spectral gap of at least \(\tfrac{3}{4}\).
        That is, for any state \(\ket{\phi}\) that is orthogonal to \(\ket{\psi_{C(x)}^\mathrm{hist}}\), we have \(\bra{\phi}\!H \!\ket{\phi} \geq \tfrac{3}{4}\).
    \end{enumerate}
\end{theorem}

\begin{corollary}\label{sampbqp-to-hamiltonian}
    For every sampling problem \((D_x)_{x \in \set{0,1}^*}\) in \(\sampbqp\) where \(D_x\) is a distribution over \( \set{0,1}^{p(\abs{x})}\), there exists a Turing machine \(M\) such that for every \( x \in \set{0,1}^\star\) and \(\kappa \in (0,1)\), \(M(x, 1^{\lceil 1/\kappa \rceil})\) outputs a \(6\)-local XZ-Hamiltonian in \(\poly(\abs{x}, 1/\kappa)\)-time with the following properties, where \(T\) denotes the number of gates in the \(\kappa/2\)-accurate sampling circuit used in the construction, before padding:
    \begin{enumerate}[label=(\roman*)]
    \item \( H = \sum_\ell \gamma_\ell H_\ell\) with at most \( \bigO(T/\kappa)\) non-zero terms, where each \(H_\ell\) is a \(6\)-local XZ term and \( \abs{\gamma_\ell} \in \bigO((T/\kappa)^9)\),
    \item \(H\) has the history state \( \ket{\psi^\mathrm{hist}_{x,\kappa}}\) as the unique ground state with eigenvalue \( 0\) and a spectral gap of at least \(\frac 34\), that is, for any state \(\ket{\phi}\) that is orthogonal to the history state, we have \(\bra{\phi}\!H\!\ket{\phi} \geq \tfrac{3}{4}\),
    \item 
    The distribution obtained by measuring the \( p(\abs{x})\) designated output qubits of the ground state in the standard basis is \(\kappa\)-close to \(D_x\) in total variation distance, and
    \item 
    For every \(r \in \N\), there exists a deterministic algorithm which, given \(x, 1^{\lceil 1/\kappa\rceil}\), and \(1^r\), outputs in time \(\poly(\abs{x}, 1/\kappa, r)\) a description of a quantum circuit
    over the fixed universal gate set that prepares a state \(\tilde \rho_{x,\kappa,r}\) satisfying
    \[
        \tracedistance\paren*{\tilde \rho_{x,\kappa,r}, \ket{\psi^\mathrm{hist}_{x, \kappa}}\bra{\psi^\mathrm{hist}_{x, \kappa}}} \leq 2^{-r}.
    \]
    \end{enumerate}
\end{corollary}
\begin{proof}
    Let \(M^\prime\) denote the Turing machine from \cref{def:SampBQP} corresponding to the sampling problem \( (D_x)_{x \in \set{0,1}^*}\).
    By the computational universality of Hadamard and Toffoli gates \cite{aharonov2003simple}, we may choose \(M^\prime\) to output circuits over this gate set (allowing an auxiliary qubit for the real simulation and including any approximation error in the requested sampling accuracy).
    Then, \( M^\prime(1^{\abs{x}}, 1^{2\lceil 1/\kappa \rceil})\) outputs a quantum circuit \(C\) in time \( \poly(\abs{x}, 1/\kappa)\) whose output distribution on \(x\) is \(\frac\kappa2\)-close to \(D_x\) in the total variation distance.
    Let \(T\geq 1\) denote the number of gates in \(C\). 
    By padding the circuit with \( t = 2T\lceil1/ \kappa\rceil -T-1\) identity gates at the end, the history state of the computation is
    \[
        \frac{1}{\sqrt{T+t+1}}\paren*{\sum_{j = 0}^{T} U_j \cdots U_1 \ket{x}\ket{0\cdots 0} \otimes \ket{1^j 0^{T+t-j}} +\sum_{j = T+1}^{T+t} U_T \cdots U_1 \ket{x}\ket{0\cdots 0} \otimes \ket{1^j 0^{T+t-j}}},
    \]
    where we use $U_j\dots U_1=I$ for $j=0$.
    Applying \cref{thm:circuit-to-hamiltonian} to the padded circuit gives a Hamiltonian satisfying (i) and (ii), since \(T + t = \bigO(T/\kappa)\).
    Observe that if the measurement outcomes of the first \(T\) entries of the clock register are \(1\), then the measurement outcomes of the designated output qubits are distributed as the output of \(C(x)\).
    The probability that this happens is \( \frac{t+1}{T+t+1} \geq 1 - \frac{\kappa}{2}\).
    Consequently, the distribution obtained by measuring the designated output qubits of the ground state is \(\frac \kappa 2\)-close to the output of the circuit in total variation distance.
    Putting this together with the fact that the output of the circuit for input \(x\) is \(\frac \kappa 2\)-close to the distribution \(D_x\), (iii) follows.
    To prove (iv), use the construction in \cite[Example~4.11]{kitaev1997quantum}, with efficiently computable rotation angles, to prepare
    \[
        \frac{1}{\sqrt{T+t+1}} \sum_{j = 0}^{T+t} \ket{j}.
    \]
    Reversibly convert the binary label into the unary clock \(\ket{1^j0^{T+t-j}}\), uncomputing the binary register.
    Initialize the computation register to \(\ket{x}\ket{0 \cdots 0}\), and apply \(U_k\) for \(k = 1,\dots, T\) in increasing order, controlled on the \(k\)-th clock qubit being \(1\).
    This prepares \(\ket{\psi^\mathrm{hist}_{x,\kappa}}\) using \(s = \poly(\abs{x}, T+t)\) constant-arity gates.

    By \cite[Lemma~4.7]{kitaev1997quantum}, 
    choose the numerical precision and gate-synthesis accuracy so that each ideal gate is implemented to operator-norm error at most \(2^{-r}/s\), up to global phase, with overhead polynomial in \(r + \log s\).
    A telescoping argument followed by discarding ancillas bounds the trace distance between the ideal and prepared states by \(2^{-r}\).
    Since \(T + t = \poly(\abs{x}, 1/\kappa)\), the circuit is constructible in \(\poly(\abs{x}, 1/\kappa, r)\) time, proving (iv).
\end{proof}

\subsection{State-Dependent Seminorm}
For a bounded linear operator \(A\colon \mathcal H \to \mathcal K\) between (finite-dimensional) Hilbert spaces and a subnormalized state \(\rho\) (a positive-semidefinite operator with trace at most \(1\)) on \(\mathcal{H}\), define
\[
    \norm{A}_\rho^2 \coloneq \tr[A^\dagger A \rho], \qquad \norm{A}_\rho \coloneq \sqrt{\norm{A}_\rho^2}.
\]
Note that if \(\norm{A}_\infty \leq 1\) then \(\norm{A}_\rho \leq 1\), and for any density operators
\(\rho,\rho^\prime\) it holds
\begin{equation}\label{eq:change_of_state}
\abs{\norm{A}_\rho^2 - \norm{A}^2_{\rho^\prime}} = \abs{\tr[A^\dagger A (\rho - \rho^\prime)]} \leq \norm{A^\dagger A}_\infty \norm{\rho - \rho^\prime}_1 = \norm{A}_\infty^2 \norm{\rho - \rho^\prime}_1.
\end{equation}
Moreover, for a contraction \(B \colon \mathcal H \to \mathcal K\) and a bounded linear operator \(A \colon \mathcal K \to \mathcal L\), cyclicity of the trace gives \(\norm{A}_{B \rho B^\dagger} = \norm{AB}_\rho\).

\begin{lemma}[{\cite[Lemma 2.10, with subnormalized states]{metger2024succinct}}]\label{lem:trace-norm-to-state-norm}
    Let \(\mathcal{I}\) be an index set. For each \( i \in \mathcal{I}\) let \(A_i\) be a linear operator and \( \rho_i\) a subnormalized state on the same Hilbert space \(\mathcal H\) with \( \sum_i \tr[\rho_i] \leq 1\).
    Then
    \[
        \sum_{i \in \mathcal{I}} \norm{A_i \rho_i}_1 \leq \sqrt{ \sum_{i \in \mathcal{I}} \norm{A_i}_{\rho_i}^2}.
    \]
\end{lemma}

\subsection{Probability Theory and Inequalities}

For a finite nonempty set \(S\), we write \(\E_{a \in S}\) for the expectation over a uniformly random element \(a\) of \(S\).
Furthermore, we state some definitions and inequalities that we need later on.

\begin{theorem}[Multiplicative Chernoff {\cite[Theorem~1.1]{Dubhashi_Panconesi_2009}}]\label{thm:chernoff}
    Let \(\RV{X}_1, \dots, \RV{X}_n\) be independent random variables taking values in \([0,1]\), let \(\mu = \sum_{i = 1}^n \E[\RV{X}_i]\), and let \(0 \leq \delta \leq 1\).
    Then,
    \[
        \Pr\bkt*{\sum_{i = 1}^n \RV{X}_i \leq (1-\delta)\mu} \leq \exp(-\frac{\delta^2\mu}{2}).
    \]
\end{theorem}
The endpoints are included: for \(\delta = 0\) the bound is trivial, while for \(\delta = 1\), independence and \(0\leq \RV X_i\leq 1\) give \(\Pr[\sum_i \RV X_i = 0] =\prod_i \Pr[\RV X_i = 0] \leq \prod_i (1-\E[\RV X_i]) \leq \exp(-\mu) \leq \exp(-\mu/2)\).

We will use Azuma's inequality for martingales with respect to another sequence; see for example \cite[Definition 5.3]{Dubhashi_Panconesi_2009}.

\begin{definition}
    A sequence \(\RV{Y}_0, \dots, \RV{Y}_n\) of random variables is called a \emph{martingale with respect to another sequence \( \RV{X}_0, \dots, \RV{X}_n\)} if the following conditions hold:
    \begin{itemize}
        \item \( \E[\abs{\RV{Y}_i}] < +\infty\) for all \( i = 0, \dots, n\),
        \item for every \(i \in \{0,\dots, n\}\), the random variable \( \RV{Y}_i \) is completely determined by \( \RV{X}_0, \dots, \RV{X}_i\), and
        \item for every \(i \in \{1, \dots, n\}\), we have that \( \E[\RV{Y}_i \mid \RV{X}_0, \dots, \RV{X}_{i-1} ] = \RV{Y}_{i-1}\).
    \end{itemize}
\end{definition}

\begin{theorem}[Azuma's Inequality]
    Let \( \RV{Y}_0, \dots, \RV{Y}_n\) be a martingale with respect to another sequence \( \RV{X}_0, \dots, \RV{X}_n\).
    Assume that \(\RV Y_0\) is constant and that there are deterministic constants \(c_i \geq 0\) with \(\sum_{i = 1}^n c_i^2 > 0\) such that \(\abs{\RV Y_i - \RV Y_{i-1}} \leq c_i\) almost surely for every \(i \in \set{1,\dots, n}\).
    Then, for all \(t \geq 0\) we have
    \[
        \Pr[\RV{Y}_n - \E[\RV{Y}_0] \geq t] \leq \exp(-\frac{t^2}{2 \sum_{i = 1}^n c_i^2}).
    \]
\end{theorem}

\begin{definition}[Trace distance and total variation distance]
    Let \( \rho, \sigma \in \operatorname{S}(\mathcal{H})\) be quantum states on the same Hilbert space.
    Then, the \emph{trace distance} between \( \rho \) and \( \sigma \) is defined as
    \[
        \tracedistance(\rho, \sigma) \coloneq \frac 12 \norm{\rho - \sigma}_1.
    \]
    For (sub)probability distributions \(p,q\) on the same discrete domain \(\Omega\), with equal total mass, define their total variation distance by
    \[
        \totalvariationdistance(p,q) = \frac 12 \sum_{x\in \Omega}\abs{p(x) - q(x)} =\sup_{S \subseteq \Omega} \abs{p(S) - q(S)}.
    \]
\end{definition}
If \(p\) and \(q\) are probability distributions with associated density matrices
\[
    \rho = \sum_x p(x) \ket{x}\bra{x}, \quad \sigma = \sum_x q(x) \ket{x}\bra{x},
\]
we see that \( \tracedistance(\rho, \sigma) = \totalvariationdistance(p, q)\).

For a discrete random variable \( \RV X\), its Shannon entropy is 
\[
    H(\RV X) \coloneq -\sum_x p_{\RV X}(x) \log p_{\RV X}(x).
\]
Its conditional entropy given \( \RV Z\) is 
\[
    H(\RV X \mid \RV Z) \coloneq \sum_{z \colon p_{\RV Z}(z) >0} p_{\RV Z}(z) H(\RV X \mid \RV Z = z).
\]

\begin{theorem}[Pinsker's inequality {\cite[Lemma~2.5(i)]{tsybakov2009introduction}}]
    Let \(p\) and \(q\) be probability distributions on the same discrete domain \(\Omega\). Then
    \[
    \totalvariationdistance(p,q) \leq \sqrt{\frac{\ln2 }{2}D(p \Vert q)}
    \]
    where
    \[
        D(p \Vert q) \coloneq \sum_{z \in \Omega} p(z) \log \frac{p(z)}{q(z)}
    \]
    denotes the relative entropy.
\end{theorem}

\begin{definition}[Mutual information]
    Let \(\RV{X}, \RV{Y}, \RV{Z}\) be discrete random variables.
    The mutual information between \(\RV{X}\) and \(\RV{Y}\) is
    \[
    I(\RV{X} : \RV{Y}) \coloneq D(p_{\RV{XY}} \Vert p_{\RV{X}}p_{\RV{Y}}).
    \]
    The conditional mutual information between \(\RV{X}\) and \(\RV{Y}\) given \(\RV{Z}\) is
    \[
        I(\RV{X} : \RV{Y} \mid \RV{Z}) \coloneq \sum_{z \colon p_\RV{Z}(z) > 0} p_{\RV{Z}}(z) D(p_{\RV{XY}\mid \RV{Z}=z} \Vert p_{\RV{X} \mid \RV{Z} = z}p_{\RV{Y} \mid \RV{Z} = z}).
    \]
    Equivalently,
    \[
        I(\RV{X} : \RV{Y} \mid \RV{Z}) = \E_{\RV{Z}} \sum_{x\colon \Pr[\RV X=x \mid \RV Z]>0} \Pr[\RV{X} = x \mid \RV{Z}] D(p_{\RV{Y} \mid \RV{X} = x, \RV{Z}} \Vert p_{\RV{Y} \mid \RV{Z}}).
    \]
\end{definition}

\begin{lemma}[Basic properties of mutual information]
    Let \(\RV{X}, \RV{Y}, \RV{Y}_1,\dots, \RV{Y}_n, \RV{Z}\) be discrete random variables.

    \begin{enumerate}
        \item Chain rule:
        \(
            I(\RV{X} : \RV{Y}_1, \dots, \RV{Y}_n \mid \RV{Z}) = \sum_{j = 1}^n I(\RV{X} : \RV{Y}_j \mid \RV{Z}, \RV{Y}_1, \dots, \RV{Y}_{j-1}).
        \)
        \item Data Processing Inequality: If \(\RV{W}\) is a function of \(\RV{Y}\), then
        \(
        I(\RV{X} : \RV{W} \mid \RV{Z}) \leq I(\RV{X} : \RV{Y} \mid \RV{Z}).
        \)
        \item Entropy bound:
        \(
            I(\RV{X} : \RV{Y} \mid \RV{Z}) \leq H(\RV{X} \mid \RV{Z}).
        \)
        In particular, if \(\RV{X}\) is binary, then \( I(\RV{X} : \RV{Y} \mid \RV{Z}) \leq 1\).
    \end{enumerate}
\end{lemma}

%% file: sampling-game.tex
\section{Sampling Games}
In this section, we introduce sampling games and sampling self-tests and show how to use them.

\subsection{Definition of Sampling Games}

Based on nonlocal games, we first define sampling games and then sampling self-tests.

\begin{definition}[Sampling Games]
    Let \(\nonlocalgame = (\inputsetalice, \inputsetbob, \outputsetalice, \outputsetbob, \verificationfunction, \distributionquestions)\) be a nonlocal game.
    Let \(\inputsetsampling \subseteq \inputsetalice \times \inputsetbob\) satisfy \(\distributionquestions(\inputsetsampling) > 0\),
    let \(\samplespace\) be a sample space, and let \(\functionsampling \colon \outputsetalice \times \outputsetbob \times \inputsetsampling \to \samplespace\) be a sampling function.
    We call \(\nonlocalgame\) equipped with \(\inputsetsampling\) and \(\functionsampling\) a \emph{nonlocal sampling game}, denoted by \((\nonlocalgame, \functionsampling)\).
\end{definition}
For a strategy \(\strategy\), define its induced sampling distribution by
\begin{align*}
    \distributionsampling_\strategy(z) &\coloneq \Pr_{\substack{(x,y) \leftarrow \distributionquestions \\ (a,b) \leftarrow p_\strategy(\cdot \mid x,y)}} [\functionsampling(a,b,x,y) = z \mid (x,y) \in \inputsetsampling] \\
    &= \frac{1}{\distributionquestions(\inputsetsampling)} \sum_{(x,y)\in \Gamma} \distributionquestions(x,y) \sum_{a,b \text{ s.th. } \functionsampling(a,b,x,y) = z} p_\strategy(a,b\mid x,y).
\end{align*}

\begin{definition}[Sampling Self-Test]\label{def:sampling-self-test}
    Let \((\nonlocalgame, \functionsampling)\) be a nonlocal sampling game, let \(\distributionsampling\) be a distribution on \(\samplespace\), and let \(\thresholdprobability \in [0, \omega_q(\nonlocalgame)]\), \(\mu \geq 0, \varepsilon, \delta \in [0,1]\).
    We say that \((\nonlocalgame, \functionsampling)\) is a \((\thresholdprobability, \mu, \varepsilon, \delta)\)-\emph{sampling self-test for} \(\distributionsampling\) if every strongly \(\mu\)-signaling strategy~\(\strategy\) satisfies
    \[
        \omega(\nonlocalgame, \strategy) \geq \thresholdprobability - \varepsilon \Longrightarrow \totalvariationdistance(\distributionsampling_\strategy, \distributionsampling) \leq \delta.
    \]
\end{definition}

We extend this terminology to families pointwise:
a family \(\set*{(\nonlocalgame^{(\lambda)}, \functionsampling^{(\lambda)})}_{\lambda \in \N}\) is a \( (\thresholdprobability, \mu, \varepsilon, \delta)\)-sampling self-test for \(\set*{\distributionsampling^{(\lambda)}}_{\lambda \in \N}\) if, for every \(\lambda\in \N\), \((\nonlocalgame^{(\lambda)}, \functionsampling^{(\lambda)})\) is a \((\thresholdprobability^{(\lambda)}, \mu(\lambda), \varepsilon(\lambda), \delta(\lambda))\)-sampling self-test for \(\distributionsampling^{(\lambda)}\).

We compare sampling self-testing for ordinary quantum strategies with state and measurement self-testing \cite{MY}. 
For a state and measurement self-test, every optimal quantum strategy is equivalent to a reference optimal strategy up to local isometries.
This implies that any optimal quantum strategy produces the same correlation. 
Therefore, any robust self-test also certifies the distribution obtained by a fixed sampling rule, with a possible loss from conditioning on \(\inputsetsampling\).
For instance, taking \(\inputsetsampling = \inputsetalice \times \inputsetbob\) and \(\functionsampling(a,b,x,y) = b\), the CHSH game is an \( (\omega_q(\mathrm{CHSH}), 0, \varepsilon, \bigO(\sqrt\varepsilon))\)-sampling self-test for the uniform bit distribution when the class of strategies is restricted to quantum strategies~\cite{pironio2010random}.
The converse fails even at optimality.
There are nonlocal games with a unique optimal quantum correlation, but inequivalent optimal strategies, for example in \cite{tavakoli2021mutually}.
Therefore, even at optimality, sampling self-testing restricted to ordinary quantum strategies does not imply state and measurement self-testing.

One can also think about broader classes of games consisting of multiple subgames where one subgame corresponds to sampling.
In particular, we will see later that we can construct sampling self-tests for the output distribution of any quantum circuit by combining multiple subgames.

Let \(\nonlocalgame_1, \dots, \nonlocalgame_k\) be nonlocal games with
\(
    \nonlocalgame_j = \paren*{ \inputsetalice, \inputsetbob, \outputsetalice, \outputsetbob, \verificationfunction_j, \distributionquestions_j}
\)
for \( j = 1, \dots, k\) and consider a probability distribution \( \tilde \distributionquestions \colon \set{1,\dots, k} \to [0,1]\)  with \(\tilde \distributionquestions(j) >0\) for all \(j =1,\dots,k\).
All subgames are defined on the same question and answer sets.
We can always assume this without loss of generality by taking the union of the input and output sets of the different nonlocal games, extending the distribution of questions naturally to the bigger sets, and extending the verification function such that it is zero if the questions or answers are not in the original question and answer sets of the corresponding subgame.
Furthermore, assume that \(\distributionquestions_i \perp \distributionquestions_j\) have disjoint supports for every \( i \neq j\), that is, for every pair \( (i,j)\) with \( i \neq j\) there exists a set \(A \subseteq \inputsetalice \times \inputsetbob\) such that \( \distributionquestions_i(A) = 1\) whereas \(\distributionquestions_j(A) = 0\).
We call
\(
    \nonlocalgame = \paren*{ \inputsetalice, \inputsetbob, \outputsetalice, \outputsetbob, \verificationfunction, \distributionquestions}
\)
\emph{the union of the nonlocal games \(\nonlocalgame_1, \dots, \nonlocalgame_k\) with subgame distribution} \(\tilde \distributionquestions\) if for all questions \( \questionalice \in \inputsetalice, \questionbob \in \inputsetbob\) and answers \(\answeralice \in \outputsetalice, \answerbob \in \outputsetbob\) we have that 
\( \verificationfunction(\answeralice, \answerbob \mid \questionalice, \questionbob) = \verificationfunction_i(\answeralice, \answerbob \mid \questionalice, \questionbob)\)  if \( \distributionquestions_i(\questionalice, \questionbob) > 0\) and \( \distributionquestions(\questionalice, \questionbob)= \sum_{j = 1}^{k}\tilde \distributionquestions(j) \distributionquestions_j(\questionalice, \questionbob)\).

Now we want to show how the expected score of the union of the individual subgames translates into expected scores of the individual subgames.
Here, we state a version where upper bounds on the strongly \(\mu\)-signaling value of all but one subgame are known, which will be useful later.

\begin{lemma}\label{lem:global-to-local}
    Let \( \nonlocalgame= (\inputsetalice, \inputsetbob, \outputsetalice, \outputsetbob, \verificationfunction, \distributionquestions)\) be the union of the nonlocal games \( \nonlocalgame_1, \dots, \nonlocalgame_{k+1}\) with subgame distribution \( \tilde \distributionquestions \colon \{1, \dots, k+1\} \to [0,1]\) with full support. 
    Let \(\omega_j\) be upper bounds satisfying
    \[
        \omega_\mu(\nonlocalgame_j) \leq \omega_j
    \]
    for every \(j = 1,\dots, k\).
    Let \(\hat \omega_{k+1} \in [0,1]\) and \(\varepsilon \geq 0\).
    Consider now a strongly \(\mu\)-signaling strategy~\(\strategy\) for \(\nonlocalgame\) with expected score at least \( \sum_{j = 1}^k \tilde \distributionquestions(j) \omega_j + \tilde \distributionquestions(k+1) \hat \omega_{k+1} - \varepsilon\).
    Then, the expected score of this strategy for the \((k+1)\)-st game is at least
    \[
        \hat \omega_{k+1} - \frac{\varepsilon}{\tilde\distributionquestions(k+1)}
    \]
    and, for each \(j = 1, \dots, k\), the expected score for the \(j\)-th subgame is at least
    \[
        \omega_{j} - \frac{ \tilde \distributionquestions(k+1)(1 - \hat\omega_{k+1}) + \varepsilon}{\tilde\distributionquestions(j)}.
    \]
\end{lemma}
\begin{proof}
    Let \( \omega_{\strategy, j}\) denote the expected score of the strategy~\(\strategy\) in the subgame \(\nonlocalgame_j\).
    Then, for the expected score in the \((k+1)\)-st game we have
    \begin{align*}
        \sum_{j=1}^k \tilde\distributionquestions(j) \omega_j +\tilde \distributionquestions(k+1) \hat\omega_{k+1} - \varepsilon
        &\leq \sum_{j = 1}^k \tilde\distributionquestions(j) \omega_{\strategy, j} + \tilde \distributionquestions(k+1) \omega_{\strategy, k+1} \\
        &\leq \sum_{j = 1}^k \tilde \distributionquestions(j) \omega_j + \tilde\distributionquestions(k+1) \omega_{\strategy, k+1}.
    \end{align*}
    By rearranging the inequality, we conclude
    \[
        \omega_{\strategy, k + 1} \geq \hat \omega_{k+1} - \frac{\varepsilon}{\tilde\distributionquestions(k+1)}.
    \]
    For every \(j^\prime \in [k]\), we get
    \begin{align*}
        \sum_{j = 1}^k \tilde\distributionquestions(j) \omega_j + \tilde \distributionquestions(k + 1) \hat\omega_{k + 1} - \varepsilon &\leq \sum_{j = 1}^k \tilde\distributionquestions(j) \omega_{\strategy, j} + \tilde\distributionquestions(k + 1) \omega_{\strategy, k + 1} \\
        &\leq \sum_{j \in [k]: j \neq j^\prime} \tilde\distributionquestions(j)\omega_j + \tilde\distributionquestions(j^\prime) \omega_{\strategy, j^\prime} + \tilde\distributionquestions(k+1) \omega_{\strategy, k + 1}
    \end{align*}
    and by using \( \omega_{\strategy,k+1} \leq 1\) and rearranging, we similarly conclude
    \[
        \omega_{\strategy, j^\prime} \geq \omega_{j^\prime} - \frac{ \tilde \distributionquestions(k+1)(\omega_{\strategy, k+1} - \hat\omega_{k+1}) + \varepsilon}{\tilde\distributionquestions(j^\prime)} \geq \omega_{j^\prime} - \frac{ \tilde \distributionquestions (k+1)(1 - \hat\omega_{k+1}) + \varepsilon}{\tilde\distributionquestions(j^\prime)}.
    \]
\end{proof}

This lemma is particularly useful if we have a sampling self-test that requires further assumptions on the prover's strategy or behavior on certain questions.
In that case, one can try to combine this ``improper'' sampling self-test with other self-tests into an actual sampling self-test.
We will use this idea later to construct a sampling self-test for local XZ-Hamiltonians by combining an Energy Test with self-tests to certify Bob's measurements. 

%% file: interactive-protocol.tex
\subsection{Interactive Protocol for Sampling from Sampling Self-Tests}

We now show how to use a sampling self-test in the setting where a verifier interacts with (possibly malicious) provers through classical communication.
We stress that the provers need not be honest and that their strategy may change adaptively from round to round.

First, let us define sequential strongly \(\mu\)-signaling strategies and what we consider to be a protocol for a given sampling self-test.

\begin{definition}[Sequential strongly \(\mu\)-signaling quantum strategy]
    Let \(\nonlocalgame\) be a nonlocal game, let \(N \geq 1\) be an integer, and let \(\mu \geq 0\).
    A \emph{sequential strongly \(\mu\)-signaling (quantum) strategy} \(\strategy\) for \(N\) repetitions of \(\nonlocalgame\) consists of:
\begin{itemize}
    \item A density operator \( \rho \) on \(\mathcal{H}_A \otimes \mathcal{H}_B\), where \(\mathcal H_A, \mathcal H_B\) are finite-dimensional Hilbert spaces.
    \item For every \( x \in \inputsetalice\) and \( r \in [N]\), a unitary \( U_{x,r}\) acting on \( \mathcal{H}_A \otimes \mathcal{H}_B\).
    For each \(a \in \outputsetalice\), define
    \[
        \povmalice_{(x, r),a} \coloneq (\ket{a}\! \bra{a} \otimes I)U_{x, r}
    \]
    where the projection \( \ket{a}\!\bra{a}\) is applied to some specified sub-register of \( \mathcal{H}_A\).
    \item For every \(y \in \inputsetbob\) and \( r \in [N]\), a projective measurement \( \{\povmbob_{(y,r),b}\}_{b\in \outputsetbob}\) and a unitary \(\tilde U_{y,r}\) acting on \(\mathcal{H}_B\).
    Define \(
        K_{(y,r),b} \coloneq \tilde U_{y,r} \povmbob_{(y,r),b}.
    \)
\end{itemize}
For a history \(h_{r-1} = (a^{r-1}, b^{r-1}, x^{r-1}, y^{r-1})\) define the subnormalized state
\[
    \rho_{h_{r-1}} \coloneq 
    \paren*{\prod_{k=r-1}^1
    K_{(y_{k},k),b_{k}} \povmalice_{(x_{k},k), a_{k}}}  \rho \paren*{\prod_{k=1}^{r-1} \paren*{\povmalice_{(x_k,k), a_k}}^\dagger \paren*{ K_{(y_k,k), b_k}}^\dagger}
\]
with \(\rho_{h_0} \coloneq \rho\).
We require that, for every \(r \in [N]\) and every history \(h_{r-1}\) having nonzero probability, the one-round strategy consisting of Alice's operators \(\set*{\povmalice_{(x,r),a}}_{x,a}\), Bob's projective measurements \(\set*{\povmbob_{(y,r),b}}_{y,b}\), and the conditional state
\(
    {\rho_{h_{r-1}}}/{\tr[\rho_{h_{r-1}}]}
\)
is strongly \(\mu\)-signaling.
\end{definition}
The provers' Hilbert spaces include their quantum memories, registers storing their respective local histories, and fresh ancillas for each round.
The operations in each round may be controlled by these history registers, so dependence on previous rounds is implicit in the notation.
The restriction to projective measurements does not limit the sequential quantum correlations: general measurements can be dilated to projective measurements on enlarged Hilbert spaces, keeping the ancillas as part of the provers' memories and adapting later operations to preserve the joint distribution of outcomes across all rounds.

The correlations induced by a sequential strongly \(\mu\)-signaling strategy \(\strategy\) are
\begin{equation}\label{eq:correlation-strongly-mu-signaling}
    p_\strategy(a^r, b^r \mid x^r, y^r) 
    = \tr[
            K_{(y_r,r), b_r}
            \povmalice_{(x_r,r),a_r}
            \rho_{h_{r-1}}
            \povmalice_{(x_r,r),a_r}^\dagger
            K_{(y_r,r), b_r}^\dagger
        ].
\end{equation}
A collection of correlations admitting such a realization is called a \emph{sequential strongly \(\mu\)-signaling correlation}.
A sequential quantum strategy is a strategy of the preceding form in which Alice's operations act only on \(\mathcal H_A\) and Bob's operations act only on \(\mathcal H_B\), with dependence on previous rounds through their respective local histories.
Such strategies are sequential strongly \(0\)-signaling.

\begin{definition}
    Let \((\nonlocalgame, \functionsampling)\) be a sampling self-test for a distribution \(\distributionsampling\) on \(\samplespace\), let \(N \geq 1\) be an integer, and let \(\mu \geq 0\) and \(c, \kappa \in [0,1]\).
    Let \( \Pi = (\verifier, \prover_1, \prover_2)\) be a protocol between a classical verifier \(\verifier\) and two provers \( \prover_1, \prover_2\), whose interaction consists of \(N\) sequential repetitions of \(\nonlocalgame\).
    We say that it is a \emph{protocol for the sampling self-test \( (\nonlocalgame, \functionsampling)\) for the distribution \( \distributionsampling \) with quantum completeness error \(c\) and strongly \(\mu\)-signaling soundness \(\kappa\)} if the following conditions hold:
    \begin{itemize}
        \item
        The verifier outputs \( (d,z)\) where \( d \in \{\mathsf{Acc}, \mathsf{Rej}\}\).
        If \(d = \mathsf{Acc}\), then \( z \in \samplespace\), otherwise \( z = \bot\).
        \item (Quantum Completeness): 
        There exists a sequential quantum strategy for the two noncommunicating provers \( (\prover_1, \prover_2)\) such that \(\Pr[d = \mathsf{Rej}] \leq c\).
        \item (Strongly \(\mu\)-Signaling Soundness):
        For every sequential strongly \(\mu\)-signaling strategy for the provers \( (\prover_1^*, \prover_2^*)\), consider the following experiment:
        \begin{itemize}
            \item Let \( (d,z) \sample (\verifier,\prover_1^*,\prover_2^*)\).
            \item Define \( z_\mathrm{ideal}\) by
            \[
                \begin{cases}
                    z_\mathrm{ideal} = \bot, & d = \mathsf{Rej} \\
                    z_\mathrm{ideal} \sample \tau, & d = \mathsf{Acc}.
                \end{cases}
            \]
        \end{itemize} 
        It holds that \( \totalvariationdistance\big((d,z), (d, z_\mathrm{ideal})\big) \leq \kappa\).
    \end{itemize}
\end{definition}
Since the real and ideal experiments agree on rejection and have the same acceptance probability,
\[
    \totalvariationdistance\big((d,z),(d,z_\mathrm{ideal})\big) = \Pr[d = \mathsf{Acc}] \totalvariationdistance ( \Pr[z = \cdot \mid d = \mathsf{Acc}], \tau)
\]
where the right-hand side is interpreted as zero when acceptance has probability zero.

\begin{figure}[ht]
\begin{longfbox}
    \paragraph{Input.}
    An integer \(N \geq 1\), a \((\thresholdprobability,\mu, \varepsilon, \delta)\)-sampling self-test \((\nonlocalgame, \functionsampling)\) as well as \( 0 \leq \tilde \varepsilon \leq \varepsilon\).
    \paragraph{Interaction.}
    The verifier plays \(N\) sequential rounds, independently drawing a fresh question pair from \(\pi\) in each round.
    \paragraph{Output.}
    If fewer than \( \frac{\distributionquestions(\inputsetsampling)N}2\) rounds had questions in \(\inputsetsampling\), or if the total score satisfies
    \[
        \sum_{j=1}^N V(a_j,b_j\mid x_j,y_j)<(\thresholdprobability-\widetilde\varepsilon)N,
    \]
    abort and output \( (\mathsf{Rej}, \bot)\).
    Otherwise, choose a uniformly random round with questions in \(\inputsetsampling\), apply \(\functionsampling\) to the questions and answers of this round, and output \( (\mathsf{Acc}, z)\) where \(z\) is the resulting sample.
\end{longfbox}
\caption{Sequential sampling protocol}
\label{fig:sampling-protocol}
\end{figure}

Consider the general protocol in \cref{fig:sampling-protocol} where, given a sampling self-test, a classical verifier interacts with two provers using a sequential strongly \(\mu\)-signaling quantum strategy and either aborts or outputs a sample.
For families of games, these definitions and guarantees apply pointwise in \(\lambda\), with parameters \(N^{(\lambda)}, \mu(\lambda), c(\lambda), \kappa(\lambda)\).

We will now analyze the completeness and soundness of this protocol.
While completeness can be established directly, soundness follows from a standard martingale argument commonly used in the nonlocal games literature together with a bound on the effect of conditioning on acceptance.
For this analysis, let \(\RV{A}^{N}, \RV{B}^{N}, \RV{X}^{N}\), and \(\RV{Y}^{N}\) be random variables whose joint distribution is given by the conditional correlation in \cref{eq:correlation-strongly-mu-signaling}, with \(r = N\), multiplied by \(\prod_{j = 1}^N \distributionquestions(x_j, y_j)\), and let \(\RV{H}_j = \paren*{\RV{A}^{j}, \RV{B}^{j}, \RV{X}^{j}, \RV{Y}^{j}}\) denote the history up to the \(j\)-th round.
Let \(\tau_j\) be the conditional distribution of the sample produced in round \(j\), given the preceding history and that the current question pair belongs to \(\Gamma\), that is
\[
    \tau_j(z) \coloneq \Pr\left[s(\RV{A}_j, \RV{B}_j, \RV{X}_j, \RV{Y}_j) = z \middle| \RV{H}_{j-1}, (\RV{X}_j, \RV{Y}_j) \in \Gamma\right].
\]

Define 
    \(\RV{N}_\mathrm{sample} = \#\{ j \in [N] : (\RV{X}_j, \RV{Y}_j) \in \Gamma\}\) to be the random variable corresponding to the number of sampling rounds, that is, rounds where the question pair is in the set \(\Gamma\).
    In addition, define \(\RV{W}_j = V(\RV{A}_j, \RV{B}_j \mid \RV{X}_j, \RV{Y}_j)\in[0,1]\) to be the score obtained in round \(j\). 
    If there is at least one sampling round, let \( \RV{R}\) be a \( \{1,\dots, N\}\)-valued random variable representing a uniformly random index in the set of sampling rounds \( \{ j \in [N] \colon (\RV{X}_j, \RV{Y}_j) \in \inputsetsampling \}\).
    If no sampling round occurs, set \(\RV R = 1\) and define the sampled output arbitrarily as a fixed element of \(\samplespace\).
    These choices do not affect the protocol's output, since the verifier rejects on this event.
    Let \(\mathsf{Abort}\) denote the event \(\{d = \mathsf{Rej}\}\).

\begin{theorem}\label{cor:completeness-soundness-selftest}
    Let \( (\nonlocalgame, \functionsampling)\) be a \( (\thresholdprobability,\mu,\varepsilon, \delta)\)-sampling self-test for \( \tau \) with \(\thresholdprobability > 0\). 
    Assume additionally that there exists an honest quantum strategy for \(\nonlocalgame\) with expected score at least \(\thresholdprobability\).
    Let \(N \geq 1\) be an integer and \(0 \leq \tilde \varepsilon \leq \varepsilon\).
    Then the protocol in \cref{fig:sampling-protocol} with parameters \(N, \tilde \varepsilon\) is a protocol for \((\nonlocalgame, \functionsampling)\) with completeness error at most
    \[
        \min\set*{1,\exp(-\frac{\tilde\varepsilon^2 N}{2\thresholdprobability}) + \exp(-\frac{\distributionquestions(\inputsetsampling)N}{8})}
    \] 
    and soundness error at most
    \[
        \min\left\{1, \sqrt{\frac{\ln 2}{\pi(\Gamma)N}} + \delta + (1-\delta)\min_{\eta \in J} \left\{\exp(-\frac{N (\Delta_\eta)^2}2) + \min\left\{{1, \frac{2\eta}{\pi(\Gamma)}}\right\}\right\}\right\}
    \]
    where \( \Delta_\eta = \eta \varepsilon - \tilde \varepsilon - (1-\eta)\paren*{\omega_\mu(\nonlocalgame) - \thresholdprobability}\) and \(J = \set*{ \eta \in [0,1] \colon \Delta_{\eta} \geq 0}\), against sequential strongly \(\mu\)-signaling quantum strategies.
\end{theorem}

\begin{proof}
    Consider the provers that play each round independently and that for each round use the honest quantum strategy from the assumption with expected score at least \( \thresholdprobability \).
    The probability that the verifier aborts in the protocol above when interacting with these provers is bounded by
    \begin{align*}
        \Pr[\mathsf{Abort}]
        &\leq \Pr[\sum_{j = 1}^{N} \RV{W}_j < (\thresholdprobability - \tilde\varepsilon)N] + \Pr[\RV{N}_\mathrm{sample} < \frac{\distributionquestions(\inputsetsampling)N}2].
    \end{align*}
For the honest strategy, the random variables \(\RV{W}_1, \dots, \RV{W}_{N}\) are independent and identically distributed with common expected score \(p = \E \RV W_j \geq \thresholdprobability\) where the expectation is over all randomness in one honest round.
    The verifier aborts if \(\sum_{j = 1}^{N} \RV{W}_j < \paren*{\thresholdprobability - \tilde\varepsilon}N\).
    For \(0 \leq \tilde \varepsilon \leq \thresholdprobability\), the Chernoff bound in \cref{thm:chernoff} gives
    \begin{align*}
        \Pr\bkt*{ \sum_{j = 1}^{N} \RV{W}_j < \paren*{\thresholdprobability - \tilde\varepsilon}N} &
        \leq \Pr[\sum_{j=1}^N \RV W_j \leq \paren*{1-\frac{\tilde \varepsilon}{\thresholdprobability}}pN] \\
        &\leq \exp(-\frac{\tilde\varepsilon^2 pN}{2\thresholdprobability^2})\leq \exp(-\frac{\tilde\varepsilon^2N}{2\thresholdprobability}).
    \end{align*}
    For \(\tilde\varepsilon = 0\), the bound is trivial; for \(\tilde \varepsilon \geq \thresholdprobability\), the strict lower-tail event is empty, so the bound holds as well.
    Let \(\RV{S}_j\) be \(\{0,1\}\)-valued random variables that indicate whether the \(j\)-th round is a sampling round, that is, whether \( (\RV{X}_j, \RV{Y}_j) \in \Gamma\) is true.
    Note that since the question pairs are independent across rounds, we get the following bound for the second summand by the Chernoff inequality:
    \begin{align*}
        \Pr\bkt*{\RV{N}_\mathrm{sample} < \frac{\pi(\Gamma)N}2} &\leq \Pr\bkt*{\sum_{i = 1}^{N} \RV{S}_i \leq \paren*{1 - \frac 12} \pi (\Gamma)N} \\
        &\leq \exp(-\frac{\pi(\Gamma) N}{8}).
    \end{align*}
    Thus, we get
    \[
    \Pr[\mathsf{Abort}] \leq \exp(-\frac{\tilde\varepsilon^2N}{2\thresholdprobability}) + \exp(-\frac{\pi(\Gamma) N}{8}).
    \]
    Consider now arbitrary provers using sequential strongly \(\mu\)-signaling strategies that do not necessarily play each round independently.

    Let \(\RV{Z}_j \coloneq s(\RV{A}_j, \RV{B}_j, \RV{X}_j, \RV{Y}_j)\) on the event \(\RV{S}_j = 1\). When \(\RV{S}_j = 0\), we define \(\RV Z_j = z_0\) for a fixed \(z_0 \in \samplespace\).
    We define two sub-probability distributions on the alphabet \(\Omega\) by
    \begin{align*}
        \nu(z) &\coloneq \Pr[\lnot\mathsf{Abort}, \RV{Z}_{\RV{R}} = z] \\
        \bar \nu(z) &\coloneq \E[\mathbbm{1}_{\lnot \mathsf{Abort}}\tau_{\RV{R}}(z)].
    \end{align*}
    If the verifier accepts with positive probability, then \(\nu / \Pr[\lnot \mathsf{Abort}]\) is the actual output distribution conditioned on the verifier not aborting, whereas \(\bar \nu / \Pr[\lnot \mathsf{Abort}]\) is the average, \emph{over accepted executions}, of the selected round's sample distribution conditioned on the question pair belonging to \(\Gamma\) and its preceding history.
    Furthermore, \(\Pr[\lnot\mathsf{Abort}]\tau\) is the ideal accepted-output subdistribution.
    The total variation distance between the ideal subdistribution \(\Pr[\lnot\mathsf{Abort}]\tau\) and the actual subdistribution \(\nu\) can be upper-bounded by the triangle inequality as follows:
    \[
        \totalvariationdistance(\nu, \Pr[\lnot\mathsf{Abort}]\tau) \leq \totalvariationdistance(\nu, \bar \nu) + \totalvariationdistance(\bar \nu, \Pr[\lnot\mathsf{Abort}]\tau).
    \]
    The first summand is upper-bounded by \(\sqrt{\ln 2 / (\pi(\Gamma)N)}\) in \cref{lem:technical-lemma-2}.
    Define the event
    \[
    \mathsf{Bad} \coloneq \set*{\totalvariationdistance\paren*{\tau_{\RV{R}}, \tau} > \delta}.
    \]
    Then, we can upper-bound the second summand as follows:
    \begin{align*}
        \totalvariationdistance(\bar \nu, \Pr[\lnot\mathsf{Abort}]\tau) &\leq \E\bkt*{\mathbbm{1}_{\lnot\mathsf{Abort}}\totalvariationdistance\paren*{\tau_{\RV{R}}, \tau}} \\
        &\leq \delta \Pr[\lnot\mathsf{Abort}, \lnot\mathsf{Bad}] + \Pr[\lnot\mathsf{Abort}, \mathsf{Bad}] \\
        &= \delta \Pr[\lnot \mathsf{Abort}] + (1-\delta) \Pr[\lnot \mathsf{Abort}, \mathsf{Bad}] \\
        &\leq \delta + (1-\delta)\Pr[\lnot \mathsf{Abort}, \mathsf{Bad}].
    \end{align*}
    The probability \(\Pr[\lnot\mathsf{Abort}, \mathsf{Bad}]\) is upper-bounded in \cref{lem:technical-lemma-1} by 
    \[
        \beta \coloneq \min_{\eta \in J} \left( \exp(-\frac{(\Delta_{\eta})^2N}{2}) + \min \set*{1,\frac{2\eta}{\pi(\Gamma)}}\right)
    \]
    where \(\Delta_{\eta} = \eta\varepsilon - \tilde\varepsilon - (1-\eta)\paren*{\omega_\mu(\nonlocalgame) - \thresholdprobability}\) and \(J \coloneq \set*{ \eta \in [0,1] \colon \Delta_{\eta} \geq 0}\).
    Because the real and ideal experiments agree on rejection, we get
    \begin{align*}
    \totalvariationdistance((d, z), (d, z_\mathrm{ideal})) &= \totalvariationdistance(\nu, \Pr[\lnot \mathsf{Abort}]\tau) \\
    &\leq \min\left\{1, \sqrt{\frac{\ln 2}{\pi(\Gamma)N}} + \delta + (1-\delta)\beta\right\}.
    \end{align*}
\end{proof}
We prove the missing technical lemmas.
\begin{lemma}\label{lem:technical-lemma-1}
    Let \( (\nonlocalgame, \functionsampling)\) be a \( (\thresholdprobability,\mu,\varepsilon, \delta)\)-sampling self-test for \( \tau \) and let \(\strategy\) be a sequential strongly \(\mu\)-signaling quantum strategy for \(N\) repetitions of the game.
    Then for every \( 0 \leq \tilde\varepsilon \leq \varepsilon\), 
        it holds that
        \begin{align*}
            \Pr[\lnot \mathsf{Abort}, \mathsf{Bad}] \leq \min_{\eta \in J} \left( \exp(-\frac{(\Delta_{\eta})^2N}{2}) + \min \set*{1,\frac{2\eta}{\pi(\Gamma)}}\right)
        \end{align*}
        where \(\Delta_{\eta} = \eta\varepsilon - \tilde\varepsilon - (1-\eta)\paren*{\omega_\mu(\nonlocalgame) - \thresholdprobability}\) and \(J \coloneq \set*{ \eta \in [0,1] \colon \Delta_{\eta} \geq 0}\).
\end{lemma}
\begin{proof}
    Define
    \[
        q_j \coloneq \E[\RV{W}_j \mid \RV{H}_{j-1}]
    \]
    to be the expected score in round \(j\) conditioned on the preceding history.
    Furthermore, we introduce a random variable \(\RV{G}_j\) for all \(j = 1, \dots, N\) that indicates whether the \(j\)-th round is a good round.
    We call a round \emph{good} if the conditional expected score defined above for this round is at least \(\thresholdprobability - \varepsilon\), i.e.,
    \[
    \RV{G}_j \coloneq \begin{cases}
        1 & q_j \geq \thresholdprobability - \varepsilon \\
        0 & \text{otherwise}
    \end{cases}.
    \]
    Observe that 
    \[
        q_j \leq \begin{cases}
            \omega_\mu(\nonlocalgame) & \RV{G}_j = 1 \\
            \thresholdprobability - \varepsilon & \RV{G}_j = 0
        \end{cases}
        = \RV{G}_j \omega_\mu(\nonlocalgame) + \paren*{\thresholdprobability - \varepsilon} \paren*{1-\RV{G}_j}
    \]
    by definition of the random variable \(\RV{G}_j\) and the fact that, conditioned on every positive-probability history, the strategy in the \(j\)-th round is strongly \(\mu\)-signaling.
    Now, we want to show that the probability of obtaining a high sum of scores while only a few rounds are good is small.
    That is, for \( 0 \leq \eta \leq 1\) we want to bound the probability of the event
    \[
        \mathsf{Bad}_\eta \coloneq \set*{ \sum_{j = 1}^{N} \RV{G}_j < (1-\eta)N, \sum_{j = 1}^{N} \RV{W}_j \geq (\thresholdprobability - \tilde\varepsilon) N}.
    \]
    To do this, define random variables
    \[
        \RV{M}_0 = 0, \RV{M}_j = \sum_{i = 1}^j \paren*{ \RV{W}_i - q_i} \quad j = 1, \dots, N.
    \]
    Observe that the sequence \(\RV{M}_0, \RV{M}_1, \dots, \RV{M}_{N}\) is a martingale with respect to another sequence \(\RV{H}_0, \RV{H}_1, \dots, \RV{H}_{N}\) since \(\RV{M}_i\) is determined by \(\RV{H}_0, \RV{H}_1, \dots, \RV{H}_i\) and
    \begin{align*}
        \E[\RV{M}_j \mid \RV{H}_0, \dots, \RV H_{j-1}] &= \E[\RV{M}_{j-1} + \RV{W}_j - q_j \mid \RV{H}_{j-1}] \\
        &= \RV{M}_{j-1} + \E[\RV{W}_j - q_j \mid \RV{H}_{j-1}] \\
        &= \RV{M}_{j-1}.
    \end{align*}
    The event \(\mathsf{Bad}_\eta\) implies that
    \begin{align*}
        \RV{M}_N &= \sum_{j = 1}^{N} \RV{W}_j - \sum_{j = 1}^{N} q_j \\
        &\geq \paren*{ \thresholdprobability - \tilde \varepsilon} N - (1-\eta) N \omega_\mu(\nonlocalgame) - \eta N\paren*{\thresholdprobability - \varepsilon} \\
        &= N \paren*{ \eta\varepsilon - \tilde \varepsilon} + (1-\eta)N \paren*{\thresholdprobability - \omega_\mu(\nonlocalgame)},
    \end{align*}
    where we used that on \(\mathsf{Bad}_\eta\), at most \((1-\eta)N\) rounds are good, and hence at least \(\eta N\) are non-good and therefore
    \[
        \sum_{j = 1}^{N} q_j \leq (1-\eta)N\omega_\mu(\nonlocalgame) + \eta N \paren*{\thresholdprobability - \varepsilon}.
    \]
    Thus, we showed that we can upper-bound the probability of \(\mathsf{Bad}_\eta\) by the probability of a martingale tail event:
    \[
        \Pr[\mathsf{Bad}_\eta] \leq \Pr[\RV{M}_N \geq N \Delta_\eta]
    \]
    where \(\Delta_\eta \coloneq \eta \varepsilon - \tilde \varepsilon - (1-\eta)\paren*{ \omega_\mu(\nonlocalgame) - \thresholdprobability}\).
    
    Also note that \[ \abs{\RV{M}_j - \RV{M}_{j-1}} = \abs{\RV{W}_j - q_j} \leq 1\] since \(\RV{W}_j, q_j \in [0,1]\).
    Then, by using Azuma's inequality, we can upper-bound the probability of the martingale tail event and in the case \(\Delta_\eta \geq 0\) we get
    \[
        \Pr[\mathsf{Bad}_\eta] \leq \exp(-\frac{(\Delta_\eta)^2}2N).
    \]
    Furthermore, a counting argument bounds the probability that the verifier does not abort, the event \(\mathsf{Bad}_\eta\) does not occur, and the selected sampling round is non-good.
    Since on the event \(\set{\lnot \mathsf{Abort}, \lnot\mathsf{Bad}_{\eta}}\) there are at most \(\eta N\) non-good rounds and at least \( \pi(\Gamma)  N/2\) sampling rounds and \(\RV{R}\) is chosen uniformly from the sampling rounds, it follows that
    \[
        \Pr[\lnot \mathsf{Abort}, \lnot\mathsf{Bad}_\eta, \RV{G}_{\RV R} = 0] \leq \min \set*{1, \frac{2\eta}{\pi(\Gamma)}} \Pr[\lnot \mathsf{Abort}, \lnot\mathsf{Bad}_\eta].
    \]
    Let us now consider the probability of not aborting and a randomly chosen sampling round being non-good.
    \begin{align*}
        \Pr[\lnot\mathsf{Abort}, \RV{G}_{\RV{R}} = 0] &= \Pr[\mathsf{Bad}_{\eta}, \lnot\mathsf{Abort}, \RV{G}_{\RV{R}} = 0] + \Pr[\lnot \mathsf{Bad}_{\eta},\lnot\mathsf{Abort}, \RV{G}_{\RV{R}} = 0] \\
        &\leq \Pr[\mathsf{Bad}_{\eta}] + \min\set*{1, \frac{2\eta}{\pi(\Gamma)}}\Pr[\lnot\mathsf{Abort}, \lnot\mathsf{Bad}_\eta] \\
        &\leq \exp(-\frac{(\Delta_\eta)^2N}2) + \min\set*{1, \frac{2\eta}{\pi(\Gamma)}}.
    \end{align*}

Observe that if the selected sampling round is good, then the distance between the induced sample distribution \(\tau_{\RV{R}}\) and the desired distribution \(\tau\) is \(\delta\)-small by the sampling self-test guarantee.
Additionally, it holds that \(\mathsf{Bad} \subseteq \{\RV{G}_{\RV{R}} = 0\}\).
Thus, we have
    \begin{align*}
    \Pr[\lnot\mathsf{Abort}, \mathsf{Bad}] \leq \Pr[\lnot\mathsf{Abort}, \RV{G}_{\RV{R}} = 0] \leq \exp(-\frac{(\Delta_\eta)^2N}2) + \min\set*{1,\frac{2 \eta}{\pi(\Gamma)}}.
    \end{align*}

    Choosing \(\eta \in [0,1]\) with \(\Delta_\eta \geq 0\) such that this upper bound is minimized gives us the statement.
    The set \(J= \set{\eta \in [0,1] \colon \Delta_\eta \geq 0}\) is non-empty since \(1 \in J\).
\end{proof}

\begin{lemma}\label{lem:technical-lemma-2}
    Let \((\nonlocalgame, \functionsampling)\) be a \((\thresholdprobability, \mu, \varepsilon, \delta)\)-sampling self-test for \(\tau\) and let \(\strategy\) be a sequential strongly \(\mu\)-signaling quantum strategy for \(N\) repetitions of the game.
    Then it holds that
    \[
        \totalvariationdistance(\nu, \bar \nu) \leq \sqrt{\frac{\ln 2}{\pi(\Gamma)N}}.
    \]
\end{lemma}
\begin{proof}
    Let
    \[
        \RV{S} \coloneq  (\mathbbm{1}_{(\RV{X}_1, \RV{Y}_1) \in \Gamma}, \cdots, \mathbbm{1}_{(\RV{X}_{N}, \RV{Y}_{N}) \in \Gamma})
    \]
    indicate the sampling rounds.
    Fix a realization \(\RV{S} = \sigma\) of positive probability, and let
    \[
        1 \leq j_1 < j_2 < \cdots < j_{k}\leq N
    \]
    be its sampling rounds.
    If \(k< \pi(\Gamma)N/2\), then the verifier rejects, and both conditional subprobability distributions vanish.
    We may therefore assume that \(k \geq \pi(\Gamma)N/2\). 
    Let \(\RV I \in [k]\) denote the position of the selected sampling round such that \(\RV R = j_{\RV I}\).

    For \(i \in [k]\), define
    \[
        \alpha_i \coloneq \Pr[\lnot\mathsf{Abort} \mid \RV{H}_{j_i - 1}, \RV{S} = \sigma]
    \]
    and define the probability distributions
    \[
        Q_i(z) \coloneq \Pr[\RV{Z}_{j_i} = z \mid \RV{H}_{j_i-1}, \RV{S} = \sigma]
    \]
    and
    \[
        \bar Q_i(z) \coloneq \Pr[\RV{Z}_{j_i} = z \mid \RV{H}_{j_i-1}, \RV{S} = \sigma, \lnot\mathsf{Abort}].
    \]
    When \(\alpha_i = 0\), set \(\bar Q_i = Q_i\).
    Since \(\RV{R}\) is chosen uniformly among the \(k\) sampling rounds, we have
    \[
        \Pr[\lnot\mathsf{Abort}, \RV Z_{\RV{R}} = z \mid \RV{S} = \sigma] = \frac{1}{k} \sum_{i = 1}^{k} \E[\alpha_{i} \bar Q_{i}(z) \mid \RV{S} = \sigma].
    \]
    Moreover, because \(Q_{i}(z)\) is determined by \(\RV{H}_{j_i-1}\) and \(\RV{S} = \sigma\), it follows that
    \[
        \E[\mathbbm{1}_{\lnot\mathsf{Abort}}Q_{i}(z) \mid \RV{S} = \sigma] = \E[\alpha_{i} Q_{i}(z) \mid \RV{S} = \sigma].
    \]
    Convexity of total variation distance therefore gives
    \begin{align*}
    &\totalvariationdistance(\Pr[\lnot\mathsf{Abort}, \RV{Z}_{\RV{R}} = \cdot \mid \RV{S}= \sigma], \E[\mathbbm{1}_{\lnot\mathsf{Abort}}Q_{\RV{I}}(\cdot) \mid \RV{S} = \sigma]) \\
    &\leq \frac{1}{k} \sum_{i = 1}^{k} \E[\alpha_{i} \totalvariationdistance(\bar Q_{i}, Q_i) \mid \RV{S} = \sigma].
    \end{align*}
    Pinsker's inequality and Cauchy-Schwarz imply that the right-hand side is at most
    \[
        \frac 1{k} \sqrt{ \paren*{ \sum_{i = 1}^{k} \E[\alpha_{i} \mid \RV{S} = \sigma]}\paren*{ \frac{\ln 2}{2} \sum_{i = 1}^{k} \E[\alpha_{i} D(\bar Q_{i} \Vert Q_{i}) \mid \RV{S} = \sigma]}}.
    \]
    By the tower property,
    \[
        \E[\alpha_{i} \mid \RV{S} = \sigma] = \Pr[\lnot\mathsf{Abort} \mid \RV{S} = \sigma] \leq 1.
    \]
    Furthermore, decomposing the conditional mutual information according to acceptance gives
    \begin{align*}
        I(\mathbbm{1}_{\lnot\mathsf{Abort}} : \RV{Z}_{j_i} \mid \RV{H}_{j_i - 1}, \RV{S} = \sigma) &= \E[\alpha_i D(\bar Q_i \Vert Q_i)  + (1-\alpha_i)D(P_{\RV{Z}_{j_i} \mid \RV{H}_{j_i -1}, \RV{S} = \sigma, \mathsf{Abort}} \Vert Q_i) \mid \RV{S} = \sigma] \\
        &\geq \E[\alpha_{i} D(\bar Q_{i} \Vert Q_{i}) \mid \RV{S} = \sigma].
    \end{align*}
    
    Since \(\RV{Z}_{j_i}\) is a function of the transcript of the \(j_i\)-th round, data processing and the chain rule give
    \begin{align*}
        \sum_{i = 1}^{k} I(\mathbbm{1}_{\lnot\mathsf{Abort}} : \RV{Z}_{j_i} \mid \RV{H}_{j_i-1}, \RV{S} = \sigma)
        &\leq \sum_{j = 1}^{N} I(\mathbbm{1}_{\lnot\mathsf{Abort}} : (\RV{A}_j, \RV{B}_j, \RV{X}_j, \RV{Y}_j) \mid \RV{H}_{j-1}, \RV{S} = \sigma)\\
        &= I(\mathbbm{1}_{\lnot\mathsf{Abort}} : \RV{H}_{ N} \mid \RV{S} = \sigma) \\
        &\leq H(\mathbbm{1}_{\lnot\mathsf{Abort}} \mid \RV{S} = \sigma) \leq 1.
    \end{align*}
    Consequently,
    \[
    \totalvariationdistance(\Pr[\lnot\mathsf{Abort}, \RV{Z}_{\RV{R}} = \cdot \mid \RV{S} = \sigma], \E[\mathbbm{1}_{\lnot\mathsf{Abort}}Q_{\RV{I}}(\cdot) \mid \RV{S} = \sigma]) \leq \sqrt{\frac{\ln2}{2k}} \leq \sqrt{\frac{\ln 2}{\pi(\Gamma)N}}.
    \]

    It remains to identify \(Q_i\) with the distribution \(\tau_{j_i}\).
    Because the verifier's questions are sampled freshly and independently across rounds, the future components of \(\RV{S}\) are independent of \((\RV{Z}_{j_i}, \RV S_{j_i})\) conditional on \(\RV{H}_{j_i-1}\), while the past components are already determined by \(\RV{H}_{j_i-1}\).
    Therefore, on the event \(\RV{S}_{j_i} = 1\)
    \[
        Q_{i}(z) = \Pr[\RV{Z}_{j_i}=z \mid \RV{H}_{j_i-1}, \RV{S} = \sigma] = \Pr[\RV{Z}_{j_i} = z \mid \RV{H}_{j_i-1}, \RV{S}_{j_i} = 1] = \tau_{j_i}(z).
    \]

    Finally, averaging over \(\RV{S}\) and using convexity of total variation shows
    \[
        \totalvariationdistance(\nu, \bar \nu) \leq \sqrt{\frac{\ln 2}{\pi(\Gamma)N}}.
    \]
    \end{proof}

%% file: hamiltonian-sampling-game.tex
\section{Hamiltonian Sampling Game}\label{sec:HSamplingGame}

Consider a \(k\)-local XZ-Hamiltonian of the form
\[
    H = \sum_{\ell = 1}^m \gamma_\ell H_\ell
\]
acting on \(n\) qubits, where \(m \geq 1\) and \(\gamma_\ell \in \R\setminus\set{0}\) for every \(\ell \in [m]\).
We define the Hamiltonian Sampling Game for \(H\) in \cref{sec:definition-hamiltonian-sampling-game}. 
It is based on the Hamiltonian Game in \cite{grilo2017simple,metger2024succinct}.
More specifically, we combine the Energy Test of \cite{grilo2017simple} with the Pauli Braiding Test and Mixed-vs-Pure Basis Test used in \cite{metger2024succinct}. 
Together, they certify that a low-energy state can be extracted from Bob's register, with Pauli corrections determined by Alice's answer.
We add a subgame for sampling.
Here, Alice is again instructed to teleport a ground state, but Bob is instructed to measure the state in the $Z$ basis.
The verifier selects one of the four subgames with probabilities \(p_\mathrm{PBT}, p_\mathrm{MVP}, p_\mathrm{ET}, p_\mathrm{Samp} > 0\), respectively, satisfying
\[
    p_\mathrm{PBT} + p_\mathrm{MVP} + p_\mathrm{ET} + p_\mathrm{Samp} = 1.
\]

We analyze the subgames and their interplay for strongly \(\mu\)-signaling strategies in \cref{sec:analysis-subgames}.
In particular, we adapt the compiled game analyses of the Pauli Braiding Test and Mixed-vs-Pure Basis Test from \cite{metger2024succinct} by replacing computational indistinguishability with strong \(\mu\)-signaling and tracking the resulting dependence on \(\mu\).

In \cref{sec:hamiltonian-sampling-test} we show that the Hamiltonian Sampling Game satisfies the definition of a sampling self-test.
Combining this low-energy guarantee with the reduction from \(\sampbqp\) to local XZ-Hamiltonians yields sampling self-tests for \(\sampbqp\) distributions.

\subsection{Definition of Hamiltonian Sampling Game}\label{sec:definition-hamiltonian-sampling-game}
We now describe the Hamiltonian Sampling Game in more detail in \cref{fig:Hamiltonian-Sampling-Game}.
We use \(H_\ell\) for both the Pauli operator and its corresponding question string.
We regard the pure-basis labels \(X,Z\) and the mixed-basis strings in \(\set{I,X,Z}^n\) as distinct question types.
The game itself consists of multiple subgames: the Pauli Braiding Test (PBT), the Mixed-vs-Pure Basis Test (MVP), the Energy Test (ET), and the Sampling Test (Samp).
In the Magic Square game below, cells are numbered from left to right and top to bottom, and each requested row or column is listed in increasing cell order.
In the honest strategy, Alice and Bob share EPR pairs, and Alice teleports a ground state of the Hamiltonian to Bob.
For strongly \(\mu\)-signaling strategies, the analysis establishes that the Pauli Braiding Test and Mixed-vs-Pure Basis Test certify Bob's measurements up to isometry.
Combined with the Energy Test, this implies that the extracted state, after applying the Pauli corrections determined by Alice's answer, has low energy.
The Sampling Test uses the same teleportation question for Alice as in the Energy Test and the same \(Z\)-basis question as in the Pauli Braiding Test and Mixed-vs-Pure Basis Test for Bob to get samples from this extracted state.
The sampling rule outputs \(z = v \oplus u_x\) where \((u_x, u_z)\) is Alice's answer and \(v\) is Bob's answer.

\begin{figure}
\begin{longfbox}
\paragraph{Pauli Braiding Test (PBT).} The verifier picks \(a,b\) uniformly at random from \(\set{0,1}^n\).
\begin{itemize}
    \item \textbf{(Commutation Test)} If \(a\cdot b = 0\), the verifier does the following.
    \begin{itemize}
        \item The verifier sends \((\mathrm{com},a,b)\) to Alice and receives bits \( (u_a, u_b) \in \set{0,1}^2\).
        \item The verifier samples \(W \in \set{X,Z}\) uniformly at random, sends \(W\) to Bob, and receives \(v\in \set{0,1}^n\).
        \item If \(W = Z\), accept iff \( \prod_{i : a_i =1} (-1)^{v_i} = (-1)^{u_a}\).
        If \(W = X\), accept iff \( \prod_{i : b_i=1} (-1)^{v_i} = (-1)^{u_b}\).
    \end{itemize}
    \item \textbf{(Anticommutation Test)} If \(a\cdot b = 1\), the verifier plays a version of the Mermin-Peres Magic Square game where Alice is asked a row/column (\(3\) cells), and Bob is asked one cell.
    \begin{itemize}
        \item The verifier chooses a cell index \(j \in \set{1,\dots,9}\) uniformly at random.
        Then she chooses uniformly at random a row or a column of the \(3 \times 3\) grid that contains cell \(j\).
        Let \((i_1, i_2, i_3)\) be the indices of the three cells in that chosen row/column (one equals \(j\)).
        \item The verifier sends \( (\mathrm{MS}, a, b, i_1, i_2, i_3)\) to Alice and receives bits \( u_1, u_2, u_3 \in \set{0,1}\).
        If \(j = 2\) (resp.~\(j=4\)), the verifier sends \(Z\) (resp.~\(X\)) to Bob and receives \(v \in \set{0,1}^n\).
        Otherwise the verifier sends \( (\mathrm{MS}, a,b,j)\) to Bob and receives \(v \in \{0,1\}\).
        \item
        If Alice was asked a row (resp.~column), the verifier rejects if \(u_1 \oplus u_2 \oplus u_3 = 1\) (resp.~\(u_1 \oplus u_2 \oplus u_3 = 0\)). 
        If the verifier has not rejected, then if \(j = 2\) the verifier accepts if \(\prod_{i \colon a_i = 1}(-1)^{v_i}\) equals \((-1)^{u_2}\) if Alice was asked a row, or \((-1)^{u_1}\) if Alice was asked a column.
        If \(j = 4\), the verifier accepts if \(\prod_{i \colon b_i = 1}(-1)^{v_i}\) equals \((-1)^{u_1}\) if Alice was asked a row, or \((-1)^{u_2}\) if Alice was asked a column.
        In all other cases, the verifier accepts if \(v = u_k\) for the (unique) \(k \in \{1,2,3\}\) such that \(i_k = j\).
    \end{itemize}
\end{itemize}

\paragraph{Mixed-vs-Pure Basis Test (MVP).} The verifier samples \(b \sample \{0,1\}\), \(W \sample \{X,Z\}\), and \( \ell \in [m]\) uniformly.
If \(b = 0\), then the verifier sends \(W\) to both Alice and Bob and accepts if Alice's answer \(u\in \{0,1\}^n\) coincides with Bob's answer \(v\in \{0,1\}^n\).
If \(b = 1\), then the verifier sends \(W\) to Alice and \(H_\ell\) to Bob and accepts if for every position \( i \in \set{1,\dots,n}\) where \((H_\ell)_i = W\), it holds that Alice's answer \(u\in \{0,1\}^n\) and Bob's answer \(v\in \{0,1\}^n\) coincide in position \(i\).

\paragraph{Energy Test (ET).} The verifier samples a Hamiltonian term \(H_\ell\) uniformly at random, sends \((\mathrm{Teleport})\) to Alice and \(H_\ell \in \set{I,X,Z}^n\) to Bob.
Alice answers with \( u_x, u_z \in \set{0,1}^n\) and Bob answers with \( v \in \set{0,1}^n\).
The verifier sets \(s_i = 0\) if \((H_\ell)_i = I\), \(s_i = v_i \oplus (u_x)_i\) if \((H_\ell)_i = Z\), and \(s_i = v_i \oplus (u_z)_i\) if \( (H_\ell)_i = X\).
The verifier accepts if \( \prod_{i = 1}^n (-1)^{s_i} \neq \sign(\gamma_\ell)\), otherwise rejects with probability \( \frac{ \abs{\gamma_\ell}}{\max_{\tilde\ell} \abs{\gamma_{\tilde\ell}}}\) and accepts with the remaining probability.

\paragraph{Sampling Test (Samp).} The verifier sends \( (\mathrm{Teleport})\) to Alice and \(Z\) to Bob.
Alice answers with \(u_x, u_z \in \{0,1\}^n\) and Bob answers with \( v \in \{0,1\}^n\). The verifier always accepts and outputs the sample \(z = v \oplus u_x\).
\end{longfbox}
\caption{Hamiltonian Sampling Game with subgames PBT, MVP, ET, and Samp chosen with positive probabilities \(p_\mathrm{PBT}\), \(p_\mathrm{MVP}\), \(p_\mathrm{ET}\), \(p_\mathrm{Samp}\), respectively.}
\label{fig:Hamiltonian-Sampling-Game}
\end{figure}

\subsection{Analysis of Subgames}\label{sec:analysis-subgames}
Alice and Bob can win the Pauli Braiding Test and the Mixed-vs-Pure Basis Test perfectly if Alice and Bob share \(n+1\) EPR pairs, and Bob measures his share according to the input.
That is, Bob measures his last \(n\) qubits in the \(Z\) basis (resp. \(X\) basis) when receiving question \(Z\) (resp. \(X\)). When receiving input \(H_\ell \in \{I,X,Z\}^n\), he measures in the basis given by \(H_\ell\), that is, he measures the \((i+1)\)-th qubit in the basis indicated by the input at position \(i\).
At positions where \((H_\ell)_i = I\), Bob outputs \(0\) without measuring the corresponding qubit.
In the Mixed-vs-Pure Basis Test, Alice measures her last \(n\) qubits in the \(Z\) basis (resp.~\(X\) basis) when receiving question \(Z\) (resp.~\(X\)).
When receiving the question \( (\mathrm{com},a,b)\), Alice measures \( \sigma_Z(a)\) and \( \sigma_X(b)\) on her last \(n\) qubits. 
In the Anticommutation Test, Alice and Bob act according to the strategy specified by \Cref{tab1} where operators before the tensor product act on the first qubit (from the first EPR pair) and operators after the tensor product act on the last \(n\) qubits.
That is, Alice measures the three \((n+1)\)-qubit observables associated with the requested cells \( (i_1, i_2, i_3)\) in the following grid.
Bob measures his last \(n\) qubits in the \(X\) (resp. \(Z\)) basis when he receives a pure-basis question \(X\) (resp. \(Z\)), and in all other cases  he uses the same strategy as honest Alice, except that he only measures a single cell instead of three.

\begin{table}[ht]
\centering
$\begin{array}{|c|c|c|}
\hline
\sigma_Z\otimes \sigma_I^{\otimes n} & \sigma_I\otimes \sigma_Z(a) & \sigma_Z\otimes \sigma_Z(a)\\
\hline
\sigma_I\otimes \sigma_X(b) & \sigma_X\otimes \sigma_I^{\otimes n} & \sigma_X\otimes \sigma_X(b)\\
\hline
-\sigma_Z\otimes \sigma_X(b) & -\sigma_X\otimes \sigma_Z(a) & -\sigma_Z\sigma_X\otimes \sigma_Z(a)\sigma_X(b)\\
\hline
\end{array}$
\caption{Strategy for Anticommutation Test}\label{tab1}
\end{table}

We will now analyze the subgames to determine the sample distribution of strategies that succeed with high probability.
This will enable us in the end to infer information about the strategy used in the Sampling Test which we will subsequently use to prove that the Hamiltonian Sampling Game is a sampling self-test.

For the analysis, we consider a family of \(k\)-local XZ-Hamiltonians \( \set{H^{(\lambda)}}_{\lambda \in \N}\).
We consider the family of Hamiltonian Sampling Games \( \set{\nonlocalgame^{(\lambda)}}_{\lambda \in \N}\) where \( \nonlocalgame^{(\lambda)} \coloneq \nonlocalgame(H^{(\lambda)}, p^{(\lambda)}_\mathrm{PBT}, p^{(\lambda)}_\mathrm{MVP}, p^{(\lambda)}_\mathrm{ET}, p^{(\lambda)}_\mathrm{Samp})\) denotes the Hamiltonian Sampling Game corresponding to the Hamiltonian \(H^{(\lambda)}\) where the verifier and the provers play Pauli Braiding Test with probability \(p_\mathrm{PBT}^{(\lambda)}\), Mixed-vs-Pure Basis Test with probability \( p_\mathrm{MVP}^{(\lambda)}\), Energy Test with probability \(p_\mathrm{ET}^{(\lambda)}\), and the Sampling Test with probability \( p_\mathrm{Samp}^{(\lambda)}\).
Further, we will consider a strongly \( \mu\)-signaling quantum strategy \( \strategy = \paren*{ \set{\povmalice^{(\lambda)}_{x,a}}, \set{\povmbob^{(\lambda)}_{y,b}}, \set{\rho^{(\lambda)}}}\).
We will use the notation \( \rho^{(\lambda)}_{x,a} \coloneq \tr_A[\povmalice^{(\lambda)}_{x,a} \rho^{(\lambda)} (\povmalice^{(\lambda)}_{x,a})^\dagger]\) and we denote by \(\rho_x^{(\lambda)} \coloneq \sum_a \rho_{x,a}^{(\lambda)}\) Bob's normalized state after Alice receives question \(x\), averaged over her answer.
We introduce the following binary observables for Bob:
\begin{itemize}
    \item \( W^{(\lambda)}(a) \coloneq \sum_{v \in \{0,1\}^{n^{(\lambda)}}} (-1)^{a \cdot v} N^{(\lambda)}_{W, v}\) for question \(W \in \{X,Z\}\)
    \item \( \widehat{H^{(\lambda)}_\ell}(a) \coloneq \sum_{v \in \{0,1\}^{n^{(\lambda)}}} (-1)^{a \cdot v} N^{(\lambda)}_{H^{(\lambda)}_\ell, v}\) for question \( H^{(\lambda)}_\ell \in \{I, X, Z\}^{n^{(\lambda)}}\)
    \item \( \widehat{H_\ell^{(\lambda),W}}(a) \coloneq \sum_{v \in \{0,1\}^{n^{(\lambda)}}} (-1)^{w \cdot v} N^{(\lambda)}_{H^{(\lambda)}_\ell, v}\) where \( w_i = 1 \) iff \( (H^{(\lambda)}_\ell)_i = W\) and \(a_i = 1\) for \(W \in \{X,Z\}\) and \( H^{(\lambda)}_\ell \in \{I, X, Z\}^{n^{(\lambda)}}\)
\end{itemize}
We assume that \(N^{(\lambda)}_{H^{(\lambda)}_\ell, v} = 0\) whenever there exists an index \(i \in [n^{(\lambda)}]\) where \( (H_\ell^{(\lambda)})_i = I\) but \(v_i = 1\) since the verifier ignores all indices for which \((H_\ell^{(\lambda)})_i = I\).
Additionally, observe that \(W^{(\lambda)}(a)\) is Hermitian and satisfies \( W^{(\lambda)}(a)^2 = I\).
Moreover, the family \( \set{W^{(\lambda)}(w)}_{w \in \{0,1\}^{n^{(\lambda)}}}\) is \emph{exactly linear}:
\[
    W^{(\lambda)}(a)W^{(\lambda)}(b) = W^{(\lambda)}(a+b) \quad \text{for all \(a,b \in \{0,1\}^{n^{(\lambda)}}\)}
\]
where \(+\) is bitwise XOR (addition in \( \mathbb{F}_2^{n^{(\lambda)}}\)).

\paragraph{Pauli Braiding Test, Mixed-vs-Pure Basis Test, and efficient extraction.} 
We will analyze the Pauli Braiding Test and the Mixed-vs-Pure Basis Test with respect to strongly \( \mu\)-signaling strategies and show efficient extractability of Bob's action.
Note that \cite{metger2024succinct} already proved rigidity statements about these tests in the computational setting with the assumption that Bob's reduced states for different Alice questions are computationally indistinguishable.
By using the strongly \(\mu\)-signaling property instead, these results hold for more general strategies and thus apply to both nonlocal quantum strategies that are \(0\)-signaling and efficient strategies for the compiled game. 
We will highlight the proof changes.

First, playing the Mixed-vs-Pure Basis Test nearly optimally shows that Bob's observables \( W^{(\lambda)}(u)\) approximately commute with \( \rho^{(\lambda)}_W\).

\begin{lemma}[Pauli Twirl {\cite[Lemma 6.2]{metger2024succinct}}]\label{lem:pauli-twirl}
    Suppose, for all \( \lambda \in \N\), a strongly \(\mu\)-signaling quantum strategy succeeds with probability \( 1 - \varepsilon(\lambda)\) in the Mixed-vs-Pure Basis Test of \( \mathcal{G}^{(\lambda)}\).
    Then, for all \( u \in \set{0,1}^{n^{(\lambda)}}\) and \( W \in \set{X,Z}\) it holds that
    \[
        \norm{W^{(\lambda)}(u) \rho^{(\lambda)}_WW^{(\lambda)}(u) - \rho^{(\lambda)}_W}_1 \leq \bigO(\sqrt{\varepsilon(\lambda)}).
    \]
\end{lemma}

Furthermore, playing the Pauli Braiding Test nearly optimally shows that Bob's \( Z^{(\lambda)}(a)\), \( X^{(\lambda)}(b)\) observables approximately satisfy the Pauli relations.

\begin{lemma}[Pauli relation {\cite[Lemma 6.3]{metger2024succinct}}]\label{lmm:main}
    Suppose, for all \( \lambda \in \N\), a strongly \(\mu\)-signaling quantum strategy succeeds with probability \( 1 - \varepsilon(\lambda)\) in the Pauli Braiding Test.
    Then, for any Alice question \( q \in \inputsetalice^{(\lambda)}\), we get
    \[
    \E_{a,b \in \{0,1\}^{n^{(\lambda)}}} \norm{Z^{(\lambda)}(a) X^{(\lambda)}(b) - (-1)^{a \cdot b} X^{(\lambda)}(b) Z^{(\lambda)}(a)}_{ \rho^{(\lambda)}_{q}}^2 \leq \bigO(\varepsilon(\lambda) + \mu(\lambda)).
    \]
\end{lemma}

The proof is based on the combination of Commutation and Anticommutation Tests.

\begin{lemma}[Anticommutation Test {\cite[Lemma 6.4]{metger2024succinct}}]\label{lem:anti-commutation}
    Suppose, for all \( \lambda \in \N\), a strongly \( \mu\)-signaling quantum strategy succeeds with probability \( 1 - \varepsilon_{a,b}(\lambda)\) in the Anticommutation Test of \( \nonlocalgame^{(\lambda)}\) with input \(a,b\) satisfying \(a \cdot b = 1\).
    Then, for any Alice question \( q \in \inputsetalice^{(\lambda)}\), we get
    \[
    \norm{\{Z^{(\lambda)}(a), X^{(\lambda)}(b)\}}_{\rho^{(\lambda)}_q}^2 \leq \bigO(\varepsilon_{a,b}(\lambda) + \mu(\lambda)).
    \]
\end{lemma}
\begin{proof}
    The compiled-game version of this statement was established in \cite[Lemma 6.4]{metger2024succinct}, using the Magic Square argument of \cite[Theorem 6.7]{cui2026computational}.
    We follow the latter proof, replacing the applications of computational indistinguishability in \cite[Lemma 6.5, Theorem 6.7]{cui2026computational} by the strongly \(\mu\)-signaling condition.

    Fix \(\lambda, a,b\).
    Let \(B_j\) denote Bob's binary observable associated with the cell \(j\) with \(B_2 = Z^{(\lambda)}(a)\) and \(B_4 = X^{(\lambda)}(b)\).
    For all other cells \(j \notin \set{2,4}\), define
    \[
        B_j = N^{(\lambda)}_{(\mathrm{MS},a,b,j),0} - N^{(\lambda)}_{(\mathrm{MS},a,b,j),1}.
    \]
    Let \(r_t,c_t\) denote Alice's questions for row \(t\) and column \(t\), respectively.
    For a row or column question \(i\), let \((s_1,s_2,s_3)\) be its cell indices, and let \(d_i = 0\) for a row and \(d_i = 1\) for a column.
    In particular, the strongly \(\mu\)-signaling condition gives
    \[
    \norm{B_{s_1}B_{s_2} - (-1)^{d_i}B_{s_3}}_{\rho^{(\lambda)}_k}^2 \leq \norm{B_{s_1}B_{s_2} - (-1)^{d_i}B_{s_3}}^2_{\rho_i^{(\lambda)}} + \bigO(\mu(\lambda))
    \]
    for every Alice question \(k\), replacing the corresponding change of state in the cited proof.
    Furthermore, it follows that
    \begin{align*}
        \norm{B_2 B_4 + B_1 B_9 B_5}_{\rho^{(\lambda)}_{q}}^2 &\leq \norm{B_2B_4+B_1B_9B_5}_{\rho^{(\lambda)}_{r_2}}^2 + \bigO(\mu(\lambda)) \\
        \norm{B_4 B_2 - B_1 B_9 B_5}_{\rho^{(\lambda)}_{q}}^2 &\leq \norm{B_4B_2-B_1B_9B_5}_{\rho^{(\lambda)}_{c_2}}^2 + \bigO(\mu(\lambda))
    \end{align*}
    for every Alice question \(q\), replacing the changes of state at the end of \cite[Theorem 6.7]{cui2026computational}.
    With these substitutions, the statement follows.
\end{proof}

\begin{lemma}[Commutation Test {\cite[Lemma 6.5]{metger2024succinct}}] \label{lem:commutation}
    Suppose, for all \( \lambda \in \N\), a strongly \( \mu\)-signaling quantum strategy succeeds with probability at least \( 1 - \varepsilon_{a,b}(\lambda)\) in the Commutation Test of \( \nonlocalgame^{(\lambda)}\) with input \( a,b\) satisfying \(a \cdot b = 0\).
    Then, for any Alice question \( q \in \inputsetalice^{(\lambda)}\), we get
    \[
        \norm{[Z^{(\lambda)}(a),X^{(\lambda)}(b)]}_{\rho^{(\lambda)}_q}^2 \leq \bigO(\varepsilon_{a,b}(\lambda) + \mu(\lambda)).
    \]
\end{lemma}
\begin{proof}
    In \cite[Lemma 23]{natarajan2023bounding} it was proven that 
    \[
        \norm{[Z^{(\lambda)}(a), X^{(\lambda)}(b)]}_{\rho^{(\lambda)}_{(\mathrm{com},a,b)}}^2 \leq \bigO(\varepsilon_{a,b}(\lambda)).
    \]
    By using the strongly \(\mu\)-signaling property (instead of computational indistinguishability) the statement follows since
    \[
        \norm{[Z^{(\lambda)}(a),X^{(\lambda)}(b)]}_{\rho^{(\lambda)}_q}^2 \leq \norm{[Z^{(\lambda)}(a), X^{(\lambda)}(b)]}_{\rho^{(\lambda)}_{(\mathrm{com},a,b)}}^2 + 2\mu(\lambda).
    \]
\end{proof}

\begin{proof}[Proof of \cref{lmm:main}]
    Consider a fixed pair \(a,b\), and let \( \varepsilon_{a,b}(\lambda)\) be the probability of failing the corresponding test (Commutation or Anticommutation, depending on \( a \cdot b\)) on \( Z^{(\lambda)}(a), X^{(\lambda)}(b)\), so that \( \E_{a,b} \varepsilon_{a,b}(\lambda) = \varepsilon(\lambda)\).
    Then, \cref{lem:commutation,lem:anti-commutation} imply that
    \[
    \norm{Z^{(\lambda)}(a) X^{(\lambda)}(b) - (-1)^{a \cdot b}X^{(\lambda)}(b)Z^{(\lambda)}(a)}_{\rho^{(\lambda)}_q}^2 \leq \bigO(\varepsilon_{a,b}(\lambda) + \mu(\lambda)).
    \]
    Averaging over \(a,b\) and using \(\E_{a,b} \varepsilon_{a,b}(\lambda) = \varepsilon(\lambda)\) gives
    \[
    \E_{a,b} \norm{Z^{(\lambda)}(a) X^{(\lambda)}(b) - (-1)^{a \cdot b} X^{(\lambda)}(b) Z^{(\lambda)}(a)}_{\rho^{(\lambda)}_{q}}^2 \leq \bigO(\varepsilon(\lambda) + \mu(\lambda))
    \]
    as desired.
\end{proof}

Now, we want to jointly consider the Pauli Braiding Test and the Mixed-vs-Pure Basis Test.
We first state an auxiliary lemma.

\begin{lemma}[{\cite[Lemma~\(6.11\)]{metger2024succinct}}]\label{lemma:aux1}
Suppose that, for all \( \lambda \in \N\), a strongly \( \mu\)-signaling quantum strategy succeeds in each of the Pauli Braiding Test and the Mixed-vs-Pure Basis Test of \( \nonlocalgame^{(\lambda)}\) with probability at least \( 1 - \varepsilon(\lambda)\).
Then, for any Alice question \( q \in \inputsetalice^{(\lambda)}\), we have
\[
    \E_{\ell \in [m^{(\lambda)}]} \E_{a \in \set{0,1}^{n^{(\lambda)}}} \norm{\widehat{H^{(\lambda)}_\ell}(a) - X^{(\lambda)}(x)Z^{(\lambda)}(z)}_{\rho^{(\lambda)}_q}^2 \leq \bigO(\sqrt{\varepsilon(\lambda)} + \mu(\lambda)),
\]
where \(x_i = a_i \delta_{(H^{(\lambda)}_\ell)_i, X}\) and \(z_i = a_i \delta_{(H^{(\lambda)}_\ell)_i, Z}\).
\end{lemma}
\begin{proof}
We follow the proof of \cite[Lemma 6.11]{metger2024succinct} replacing applications of computational indistinguishability by the strongly \(\mu\)-signaling condition.
In particular, the strongly \(\mu\)-signaling condition gives
\[
    \abs{\tr[(\widehat{H^{(\lambda)}_\ell}(a) - X^{(\lambda)}(x)Z^{(\lambda)}(z))^\dagger(\widehat{H^{(\lambda)}_\ell}(a) - X^{(\lambda)}(x)Z^{(\lambda)}(z))(\rho^{(\lambda)}_q - \rho^{(\lambda)}_Z)]} \leq \bigO(\mu(\lambda)).
\]
We conclude that
\begin{multline*}
\E_{\ell \in [m^{(\lambda)}]} \E_{a \in \{0,1\}^{n^{(\lambda)}}} \norm{\widehat{H^{(\lambda)}_\ell}(a) - X^{(\lambda)}(x)Z^{(\lambda)}(z)}_{\rho^{(\lambda)}_q}^2 \\
\leq \E_{\ell \in [m^{(\lambda)}]} \E_{a \in \{0,1\}^{n^{(\lambda)}}} \norm{\widehat{H^{(\lambda)}_\ell}(a) - X^{(\lambda)}(x)Z^{(\lambda)}(z)}_{\rho^{(\lambda)}_Z}^2 + \bigO(\mu(\lambda)).
\end{multline*}
Continuing as in the cited proof, also using the strongly \(\mu\)-signaling condition for the change from \(\rho_Z^{(\lambda)}\) to \(\rho_X^{(\lambda)}\), the statement follows.
\end{proof}

Next, we prove that one can \emph{efficiently} extract the action of Bob into single-qubit operators.
This can be seen by combining \cite[Theorem 3.1, Lemma 3.3]{metger2024succinct} and observing that one can efficiently extract.
\begin{lemma}[Pauli Extraction] \label{lmm:pauli-extraction}
    Suppose that, for all \( \lambda \in \N\), a strongly \(\mu\)-signaling quantum strategy succeeds with probability at least \( 1 - \varepsilon(\lambda)\) in the Pauli Braiding Test and in the Mixed-vs-Pure Basis Test of \( \nonlocalgame^{(\lambda)}\).
    Then, for every \( \lambda \in \N\), there exists a Hilbert space \( \mathcal{H}_\mathrm{aux}^{(\lambda)}\) and an isometry \( V^{(\lambda)} \colon \mathcal{H}_B^{(\lambda)} \to \C^{2^{n^{(\lambda)}}} \otimes \mathcal{H}_\mathrm{aux}^{(\lambda)}\) such that for every Alice question \( q \in \inputsetalice^{(\lambda)}\) and arbitrary distribution \( \nu^{(\lambda)}\) over \( \set{0,1}^{n^{(\lambda)}} \times \set{0,1}^{n^{(\lambda)}}\) we get
    \begin{equation}\label{eq:conclusion_mu}
    \E_{(a,b) \sim \nu^{(\lambda)}} \norm{X^{(\lambda)}(a) Z^{(\lambda)}(b) - (V^{(\lambda)})^\dagger(\sigma_X(a) \sigma_Z(b) \otimes I)V^{(\lambda)}}_{\rho^{(\lambda)}_q}^2 \leq \bigO(\sqrt{\varepsilon(\lambda)} + \mu(\lambda)).
    \end{equation}
    Moreover, if the families of projective measurements \(\set*{N^{(\lambda)}_{X,v}}_v\) and \(\set*{N^{(\lambda)}_{Z,v}}_v\) are QPT-measurable, then \(\set{V^{(\lambda)}}_{\lambda \in \N}\) is efficient.
\end{lemma}
\begin{proof}
    Define \( f^{(\lambda)} \colon W_{n^{(\lambda)}} \to \operatorname{U}(\mathcal{H}_B^{(\lambda)})\) by
    \[
        f^{(\lambda)}( \pm \sigma_X(a) \sigma_Z(b)) \coloneq \pm X^{(\lambda)}(a) Z^{(\lambda)}(b).
    \]
    Each \( f^{(\lambda)}(g)\) is unitary since \( X^{(\lambda)}(a), Z^{(\lambda)}(b)\) are $\{\pm 1\}$-observables.
    Recall the multiplication rule in the Weyl--Heisenberg group:
    \[
        (\sigma_X(a) \sigma_Z(b)) (\sigma_X(c)\sigma_Z(d)) = (-1)^{b \cdot c} \sigma_X(a + c) \sigma_Z(b+d).
    \]
    Let \(h = \sigma_X(a) \sigma_Z(b)\) and \( g = \sigma_X(c) \sigma_Z(d)\).
    Then, using exact linearity of the \( Z^{(\lambda)}\)'s and \( X^{(\lambda)}\)'s
    \begin{align*}
        f^{(\lambda)}(h) f^{(\lambda)}(g) - f^{(\lambda)}(hg) &= X^{(\lambda)}(a) Z^{(\lambda)}(b) X^{(\lambda)}(c)Z^{(\lambda)}(d) - (-1)^{b \cdot c} X^{(\lambda)}(a + c) Z^{(\lambda)}(b + d) \\
        &= X^{(\lambda)}(a) \paren*{ Z^{(\lambda)}(b) X^{(\lambda)}(c) - (-1)^{b \cdot c} X^{(\lambda)}(c) Z^{(\lambda)}(b)} Z^{(\lambda)}(d).
    \end{align*}
    Set \( A^{(\lambda)}_{b,c} \coloneq Z^{(\lambda)}(b) X^{(\lambda)}(c) - (-1)^{b \cdot c}X^{(\lambda)}(c)Z^{(\lambda)}(b)\).
    Since left multiplication by the unitary \( X^{(\lambda)}(a)\) does not change the \( \rho^{(\lambda)}_q\)-norm,
    \[
        \norm{f^{(\lambda)}(h)f^{(\lambda)}(g) - f^{(\lambda)}(hg)}_{\rho^{(\lambda)}_q}^2 = \norm{A^{(\lambda)}_{b,c}Z^{(\lambda)}(d)}_{\rho^{(\lambda)}_q}^2.
    \]
Averaging over uniformly random \(h \in  W_{n^{(\lambda)}}\) and repeatedly applying \cref{lem:pauli-twirl} in combination with \cref{eq:change_of_state}, \cref{lmm:main} and the strongly \(\mu\)-signaling property gives \allowdisplaybreaks
\begin{align*}
    & \quad \E_{b \in \{0,1\}^{n^{(\lambda)}}} \norm{Z^{(\lambda)}(b) X^{(\lambda)}(c) Z^{(\lambda)}(d) - (-1)^{b \cdot c} X^{(\lambda)}(c) Z^{(\lambda)}(b + d)}_{\rho^{(\lambda)}_q}^2 \\
    &\leq \E_{b \in \{0,1\}^{n^{(\lambda)}}} \norm{Z^{(\lambda)}(b) X^{(\lambda)}(c) Z^{(\lambda)}(d) - (-1)^{b \cdot c} X^{(\lambda)}(c) Z^{(\lambda)}(b + d)}_{\rho^{(\lambda)}_Z}^2  + \bigO(\mu(\lambda)) \\
    &\leq \E_{b,u \in \{0,1\}^{n^{(\lambda)}}} 
    \left\|
    \begin{aligned}
    &Z^{(\lambda)}(b) X^{(\lambda)}(c) Z^{(\lambda)}(d) \\
    &- (-1)^{b \cdot c} X^{(\lambda)}(c) Z^{(\lambda)}(b + d)
    \end{aligned}
    \right\|_{Z^{(\lambda)}(u)\rho^{(\lambda)}_Z Z^{(\lambda)}(u)}^2 + \bigO(\sqrt{\varepsilon(\lambda)} + \mu(\lambda)) \\
    &= \E_{b,u \in \{0,1\}^{n^{(\lambda)}}} 
    \left\|
    \begin{aligned}
    &Z^{(\lambda)}(b) X^{(\lambda)}(c) Z^{(\lambda)}(d+u)  \\
    & - (-1)^{b \cdot c} X^{(\lambda)}(c) Z^{(\lambda)}(b + d + u)
    \end{aligned}
    \right\|_{\rho^{(\lambda)}_Z}^2  + \bigO(\sqrt{\varepsilon(\lambda)} + \mu(\lambda)) \\
    &\stackrel{u \mapsto d + u}{=} \E_{b,u \in \{0,1\}^{n^{(\lambda)}}} 
    \left\|
    \begin{aligned}
    &Z^{(\lambda)}(b) X^{(\lambda)}(c) Z^{(\lambda)}(u) \\
    &- (-1)^{b \cdot c} X^{(\lambda)}(c) Z^{(\lambda)}(b + u)
    \end{aligned}
    \right\|_{\rho^{(\lambda)}_Z}^2  + \bigO(\sqrt{\varepsilon(\lambda)} + \mu(\lambda)) \\ 
    &\leq \E_{b,u \in \{0,1\}^{n^{(\lambda)}}} \norm{Z^{(\lambda)}(b) X^{(\lambda)}(c) Z^{(\lambda)}(u) - (-1)^{b \cdot c} X^{(\lambda)}(c) Z^{(\lambda)}(b + u)}_{\rho^{(\lambda)}_X}^2  + \bigO(\sqrt{\varepsilon(\lambda)} + \mu(\lambda)) \\ 
    &\leq \E_{b,u,v \in \{0,1\}^{n^{(\lambda)}}} 
    \left\|
    \begin{aligned}
    &Z^{(\lambda)}(b) X^{(\lambda)}(c) Z^{(\lambda)}(u) \\
    &- (-1)^{b \cdot c} X^{(\lambda)}(c) Z^{(\lambda)}(b + u)
    \end{aligned}
    \right\|_{X^{(\lambda)}(v)\rho^{(\lambda)}_X X^{(\lambda)}(v)}^2 + \bigO(\sqrt{\varepsilon(\lambda)} + \mu(\lambda)) \\ 
    &\leq 2\E_{b,u,v \in \{0,1\}^{n^{(\lambda)}}} 
    \left\|
    \begin{aligned}
    &(-1)^{u \cdot v} Z^{(\lambda)}(b) X^{(\lambda)}(c+v) Z^{(\lambda)}(u) \\
    &- (-1)^{b \cdot c} X^{(\lambda)}(c) Z^{(\lambda)}(b + u)X^{(\lambda)}(v)
    \end{aligned}
    \right\|_{\rho^{(\lambda)}_X}^2 + \bigO(\sqrt{\varepsilon(\lambda)} + \mu(\lambda)) \\ 
    &\stackrel{b \mapsto b+u}{=} 2\E_{b,u,v\in\{0,1\}^{n^{(\lambda)}}}
\left\|
\begin{aligned}
    &(-1)^{u\cdot v}
    Z^{(\lambda)}(b+u)X^{(\lambda)}(c+v)Z^{(\lambda)}(u)\\
    &\quad-
    (-1)^{b\cdot c+u\cdot c}
    X^{(\lambda)}(c)Z^{(\lambda)}(b)X^{(\lambda)}(v)
\end{aligned}
\right\|_{\rho_X^{(\lambda)}}^2 + \bigO(\sqrt{\varepsilon(\lambda)} + \mu(\lambda)) \\
    &\leq 4\E_{b,u,v \in \{0,1\}^{n^{(\lambda)}}} 
    \left\|
    \begin{aligned}
    &(-1)^{u \cdot v} Z^{(\lambda)}(b + u) X^{(\lambda)}(c+v) Z^{(\lambda)}(u) \\
    &- (-1)^{b \cdot c + u \cdot c + b \cdot v} X^{(\lambda)}(c + v) Z^{(\lambda)}(b)
    \end{aligned}
    \right\|_{\rho^{(\lambda)}_X}^2 + \bigO(\sqrt{\varepsilon(\lambda)} + \mu(\lambda)) \\ 
    &\stackrel{v \mapsto v + c}{=} 4\E_{b,u,v \in \{0,1\}^{n^{(\lambda)}}} 
    \left\|
    \begin{aligned}
    &(-1)^{u \cdot v + u \cdot c} Z^{(\lambda)}(b + u) X^{(\lambda)}(v) Z^{(\lambda)}(u) \\
    &- (-1)^{u \cdot c + b \cdot v} X^{(\lambda)}(v) Z^{(\lambda)}(b)
    \end{aligned}
    \right\|_{\rho^{(\lambda)}_X}^2 + \bigO(\sqrt{\varepsilon(\lambda)} + \mu(\lambda)) \\ 
    &\leq 8 \E_{b,u,v \in \set{0,1}^{n^{(\lambda)}}}
    \left(\left\|
    \begin{aligned}
        &Z^{(\lambda)}(b)X^{(\lambda)}(v) \\
        &-(-1)^{b \cdot v}X^{(\lambda)}(v)Z^{(\lambda)}(b)
    \end{aligned}
    \right\|_{\rho_X^{(\lambda)}}^2 + 
    \left\|
    \begin{aligned}
        &Z^{(\lambda)}(u)X^{(\lambda)}(v) \\
        &-(-1)^{u \cdot v}X^{(\lambda)}(v)Z^{(\lambda)}(u)
    \end{aligned}
    \right\|_{\rho_X^{(\lambda)}}^2\right) \\
     &\quad + \bigO(\sqrt{\varepsilon(\lambda)} + \mu(\lambda)) \\
     &= 16 \E_{b,v \in \set{0,1}^{n^{(\lambda)}}} \norm{Z^{(\lambda)}(b)X^{(\lambda)}(v)-(-1)^{b \cdot v}X^{(\lambda)}(v)Z^{(\lambda)}(b) }_{\rho_X^{(\lambda)}}^2 + \bigO(\sqrt{\varepsilon(\lambda)} + \mu(\lambda))\\
    &= \bigO(\sqrt{\varepsilon(\lambda)} + \mu(\lambda)).
\end{align*}
The last triangle-inequality step follows from exact linearity of \(Z\), inserting \({(-1)^{u \cdot c}Z^{(\lambda)}(b)X^{(\lambda)}(v)}\), and invariance under unitary left multiplication.
Therefore, we obtain
\[
\E_{h\sim W_{n^{(\lambda)}}}
\norm{f^{(\lambda)}(h)f^{(\lambda)}(g)-f^{(\lambda)}(hg)}_{\rho^{(\lambda)}_q}^2
\le \bigO(\sqrt{\varepsilon(\lambda)} + \mu(\lambda)).
\]

Since \(f^{(\lambda)}(-P) = -f^{(\lambda)}(P)\) for every \(P \in W_{n^{(\lambda)}}\), we may apply \cref{thm:compWH} directly.
Thus, there exists an isometry \(V^{(\lambda)} \colon \mathcal H_B^{(\lambda)} \to (\C^2)^{ \otimes n^{(\lambda)}} \otimes \mathcal H_{\mathrm{aux}}^{(\lambda)}\) such that for every Alice question \(q \in \inputsetalice^{(\lambda)}\) and every \(g \in W_{n^{(\lambda)}}\),

\[
\norm{f^{(\lambda)}(g)-(V^{(\lambda)})^\dagger(g \otimes I_\mathrm{aux})V^{(\lambda)}}_{\rho^{(\lambda)}_q}^2
\le \bigO(\sqrt{\varepsilon(\lambda)} + \mu(\lambda)).
\]
Moreover, if $\set{f^{(\lambda)}}_{\lambda \in \N}$ is QPT-implementable, then so is $\{V^{(\lambda)}\}_{\lambda \in \N}$.
A coherent implementation of either measurement, followed by the phase \((-1)^{a \cdot v}\) on its outcome register and uncomputation, implements the corresponding controlled binary observable.
Thus \(U_{f^{(\lambda)}}\) is efficient, and \cref{thm:compWH} gives the claimed efficient implementation of \(V^{(\lambda)}\).
Substituting $g=\sigma_X(a)\sigma_Z(b)$ gives \Cref{eq:conclusion_mu}.
\end{proof}

Having the auxiliary lemmas and efficient extractability in place, we now state the joint rigidity result.
\begin{theorem}[{\cite[Theorem~\(6.6\)]{metger2024succinct}}]\label{pbt+ect}
    Suppose that, for all \(\lambda \in \N\), a strongly \(\mu\)-signaling quantum strategy succeeds in each of the Pauli Braiding Test and the Mixed-vs-Pure Basis Test of \( \nonlocalgame^{(\lambda)} \) with probability at least \( 1 - \varepsilon(\lambda)\).
    Then, for every \( \lambda \in \N\), there exists a Hilbert space \( \mathcal{H}_\mathrm{aux}^{(\lambda)}\), and an isometry \( V^{(\lambda)} \colon \mathcal{H}^{(\lambda)}_B \to \mathbb{C}^{2^{n^{(\lambda)}}} \otimes \mathcal{H}^{(\lambda)}_\mathrm{aux}\) such that for every question \( q \in \inputsetalice^{(\lambda)}\):
    \[
        \E_{\ell \in [m^{(\lambda)}]} \E_{a \in \set{0,1}^{n^{(\lambda)}}} \norm{\widehat{H^{(\lambda)}_\ell}(a) - (V^{(\lambda)})^\dagger (H^{(\lambda)}_\ell(a) \otimes I) V^{(\lambda)}}_{\rho^{(\lambda)}_q}^2 \leq \bigO(\sqrt{\varepsilon(\lambda)} + \mu(\lambda))
    \]
    where \(H^{(\lambda)}_\ell(a) = \bigotimes_{i=1}^{n^{(\lambda)}} \sigma_{(H^{(\lambda)}_\ell)_i}^{a_i}\).
    Moreover, if the families of projective measurements \(\set*{N^{(\lambda)}_{X,v}}_v\) and \(\set*{N^{(\lambda)}_{Z,v}}_v\) are QPT-measurable, then \(\set{V^{(\lambda)}}_{\lambda \in \N}\) is efficient.
\end{theorem}
\begin{proof}
Let \(V^{(\lambda)}\) be the isometry from \cref{lmm:pauli-extraction}.
We compute
    \begin{align*}
        &\E_{\ell \in [m^{(\lambda)}]} \E_{a \in \{0,1\}^{n^{(\lambda)}}} \norm{\widehat{H^{(\lambda)}_\ell}(a) - (V^{(\lambda)})^\dagger(H^{(\lambda)}_\ell(a) \otimes I)V^{(\lambda)}}_{\rho^{(\lambda)}_{q}}^2 \\
        & \leq 2 \E_{\substack{\ell \in [m^{(\lambda)}] \\ a \in \{0,1\}^{n^{(\lambda)}}}} \norm{\widehat{H^{(\lambda)}_\ell}(a) - X^{(\lambda)}(x)Z^{(\lambda)}(z)}_{\rho^{(\lambda)}_q}^2 \\
        & \quad + 2 \E_{\substack{\ell \in [m^{(\lambda)}] \\ a \in \{0,1\}^{n^{(\lambda)}}}} \norm{X^{(\lambda)}(x)Z^{(\lambda)}(z) - (V^{(\lambda)})^\dagger (H^{(\lambda)}_\ell(a) \otimes I)V^{(\lambda)}}_{\rho^{(\lambda)}_q}^2
    \end{align*}
    where \(x_i = a_i \delta_{(H^{(\lambda)}_\ell)_i, X}\) and \(z_i = a_i \delta_{(H^{(\lambda)}_\ell)_i, Z}\).
    The first term is bounded by \( \bigO(\sqrt{\varepsilon(\lambda)}  + \mu(\lambda))\) using \cref{lemma:aux1} and the second term by \( \bigO(\sqrt{\varepsilon(\lambda)} + \mu(\lambda))\) using \cref{lmm:pauli-extraction} with \( H^{(\lambda)}_\ell(a) = \sigma_X(x) \sigma_Z(z)\).
\end{proof}

\begin{corollary}[{\cite[Corollary~\(6.7\)]{metger2024succinct}}]\label{pbt+ect+pauli}
    Suppose that, for all \( \lambda \in \N\), a strongly \(\mu\)-signaling strategy succeeds in each of the Pauli Braiding Test and the Mixed-vs-Pure Basis Test of \( \nonlocalgame^{(\lambda)}\) with probability at least \( 1 - \varepsilon(\lambda)\).
    Let \(V^{(\lambda)}\) be the isometry from \cref{lmm:pauli-extraction}.
    Then, for every \( \lambda \in \N\), every question \( q \in \inputsetalice^{(\lambda)}\), and every subset \( S^{(\lambda)} \subseteq \set{0,1}^{n^{(\lambda)}}\), it holds that
    \[
        \E_{\ell \in [m^{(\lambda)}]} \sum_{v \in S^{(\lambda)}} \norm{\povmbob^{(\lambda)}_{H^{(\lambda)}_\ell, v} - (V^{(\lambda)})^\dagger (\pi_{H^{(\lambda)}_\ell, v} \otimes I) V^{(\lambda)}}_{\rho^{(\lambda)}_q}^2 \leq \bigO(\sqrt{\varepsilon(\lambda)} + \mu(\lambda)).
    \]
    Moreover, if the families of projective measurements \(\set*{N^{(\lambda)}_{X,v}}_v\) and \(\set*{N^{(\lambda)}_{Z,v}}_v\) are QPT-measurable, then \(\set{V^{(\lambda)}}_{\lambda \in \N}\) is efficient.
\end{corollary}

\paragraph{Energy Test.} 
When Bob measures honestly, the optimal Energy Test success probability is determined by the ground-state energy and is attained by teleporting a ground state.
The following lemma concerns ordinary quantum strategies; \cref{energy-upper-bound} extends the analysis to strongly \(\mu\)-signaling strategies.

\begin{lemma}[{\cite[Lemma~\(7\)]{grilo2017simple}}]
    Let \( H = \sum_{\ell = 1}^m \gamma_\ell H_\ell\) be a local XZ-Hamiltonian.
    If Alice and Bob share \(n+1\) EPR pairs and Bob measures his last \(n\) qubits honestly, then the maximum winning probability in the Energy Test over Alice's strategies is
    \[
        \omega_h(H) \coloneq 1 - \frac{1}{2m \max_{\tilde \ell} \abs{\gamma_{\tilde \ell}}} \paren*{\sum_{\ell = 1}^m \abs{\gamma_\ell} + \eigenvalue_0(H)}
    \]
    where \(\eigenvalue_0(H)\) denotes the smallest eigenvalue of \(H\).
    This probability is achieved if Alice behaves honestly, i.e., she teleports a ground state to Bob's last \(n\) qubits.
\end{lemma}

We now want to consider the Pauli Braiding Test, the Mixed-vs-Pure Basis Test, and the Energy Test together in the setting of strongly \(\mu\)-signaling strategies.
But first we state an auxiliary lemma about the change in success probability when perturbing Bob's measurements.

\begin{lemma}[based on {\cite[Lemma 5.3]{metger2024succinct}}]\label{lem:bob-perturbation-predicate}
        Let \( S = (\set{\povmalice_{x,a}}, \set{\povmbob_{y,b}}, \rho)\) be a strongly \(\mu\)-signaling quantum strategy and  \({ \bar S = (\set{\povmalice_{x,a}}, \set{\bar \povmbob_{y,b}}, \rho)}\) a strategy for a nonlocal game \(\nonlocalgame\) such that \( \set{\bar \povmbob_{y,b}}\) are arbitrary POVMs and
    \[
        \E_{(x,y) \sim D} \sum_{a,b} \norm{\povmbob_{y,b} - \bar \povmbob_{y,b}}_{\rho_{x,a}}^2 \leq \varepsilon,
    \]
    where \(D\) is an arbitrary distribution over question pairs.
    Then, for every function \(F \colon \inputsetalice \times \inputsetbob \times \outputsetalice \times \outputsetbob \to [0,1]\) we have
    \[
        \abs{ Q_{F} - \bar Q_{F}} \leq 2 \sqrt{\varepsilon}
    \]
    where
    \begin{align*}
        Q_{F} &= \E_{(x,y) \sim D} \sum_{a,b} F(x,y,a,b)\tr[\povmbob_{y,b} \rho_{x,a}], \\
        \bar Q_{F} &= \E_{(x,y) \sim D} \sum_{a,b} F(x,y,a,b) \tr[\bar \povmbob_{y,b} \rho_{x,a}].
    \end{align*}
    In particular, if \(D\) is the game's distribution, the expected scores of the two strategies satisfy
    \[
    \abs{\omega(\nonlocalgame, \strategy) - \omega(\nonlocalgame, \bar\strategy) } \leq 2 \sqrt{\varepsilon}.
    \]
    Furthermore, the total variation distance between the conditional probability distributions $p_S(a,b\mid x,y)$ and $p_{\bar S}(a,b \mid x,y)$ for fixed $x,y$ is at most \( 2 \sqrt{\varepsilon}\) if $\sum_{b} \norm{\povmbob_{y,b} - \bar \povmbob_{y,b}}_{\rho_x}^2 \leq \varepsilon$.
\end{lemma}
\begin{proof}
Define \( \Delta_{y,b} = \bar \povmbob_{y,b} - \povmbob_{y,b}\).
    We claim that
    \begin{equation}\label{perturbation-eq-1}
        \sum_{b}F(x,y,a,b) \tr[\Delta_{y,b} \rho_{x,a}] \geq - 2 \sqrt{\tr \rho_{x,a}}\sqrt{ \sum_{b} \norm{\Delta_{y,b}}_{\rho_{x,a}}^2}.
    \end{equation}
    By using that
    \[
    \bar \povmbob_{y,b}\succeq \paren*{\bar \povmbob_{y,b}}^2  = \povmbob_{y,b} +\paren*{ \Delta_{y,b}}^2 + \povmbob_{y,b} \Delta_{y,b} + \Delta_{y,b} \povmbob_{y,b}
    \]
    we get
    \begin{multline*}
        \sum_{b} F(x,y,a,b)\tr[\Delta_{y,b}\rho_{x,a}]
        \geq \sum_{b} F(x,y,a,b)\norm{\Delta_{y,b}}_{\rho_{x,a}}^2 \\ + \sum_{b} F(x,y,a,b)\tr[\paren*{\povmbob_{y,b} \Delta_{y,b} + \Delta_{y,b} \povmbob_{y,b}} \rho_{x,a}].
    \end{multline*}
    Since POVM elements are Hermitian, we obtain
    \[\sum_{b} F(x,y,a,b) \tr[\Delta_{y,b}\rho_{x,a}]
        \geq 2 \sum_{b} F(x,y,a,b)\operatorname{Re} \tr[\povmbob_{y,b}\Delta_{y,b} \rho_{x,a}].
    \]
    By Cauchy-Schwarz we get
    \begin{align*}
      \sum_{b} F(x,y,a,b) \tr[\Delta_{y,b}\rho_{x,a}] 
      &\geq -2 \sum_{b} F(x,y,a,b)\norm{\povmbob_{y,b} (\rho_{x,a})^{1/2}}_2 \norm{\Delta_{y,b} (\rho_{x,a})^{1/2}}_2 \\
        &\geq -2 \sqrt{ \sum_{b} F(x,y,a,b)\norm{\povmbob_{y,b} (\rho_{x,a})^{1/2}}_2^2} \\ &\qquad  \sqrt{\sum_b F(x,y,a,b)\norm{\Delta_{y,b} (\rho_{x,a})^{1/2}}_2^2} \\
        &\geq -2 \sqrt{\tr \rho_{x,a}}\sqrt{\sum_{b}\norm{\Delta_{y,b}}_{\rho_{x,a}}^2}.
    \end{align*}
    This proves \cref{perturbation-eq-1}.
    By using \cref{perturbation-eq-1} and Cauchy-Schwarz, we get
    \begin{align*}
        \bar Q_{F} - Q_{F} &= \E_{(x,y)\sim D} \sum_{a,b} F(x,y,a,b)\tr[\Delta_{y,b} \rho_{x,a}]\\
        &\geq -2 \E_{(x,y)\sim D} \sum_a \sqrt{\tr \rho_{x,a}}\sqrt{\sum_b \norm*{\Delta_{y,b}}_{\rho_{x,a}}^2} \\
        &\geq -2 \sqrt{\E_{(x,y)\sim D} \sum_a \tr \rho_{x,a}} \sqrt{\E_{(x,y) \sim D} \sum_{a,b} \norm*{ \Delta_{y,b}}_{\rho_{x,a}}^2} \\
        &\geq -2\sqrt{\varepsilon}.
    \end{align*}
    Analogously, we can show that
    \[
        Q_{F} - \bar Q_{F} = \bar Q_{1 - F} - Q_{1-F} \geq -2\sqrt{\varepsilon}.
    \]
    This implies that
    \[
        \abs{Q_{F} - \bar Q_{F}} \leq 2\sqrt{\varepsilon}.
    \]
    Taking \(F(x,y,a,b) = V(a,b \mid x,y)\) and \(D = \distributionquestions\) it follows that the expected scores of the two strategies are \(2\sqrt{\varepsilon}\)-close.
    Moreover, for the correlations of the strategies \(S, \bar S\), we have
    \[
         \sup_{R} \abs{p_S(R) -  p_{\bar S}(R)} = \sup_R\abs{Q_{\mathbbm{1}_R} - \bar Q_{\mathbbm{1}_R}} \leq 2\sqrt{\varepsilon}
    \]
    where $p_X(R)=\E_{(x,y) \sim D} \sum_{a,b} \mathbbm{1}_{[(x,y,a,b)\in R]}p_X(a,b \mid x,y)$.
    This in particular holds for the question distribution $D_{\tilde x\tilde y}(x,y)=\delta_{x\tilde x}\delta_{y \tilde y}$ and if we denote by $p_{X,(\tilde x, \tilde y)}$ the correlation of a strategy $X$ restricted to fixed questions $\tilde x, \tilde y$,  we deduce \[ \totalvariationdistance(p_{S,(\tilde x, \tilde y)}, p_{\bar S,(\tilde x,\tilde y)})\leq 2\sqrt{\varepsilon}.\]
\end{proof}

If a strategy succeeds in each of the Pauli Braiding Test and the Mixed-vs-Pure Basis Test with probability at least \(1-\varepsilon\), we can deduce an upper bound for the winning probability of strongly \(\mu\)-signaling strategies in the Energy Test.
If its Energy Test success probability is also close to the honest value, the extracted state has low energy.
In the next step, the verifier can utilize this to extract samples.

\begin{theorem}[{similar to \cite[Lemma~\(6.22\)]{metger2024succinct}}]\label{energy-upper-bound}
    Suppose that, for all \( \lambda \in \N\), a strongly \(\mu\)-signaling quantum strategy succeeds in the Pauli Braiding Test and in the Mixed-vs-Pure Basis Test of \( \nonlocalgame^{(\lambda)} \) with probability at least \( 1- \varepsilon(\lambda)\) and in the Energy Test of \( \nonlocalgame^{(\lambda)}\) with probability at least \( \omega_h(H^{(\lambda)}) - \delta(\lambda)\).
    Let \(V^{(\lambda)}\) be the isometry from \cref{lmm:pauli-extraction}.
    Then, we get
    \[
        \tr[H^{(\lambda)}\tilde \rho^{(\lambda)}] \leq \eigenvalue_0(H^{(\lambda)}) + 2m^{(\lambda)} \max_{\tilde \ell} \abs{\gamma_{\tilde\ell}^{(\lambda)}} \paren*{\delta(\lambda) + \bigO\paren*{\varepsilon(\lambda)^{1/4} + \sqrt{\mu(\lambda)}}}
    \]
    where 
    \begin{equation}\label{eq:rho-tilde}
        \tilde \rho^{(\lambda)} = \sum_{u_x, u_z} \tr_\mathrm{aux}[(\sigma_Z(u_z) \sigma_X(u_x) \otimes I) V^{(\lambda)} \rho^{(\lambda)}_{\mathrm{Teleport}, (u_x, u_z)} (V^{(\lambda)})^\dagger (\sigma_X(u_x) \sigma_Z(u_z) \otimes I)]
    \end{equation}
    is Bob's normalized extracted state after applying the Pauli corrections, averaged over Alice's answer.
\end{theorem}
    We follow the proof in \cite{metger2024succinct} but use a different Energy Test.
    Specifically, we bound the energy of \( \tilde\rho^{(\lambda)}\) using the derived upper bound on the winning probability of the strategy in the Energy Test.
    Combining this with a lower bound that depends on the true ground-state energy of the Hamiltonian, we conclude that \(\tilde\rho^{(\lambda)}\) is a low-energy state.
\begin{proof}
    From \cref{pbt+ect+pauli} we know that
    \[
        \E_{\ell \in [m^{(\lambda)}]} \sum_{v \in \set{0,1}^{n^{(\lambda)}}} \norm{ \povmbob^{(\lambda)}_{H^{(\lambda)}_\ell, v} - (V^{(\lambda)})^\dagger (\pi_{H^{(\lambda)}_\ell, v} \otimes I) V^{(\lambda)}}_{\rho^{(\lambda)}_\mathrm{Teleport}}^2 \leq \bigO\paren*{\sqrt{\varepsilon(\lambda)} + \mu(\lambda)}.
    \]
    Then, it follows from \cref{lem:bob-perturbation-predicate} that the winning probability in the Energy Test using \linebreak \( (V^{(\lambda)})^\dagger (\pi_{H^{(\lambda)}_\ell, v} \otimes I)V^{(\lambda)}\) instead of \( \povmbob^{(\lambda)}_{H^{(\lambda)}_\ell, v}\) is \( \bigO\paren*{\varepsilon(\lambda)^{1/4} + \sqrt{\mu(\lambda)}}\)-close.
    That is:
    \begin{multline*}
        \omega(H^{(\lambda)}, \strategy) \leq 1 - \frac{1}{\max_{\tilde\ell}\abs{\gamma_{\tilde\ell}^{(\lambda)}}} \E_{\ell \in [m^{(\lambda)}]} \abs{\gamma_\ell^{(\lambda)}} \sum_{\substack{u_x,u_z \\ v \in S_{\ell,u_x,u_z}}} \tr[(V^{(\lambda)})^\dagger(\pi_{H^{(\lambda)}_\ell, v} \otimes I) V^{(\lambda)} \rho^{(\lambda)}_{\mathrm{Teleport}, (u_x, u_z)}] \\ + \bigO\paren*{\varepsilon(\lambda)^{1/4} + \sqrt{\mu(\lambda)}}
    \end{multline*}
    where \( S_{\ell, u_x,u_z} = \set*{ v \in \{0,1\}^{n^{(\lambda)}} \mid \prod_i (-1)^{\mathsf{correct}(v, H_\ell^{(\lambda)}, u_x, u_z)_i} = \sgn(\gamma_\ell^{(\lambda)})}\) for 
    \[
    \mathsf{correct}(v, H_\ell^{(\lambda)}, u_x, u_z)_i = \begin{cases}
        0 & \text{if \((H_\ell^{(\lambda)})_i = I\)} \\
        v_i \oplus (u_x)_i & \text{if \((H_\ell^{(\lambda)})_i = Z\)} \\
        v_i \oplus (u_z)_i & \text{if \((H_\ell^{(\lambda)})_i = X\)}
    \end{cases}
    \]
    and where we denote by \( \omega(H^{(\lambda)}, \strategy)\) the winning probability of the strategy in the Energy Test.
    We may restrict the sum to outcomes \(v\) satisfying  \(v_i = 0\) whenever \((H_\ell^{(\lambda)})_i = I\), since \(\pi_{H_\ell^{(\lambda)},v} = 0\) if there exists an index \(i\) such that \((H_\ell^{(\lambda)})_i = I\) and \(v_i = 1\).
    Thus, by shifting \(v_i\) to \( v^\prime_i \coloneq v_i \oplus \delta_{(H_\ell^{(\lambda)})_i, Z} (u_x)_i \oplus \delta_{(H_\ell^{(\lambda)})_i, X} (u_z)_i\) 
    and observing that 
    \[ \pi_{H^{(\lambda)}_\ell, v^\prime} = \sigma_Z(u_z)\sigma_X(u_x) \pi_{H^{(\lambda)}_\ell, v} \sigma_X(u_x) \sigma_Z(u_z)
    \] for fixed \(u_x, u_z\), we obtain
    \begin{multline*}
        \sum_{v \in S_{\ell, u_x, u_z}} \tr[(V^{(\lambda)})^\dagger(\pi_{H^{(\lambda)}_\ell, v} \otimes I) V^{(\lambda)} \rho^{(\lambda)}_{\mathrm{Teleport}, (u_x, u_z)}] = \\
        \sum_{v \colon (-1)^{v \cdot \vec{1}} = \sgn(\gamma_\ell^{(\lambda)})} \tr[(V^{(\lambda)})^\dagger(\sigma_Z(u_z)\sigma_X(u_x) \pi_{H^{(\lambda)}_\ell, v} \sigma_X(u_x) \sigma_Z(u_z) \otimes I) V^{(\lambda)} \rho^{(\lambda)}_{\mathrm{Teleport}, (u_x, u_z)}].
    \end{multline*}
    Additionally, using cyclicity of the trace we get the upper bound
    \begin{multline*}
        \omega(H^{(\lambda)}, \strategy) \leq 1 - \frac{1}{\max_{\tilde\ell}\abs{\gamma^{(\lambda)}_{\tilde\ell}}} \E_{\ell \in [m^{(\lambda)}]} \abs{\gamma_\ell^{(\lambda)}} \sum_{v \colon (-1)^{v \cdot \vec{1}} = \sgn(\gamma_\ell^{(\lambda)})} \tr[\pi_{H^{(\lambda)}_\ell, v} \tilde \rho^{(\lambda)}] \\+ \bigO\paren*{\varepsilon(\lambda)^{1/4} + \sqrt{\mu(\lambda)}},
    \end{multline*}
    where \(\tilde \rho^{(\lambda)}\) is defined in \cref{eq:rho-tilde}.
Further, using
\[
    \sum_v \pi_{H_\ell^{(\lambda)}, v} = I, \quad \sum_v (-1)^{v \cdot \vec{1}}\pi_{H_\ell^{(\lambda)},v} = H_\ell^{(\lambda)},
\]
we get
\begin{align*}
    \sum_{v \colon (-1)^{v \cdot \vec{1}} = \sgn(\gamma_\ell^{(\lambda)})} \pi_{H_\ell^{(\lambda)},v} &=
    \frac 12 \sum_v \paren*{1 + \sgn(\gamma_\ell^{(\lambda)}) (-1)^{v \cdot \vec{1}}} \pi_{H_\ell^{(\lambda)},v} \\
    &= \frac 12 \paren*{ I + \sgn(\gamma_\ell^{(\lambda)})H_\ell^{(\lambda)}}.
\end{align*}
Since \(\tr \tilde \rho^{(\lambda)} = 1\), it follows that
\[
    \sum_{v \colon (-1)^{v \cdot \vec{1}} = \sgn(\gamma_\ell^{(\lambda)})} \tr[\pi_{H_\ell^{(\lambda)},v} \tilde \rho^{(\lambda)}] = \frac 12 \paren*{ 1 + \sgn(\gamma_\ell^{(\lambda)}) \tr[H_\ell^{(\lambda)} \tilde \rho^{(\lambda)}]}.
\]
    Therefore, we find the upper bound
    \begin{equation}\label{eq:conditional-upper-bound-energy-test}
    \omega(H^{(\lambda)}, \strategy) \leq 1 - \frac{1}{2m^{(\lambda)} \max_{\tilde \ell} \abs{\gamma_{\tilde\ell}^{(\lambda)}}} \paren*{ \sum_{\ell = 1}^{m^{(\lambda)}} \abs{\gamma_\ell^{(\lambda)}}  + \tr[H^{(\lambda)} \tilde \rho^{(\lambda)}]} +\bigO\paren*{\varepsilon(\lambda)^{1/4} + \sqrt{\mu(\lambda)}}.
    \end{equation}
    Since we also know that the strategy succeeds with probability at least \( \omega_h(H^{(\lambda)}) - \delta(\lambda) = 1 - \frac{1}{2m^{(\lambda)} \max_{\tilde \ell} \abs{\gamma_{\tilde\ell}^{(\lambda)}}} ( \sum_{\ell = 1}^{m^{(\lambda)}} \abs{\gamma_{\ell}^{(\lambda)}} + \eigenvalue_0(H^{(\lambda)})) - \delta(\lambda)\), we conclude that
    \[
        \tr[H^{(\lambda)}\tilde \rho^{(\lambda)}] \leq \eigenvalue_0(H^{(\lambda)}) + 2m^{(\lambda)} \max_{\tilde \ell} \abs{\gamma_{\tilde\ell}^{(\lambda)}} \paren*{\delta(\lambda) + \bigO\paren*{\varepsilon(\lambda)^{1/4} + \sqrt{\mu(\lambda)}}}.
    \]
\end{proof}

\subsection{Hamiltonian Sampling Game is a Sampling Self-Test}\label{sec:hamiltonian-sampling-test}

We now show that \( \nonlocalgame = \set{\nonlocalgame^{(\lambda)}}_{\lambda \in \N}\) is a sampling self-test.
Let \( (D_x)_{x \in \set{0,1}^\star}\) be a sampling problem in \( \sampbqp\).
For \( \lambda \in \N\),
let \( D_{x^{(\lambda)}}\) be a distribution of the sampling problem and let \(\kappa(\lambda) \in (0,1)\) be an accuracy parameter.
Using \cref{sampbqp-to-hamiltonian} with accuracy \(\kappa(\lambda)/2\) we construct the Hamiltonian \(H_{x^{(\lambda)}}\) where the distribution obtained by measuring the output qubits of the ground state is \( \frac{\kappa(\lambda)}{2}\)-close to \(D_{x^{(\lambda)}}\).
Note that \( \Delta(H_{x^{(\lambda)}}) \geq \frac 34\) and \( \eigenvalue_0(H_{x^{(\lambda)}}) = 0\).
Consider the Hamiltonian Sampling Game \( \nonlocalgame^{(\lambda)}\) corresponding to \(H^{(\lambda)} \coloneq H_{x^{(\lambda)}}\) and define the sampling function \( s^{(\lambda)} \colon \outputsetalice^{(\lambda)} \times \outputsetbob^{(\lambda)} \times \inputsetsampling^{(\lambda)} \to \set{0,1}^{n^{(\lambda)}}\), \(s^{(\lambda)} ((u_x, u_z), v, (\mathrm{Teleport}, Z)) = v \oplus u_x \) with \( \inputsetsampling^{(\lambda)} = \set{(\mathrm{Teleport}, Z)}\).

First, we note that the low-energy guarantee for the extracted, Pauli-corrected state implies closeness to the unique ground state, with a bound depending on the spectral gap.

\begin{lemma}\label{lemma:oneshot-4}
    Let \(H\) have a unique normalized ground state \(\ket\psi\), ground state energy \(\eigenvalue_0(H)\), and spectral gap \(\Delta(H)> 0\).
    Let \(\tilde \rho\) be a normalized state and \(\beta \geq 0\).
    If \(\tr[H\tilde \rho] \leq \eigenvalue_0(H) + \beta\),
    then the trace distance between the unique ground state \(\ket{\psi}\!\bra{\psi}\) of the Hamiltonian and the normalized state \(\tilde\rho\) is bounded by \( \sqrt{\beta / \Delta(H)}\).
\end{lemma}
\begin{proof}
    Let \(\ket{\psi}\!\bra{\psi}\) denote the pure ground state of the Hamiltonian.
    Then, by using the operator inequality
    \[
        H \geq \eigenvalue_0(H) \ket{\psi}\!\bra{\psi} + (\eigenvalue_0(H) + \Delta(H)) (I - \ket{\psi}\!\bra{\psi}) = \eigenvalue_0(H)I + \Delta(H)(I - \ket{\psi}\!\bra{\psi})
    \]
    we get
    \[
        \eigenvalue_0(H) + \Delta(H)(1 - \bra{\psi}\!\tilde\rho\!\ket{\psi}) = \eigenvalue_0(H) + \Delta(H)\tr[(I - \ket{\psi}\!\bra{\psi})\tilde\rho] \leq \tr[H\tilde\rho] \leq \eigenvalue_0(H) + \beta.
    \]
    Thus, we get the following bound
    \[
        \tracedistance(\ket{\psi}\!{\bra{\psi}}, \tilde\rho) \leq \sqrt{1 - \bra{\psi}\!\tilde\rho\!\ket{\psi}} \leq \sqrt{\frac{\beta}{\Delta(H)}}.
    \]
\end{proof}

Additionally, we will use that success with probability close to one on the two rigidity tests certifies Bob's measurement on the \(Z\)-question up to the same isometry.
This follows from \cref{lmm:pauli-extraction} by setting \(a = 0\) and applying Parseval's identity, as in the proof of \cite[Corollary~\(6.7\)]{metger2024succinct}.

\begin{corollary}\label{cor:Z-measurement}
    Suppose that, for all \( \lambda \in \N\), a strongly \(\mu\)-signaling quantum strategy succeeds in the Pauli Braiding Test and in the Mixed-vs-Pure Basis Test of \( \nonlocalgame^{(\lambda)}\) with probability at least \( 1 - \varepsilon(\lambda)\).
    Let \(V^{(\lambda)}\) be the isometry from \cref{lmm:pauli-extraction}, also used in \cref{energy-upper-bound}.
    Then, for every Alice question \(q \in \inputsetalice^{(\lambda)}\) and any subset \( S^{(\lambda)} \subseteq \set{0,1}^{n^{(\lambda)}}\) we have
    \[
        \sum_{v \in S^{(\lambda)}} \norm{ \povmbob^{(\lambda)}_{Z, v} - (V^{(\lambda)})^\dagger (\pi_{Z, v} \otimes I) V^{(\lambda)}}_{\rho^{(\lambda)}_q}^2 \leq \bigO(\sqrt{\varepsilon(\lambda)} + \mu(\lambda)).
    \]
    Moreover, if the families of projective measurements \(\set*{N^{(\lambda)}_{X,v}}_v\) and \(\set*{N^{(\lambda)}_{Z,v}}_v\) are QPT-measurable, then \(\set{V^{(\lambda)}}_{\lambda \in \N}\) is efficient.
\end{corollary}

\begin{theorem}
    Suppose that each \(H^{(\lambda)}\) has a unique normalized ground state \(\ket{\psi^{(\lambda)}}\) and spectral gap \(\Delta(H^{(\lambda)}) > 0\).
    Suppose that, for all \( \lambda \in \N\), a strongly \(\mu\)-signaling quantum strategy succeeds in each of the Pauli Braiding Test and the Mixed-vs-Pure Basis Test of \( \nonlocalgame^{(\lambda)}\) with probability at least \( 1 - \varepsilon(\lambda)\) and in the Energy Test with probability at least \( \omega_h(H^{(\lambda)}) - \delta(\lambda)\) where \(\varepsilon(\lambda), \delta(\lambda) \geq 0\).
    Let \(\tau_\mathrm{Samp}^{(\lambda)}\) denote the distribution of the sample extracted using \(\functionsampling^{(\lambda)}\) conditioned on playing the Sampling Test, and let \(\tau_0^{(\lambda)}\) denote the distribution obtained by measuring \(\ket{\psi^{(\lambda)}}\) in the computational basis.
    Then there are universal constants \(C_1,C_2 > 0\) such that for every \(\lambda \in \N\)
    \[
        \totalvariationdistance(\tau_\mathrm{Samp}^{(\lambda)}, \tau_0^{(\lambda)}) \leq T_{H^{(\lambda)}}\paren*{\varepsilon(\lambda), \delta(\lambda)}
    \]
    where, for \(e,d \geq 0\)
    \[
        T_{H^{(\lambda)}}(e, d) \coloneq \sqrt{ \frac{2m^{(\lambda)} \max_{\tilde \ell} \abs{\gamma_{\tilde \ell}^{(\lambda)}} \paren*{d + C_1\paren*{e^{1/4} + \sqrt{\mu(\lambda)}}}}{\Delta(H^{(\lambda)})}} + C_2\paren*{e^{1/4} + \sqrt{\mu(\lambda)}}.
    \] 
    We suppress the dependence on \(\mu\).
\end{theorem}
\begin{proof}
        Let \(\strategy\) satisfy the hypotheses of the theorem.
        Let \(\overline \strategy\) denote the same strategy where we replace Bob's measurements by honest measurements.
        That is, define
        \[
            \tau_\mathrm{Samp}^{(\lambda)}(z) = \sum_{u_x, u_z} \tr[ \povmbob^{(\lambda)}_{Z, u_x \oplus z} \rho^{(\lambda)}_{\mathrm{Teleport}, (u_x, u_z)}]
        \]
        and
        \[
            Q^{(\lambda)}(z) = \sum_{u_x, u_z} \tr[(V^{(\lambda)})^\dagger (\pi_{Z, u_x \oplus z} \otimes I) V^{(\lambda)} \rho^{(\lambda)}_{\mathrm{Teleport}, (u_x, u_z)}].
        \]
        By \cref{cor:Z-measurement,lem:bob-perturbation-predicate} it follows that the total variation distance between the probability distributions \(p_S^{(\lambda)}(a,b\mid x,y)\) and \(p_{\overline S}^{(\lambda)}(a,b\mid x,y)\) for fixed question pair \( (\mathrm{Teleport}, Z)\) is bounded above by \(\bigO(\varepsilon(\lambda)^{1/4} + \sqrt{\mu(\lambda}))\). Thus, by the Data-Processing Inequality we get that \( \totalvariationdistance(\tau_\mathrm{Samp}^{(\lambda)}, Q^{(\lambda)}) \leq \bigO(\varepsilon(\lambda)^{1/4} + \sqrt{\mu(\lambda)})\) since the sampling function classically post-processes the players' answers. 
        By the Pauli correction rule,
        \[
            \sigma_X(u_x)\sigma_Z(u_z)\pi_{Z,z} \sigma_Z(u_z)\sigma_X(u_x) = \pi_{Z, u_x \oplus z}.
        \]
        Thus, using \cref{eq:rho-tilde} and cyclicity of the trace
        \begin{align*}
            \tr[\pi_{Z,z} \tilde \rho^{(\lambda)}] &= \sum_{u_x,u_z} \tr[(V^{(\lambda)})^\dagger \left(\pi_{Z, u_x \oplus z}\otimes I\right) V^{(\lambda)} \rho^{(\lambda)}_{\mathrm{Teleport}, (u_x,u_z)}] = Q^{(\lambda)}(z).
        \end{align*}
        Let \(\tau_0^{(\lambda)}\) denote the distribution obtained by measuring the ground state of \(H^{(\lambda)}\) in the computational basis.
        By \cref{energy-upper-bound,lemma:oneshot-4} and contractivity of trace distance under measurement,
        \[
            \totalvariationdistance(Q^{(\lambda)}, \tau_0^{(\lambda)}) \leq \sqrt{\frac{2m^{(\lambda)}\max_{\tilde \ell}\abs{\gamma_{\tilde \ell}^{(\lambda)}}}{\Delta(H^{(\lambda)})}\paren*{\delta(\lambda) + \bigO\paren*{\varepsilon(\lambda)^{1/4} + \sqrt{\mu(\lambda)}}}}.
        \]
        Combining this with the bound on \(\totalvariationdistance(\tau_\mathrm{Samp}^{(\lambda)}, Q^{(\lambda)})\) and the triangle inequality gives
        \[
            \totalvariationdistance(\tau_\mathrm{Samp}^{(\lambda)}, \tau_0^{(\lambda)}) \leq T_{H^{(\lambda)}}\paren*{\varepsilon(\lambda), \delta(\lambda)}.
        \]
        This proves the statement.
\end{proof}

Consider now a strongly \(\mu\)-signaling quantum strategy that wins the overall game \( \nonlocalgame^{(\lambda)}\) with probability at least
\[
    1 - p_\mathrm{ET}^{(\lambda)} \frac{1}{2m^{(\lambda)} \max_{\tilde \ell} \abs{\gamma^{(\lambda)}_{\tilde \ell}}} \sum_{\ell = 1}^{m^{(\lambda)}} \abs{\gamma_\ell^{(\lambda)}} - \varepsilon(\lambda).
\]
Then, by \cref{lem:global-to-local} we have that this strategy wins the Energy Test with probability at least
\[
    1 - \frac{1}{2m^{(\lambda)} \max_{\tilde \ell}\abs{\gamma^{(\lambda)}_{\tilde\ell}}} \sum_{\ell =1}^{m^{(\lambda)}} \abs{\gamma_\ell^{(\lambda)}} - \frac{\varepsilon(\lambda)}{p_\mathrm{ET}^{(\lambda)}}
\]
and each of the Pauli Braiding Test and the Mixed-vs-Pure Basis Test with probability at least
\begin{align*}
    &1 - \frac{p_\mathrm{ET}^{(\lambda)}\frac{1}{2m^{(\lambda)} \max_{\tilde \ell}\abs{\gamma^{(\lambda)}_{\tilde\ell}}}\sum_{\ell = 1}^{m^{(\lambda)}} \abs{\gamma_\ell^{(\lambda)}} + \varepsilon(\lambda)}{\min\{p_\mathrm{PBT}^{(\lambda)}, p_\mathrm{MVP}^{(\lambda)}\}}. 
\end{align*}
Using that \( \sum_{\ell = 1}^{m^{(\lambda)}} \abs{\gamma_\ell^{(\lambda)}} \leq m^{(\lambda)} \max_{\tilde\ell}\abs{\gamma^{(\lambda)}_{\tilde\ell}}\) we get that the strategy wins each of the Pauli Braiding Test and the Mixed-vs-Pure Basis Test with probability at least
\[
    1 - \frac{p_\mathrm{ET}^{(\lambda)} + 
    2\varepsilon(\lambda)}{2\min\{p^{(\lambda)}_\mathrm{PBT}, p_\mathrm{MVP}^{(\lambda)}\}}.
\]

This shows that the output distribution of the sampling function is within total variation distance \[T_{H^{(\lambda)}}\paren*{\frac{p_\mathrm{ET}^{(\lambda)} +  2\varepsilon(\lambda)}{2 \min\{p_\mathrm{PBT}^{(\lambda)}, p_\mathrm{MVP}^{(\lambda)}\}}, \frac{\varepsilon(\lambda)}{p_\mathrm{ET}^{(\lambda)}}} \] of the distribution obtained by measuring the ground state of the Hamiltonian in the standard basis.
Thus, by using \cref{sampbqp-to-hamiltonian} with accuracy parameter \( \kappa(\lambda)/2 \), \cref{cor:completeness-soundness-selftest}, and by only looking at the relevant part of the output of the sampling function (that is, ignoring the outcome bits corresponding to the clock register, workspace and ancilla qubits) we get the following.

\begin{corollary}\label{cor:sampbqp-to-sampling-self-test-with-repetitions}
    For every family of \(\mathsf{SampBQP}\)-distributions \((D_{x^{(\lambda)}})_{\lambda \in \N}\) and every function \(\kappa \colon \N \to (0,1)\), there exists a family of Hamiltonians \((H^{(\lambda)})_{\lambda\in \N}\) each constructible in time \(\poly(\abs{x^{(\lambda)}}, 1/\kappa(\lambda))\) such that the following holds.
    For every \(\mu\colon \N \to [0, \infty)\) and every \(\varepsilon\colon \N \to [0,1]\), the Hamiltonian Sampling Game, with 
    \(s^{(\lambda)}\) now returning only the designated output bits \((v \oplus u_x)\vert_{\mathrm{out}^{(\lambda)}}\), is a 
    \( (\thresholdprobability^{(\lambda)},\mu(\lambda), \varepsilon(\lambda), \delta(\lambda))\)-sampling self-test for \(D_{x^{(\lambda)}}\), where
    \[
        \delta(\lambda) = \min\set*{1,\frac{\kappa(\lambda)}2 + T_{H^{(\lambda)}}\paren*{ \frac{p_\mathrm{ET}^{(\lambda)} + 2\varepsilon(\lambda)}{2 \min \{ p_\mathrm{PBT}^{(\lambda)}, p_\mathrm{MVP}^{(\lambda)}\}}, \frac{\varepsilon(\lambda)}{p_\mathrm{ET}^{(\lambda)}}}}
    \]
    and
    \[
        \thresholdprobability^{(\lambda)} = 1 - p_\mathrm{ET}^{(\lambda)} \frac{\sum_{\ell = 1}^{m^{(\lambda)}} \abs{\gamma_\ell^{(\lambda)}}}{2m^{(\lambda)} \max_{\tilde \ell} \abs{\gamma_{\tilde\ell}^{(\lambda)}}}.
    \]
    Here, the dependence of \(T_{H^{(\lambda)}}\) on \(\mu\) is suppressed.
    Furthermore, for every integer \(N^{(\lambda)} \geq 1\) and \( 0 \leq \tilde \varepsilon(\lambda) \leq \varepsilon(\lambda)\), the corresponding protocol with \(N^{(\lambda)}\) repetitions
    has completeness error at most
    \[
        \min\set*{1,\exp(-\frac{\tilde\varepsilon(\lambda)^2 N^{(\lambda)}}{2\thresholdprobability^{(\lambda)}}) + \exp(-\frac{p_\mathrm{Samp}^{(\lambda)} N^{(\lambda)}}8)}
     \]  
     and soundness error against sequential strongly \(\mu\)-signaling quantum strategies at most
    \[
        \min\set*{1, {\sqrt{\frac{\ln 2}{p_{\mathrm{Samp}}^{(\lambda)}N^{(\lambda)}}}} + \delta(\lambda) + (1-\delta(\lambda))  \min_{\eta \in J^{(\lambda)}} \paren*{ \exp(-\frac{(\Delta_\eta^{(\lambda)})^2 N^{(\lambda)}}{2}) + \min \set*{ 1, \frac{2\eta}{p_\mathrm{Samp}^{(\lambda)}}}}}
    \]
    where \( \Delta_\eta^{(\lambda)} = \eta\varepsilon(\lambda) -\tilde \varepsilon(\lambda) - (1-\eta)\paren*{\omega_{\mu(\lambda)}(\mathcal{G}^{(\lambda)}) - \thresholdprobability^{(\lambda)}}\) and 
    \( J^{(\lambda)} = \set*{\eta \in [0,1] \colon \Delta_\eta^{(\lambda)} \geq 0}\).
    Here, \(\pi^{(\lambda)}(\Gamma^{(\lambda)}) = p_\mathrm{Samp}^{(\lambda)}\), and \(J^{(\lambda)}\) is nonempty because \(\Delta_1^{(\lambda)} = \varepsilon(\lambda) - \tilde \varepsilon(\lambda) \geq 0\).
\end{corollary}

%% file: cvqc-sampling.tex
\section{Classical Verification of SampBQP}
In the previous section we saw that for every family of \(\sampbqp\)-distributions and for every accuracy parameter, there exists a family of local XZ-Hamiltonians such that the corresponding Hamiltonian Sampling Game is a sampling self-test.
We now choose the protocol parameters so that polynomially many repetitions in \(\lambda\) suffice to achieve negligible completeness error and inverse-polynomial soundness error against sequential strongly \(\mu\)-signaling quantum strategies.

\begin{corollary}\label{cor:efficient-sampling-protocol-sampbqp}
    For every family of \(\sampbqp\)-distributions \( (D_{x^{(\lambda)}})_{\lambda \in \N}\) with \( \abs{x^{(\lambda)}}\) polynomially bounded in \(\lambda\) and every inverse-polynomial accuracy parameter \(0 < \kappa(\lambda) < 1\), there exists a family of Hamiltonians \((H^{(\lambda)})_{\lambda \in \N}\), each constructible in polynomial time given \(x^{(\lambda)}\) and \(1^{\lceil 1/\kappa(\lambda)\rceil}\), and an efficiently computable choice of protocol parameters, independent of \(\mu\), such that the following holds.
    The protocol for the corresponding Hamiltonian Sampling Game uses polynomially many repetitions \(N = N^{(\lambda)}\) and has negligible completeness error.
    For every negligible function \(\mu\), its soundness error against sequential strongly \(\mu\)-signaling quantum strategies is at most \(\kappa(\lambda)\) for all sufficiently large \(\lambda\).
\end{corollary}

\begin{proof}
    Let \( (D_x)_{x \in \{0,1\}^*}\) be a sampling problem in \(\sampbqp\). Without loss of generality, assume that \(1/\kappa(\lambda) \in \N\), otherwise replace \(\kappa(\lambda)\) by \(1/\lceil 1/\kappa(\lambda)\rceil\leq \kappa(\lambda)\).
    On public inputs \( 1^\lambda, 1^{1/\kappa(\lambda)}\), and \( x^{(\lambda)}\), we apply \cref{sampbqp-to-hamiltonian} with accuracy \(\kappa(\lambda)/2\) to construct \(H^{(\lambda)}\) in time \(\poly(\abs{x^{(\lambda)}}, 1/\kappa(\lambda)) = \poly(\lambda)\).
    By \cref{cor:sampbqp-to-sampling-self-test-with-repetitions}, the family of Hamiltonian Sampling Games \(\set{\nonlocalgame^{(\lambda)}}_{\lambda \in \N}\), with \(\Gamma^{(\lambda)} = \set{(\mathrm{Teleport}, Z)}\) and sampling function \(s^{(\lambda)}((u_x,u_z),v,(\mathrm{Teleport},Z)) = (v \oplus u_x)\vert_{\mathrm{out}^{(\lambda)}}\) where \(\mathrm{out}^{(\lambda)}\) denotes the designated output positions, is a 
    \[ 
        \paren*{
            \thresholdprobability^{(\lambda)},
            \mu(\lambda), \varepsilon(\lambda), 
            \min\set*{1,\frac{\kappa(\lambda)}2 + T_{H^{(\lambda)}}\paren*{\frac{p^{(\lambda)}_\mathrm{ET} + 2 \varepsilon(\lambda)}{2 \min \{ p^{(\lambda)}_\mathrm{PBT}, p^{(\lambda)}_\mathrm{MVP}\}}, \frac{\varepsilon(\lambda)}{p^{(\lambda)}_\mathrm{ET}}}}}
    \]
    sampling self-test for \( (D_{x^{(\lambda)}})_\lambda\).
    Choose a sufficiently large constant \(K\) and set
    \[
        k(\lambda) = \frac{\kappa(\lambda)}{K\paren*{m^{(\lambda)} \max_{\tilde \ell} \abs{\gamma_{\tilde \ell}^{(\lambda)}}+1}}.
    \]
    Then, choose parameters as follows:
    \begin{align*}
        p_\mathrm{ET}^{(\lambda)} &= k(\lambda)^9, \\
        p_\mathrm{PBT}^{(\lambda)} = p_\mathrm{MVP}^{(\lambda)} = p_\mathrm{Samp}^{(\lambda)} &= \frac{1 - k(\lambda)^9}{3} \eqcolon q(\lambda), \\
        \varepsilon(\lambda) &= k(\lambda)^{11}, \\
        \eta(\lambda) &= \frac{\kappa(\lambda)q(\lambda)}{16}, \\
        \tilde \varepsilon (\lambda) &= \frac{\eta(\lambda) \varepsilon(\lambda)}{4} = \frac{\kappa(\lambda) k(\lambda)^{11}q(\lambda)}{64},  \\
        N^{(\lambda)} &= \left\lceil \frac{8192 \lambda}{\kappa(\lambda)^2 q(\lambda)^2\varepsilon(\lambda)^2} \right\rceil.
    \end{align*}
    These parameters are independent of \(\mu\) and efficiently computable from the public inputs.
    Each positive probability and error parameter chosen above is bounded below by an inverse polynomial in \(\lambda\), and \(N^{(\lambda)}\) is polynomially bounded.
    First, note that
    \begin{align*}
        T_{H^{(\lambda)}}\paren*{e, d} &\leq 
        \sqrt{ \frac{2m^{(\lambda)} \max_{\tilde\ell} \abs{\gamma_{\tilde\ell}^{(\lambda)}}\paren*{d + \bigO((e)^{1/4} + \sqrt{\mu(\lambda)})}}{3/4}} + \bigO(e^{1/4} + \sqrt{\mu(\lambda})) \\
        &\leq \sqrt{ \frac{2m^{(\lambda)} \max_{\tilde\ell}\abs{\gamma_{\tilde\ell}^{(\lambda)}}}{3/4}}d^{1/2} + \paren*{\sqrt{ \frac{2m^{(\lambda)} \max_{\tilde\ell}\abs{\gamma_{\tilde\ell}^{(\lambda)}}}{3/4}} + 1} C(e^{1/8} + \mu(\lambda)^{1/4})
    \end{align*}
    for \(0 \leq e \leq 1, d \geq 0\), sufficiently large \(\lambda\) such that \(\mu(\lambda) \leq 1\) and sufficiently large constant \(C\).
    In particular,
    \begin{multline*}
        T_{H^{(\lambda)}}\paren*{\frac{p^{(\lambda)}_\mathrm{ET} + 2 \varepsilon(\lambda)}{2 \min \set{p^{(\lambda)}_\mathrm{PBT}, p^{(\lambda)}_\mathrm{MVP}}}, \frac{\varepsilon(\lambda)}{p^{(\lambda)}_\mathrm{ET}}} \leq \sqrt{ \frac{8m^{(\lambda)} \max_{\tilde\ell} \abs{\gamma_{\tilde\ell}^{(\lambda)}}}{3}} k(\lambda)  \\
        + \paren*{ \sqrt{ \frac{8m^{(\lambda)} \max_{\tilde\ell} \abs{\gamma_{\tilde\ell}^{(\lambda)}}}{3} } + 1}C\paren*{\paren*{ \frac 32 \frac{k(\lambda)^9 + 2k(\lambda)^{11}}{1 - k(\lambda)^9}}^{1/8} + \mu(\lambda)^{1/4}}.
    \end{multline*}
    Using that 
    \[
        \paren*{\frac32 \frac{k(\lambda)^9 + 2k(\lambda)^{11}}{1 - k(\lambda)^9}}^{1/8} \leq \paren*{\frac 92 k(\lambda)^9}^{1/8} \leq k(\lambda)
    \]
    for sufficiently large \(K\), ensuring \(k(\lambda) \leq 2/9\), we can upper-bound this further and get
    \begin{align*}
        T_{H^{(\lambda)}} \paren*{ \frac{p_\mathrm{ET}^{(\lambda)} + 2 \varepsilon(\lambda)}{2 \min \{p_\mathrm{PBT}^{(\lambda)}, p_\mathrm{MVP}^{(\lambda)}\}}, \frac{\varepsilon(\lambda)}{p_\mathrm{ET}^{(\lambda)}}} &\leq C^\prime\paren*{ \sqrt{\frac{8m^{(\lambda)} \max_{\tilde \ell} \abs{\gamma^{(\lambda)}_{\tilde \ell}}}3 + 1}}(k(\lambda) + \mu(\lambda)^{1/4})
    \end{align*}
    for some universal constant \(C^\prime\).

    Consider the sampling protocol corresponding to this sampling self-test with \(N^{(\lambda)}\) repetitions, \( \tilde\varepsilon(\lambda)\) chosen above, and strongly \(\mu\)-signaling soundness.
    By \cref{cor:sampbqp-to-sampling-self-test-with-repetitions}, the completeness error is at most
    \[
        \exp(-\frac{\tilde\varepsilon(\lambda)^2 N^{(\lambda)}}{2\thresholdprobability^{(\lambda)}}) + \exp( - \frac{p^{(\lambda)}_\mathrm{Samp}N^{(\lambda)}}{8})
    \]
    and the soundness error is at most
    \begin{multline*}
        \sqrt{\frac{\ln 2}{p_\mathrm{Samp}^{(\lambda)}N^{(\lambda)}}} + 
        \frac{\kappa(\lambda)}{2} + T_{H^{(\lambda)}}\paren*{\frac{p^{(\lambda)}_\mathrm{ET} + 2\varepsilon(\lambda)}{2 \min\{p^{(\lambda)}_\mathrm{PBT}, p^{(\lambda)}_\mathrm{MVP}\}}, \frac{\varepsilon(\lambda)}{p^{(\lambda)}_\mathrm{ET}}} \\
        + \min_{t \in J^{(\lambda)}} \paren*{\exp(- \frac{(\Delta_{t}^{(\lambda)})^2 N^{(\lambda)}}{2}) + \frac{2t}{p_\mathrm{Samp}^{(\lambda)}}}
    \end{multline*}
    where \(\Delta_t^{(\lambda)} = t \varepsilon(\lambda) - \tilde\varepsilon(\lambda) - (1-t) \paren*{\omega_{\mu(\lambda)}(\nonlocalgame^{(\lambda)})-\thresholdprobability^{(\lambda)}}\) and \(J^{(\lambda)} = \set*{t \in [0,1] \colon \Delta_{t}^{(\lambda)} \geq 0}\).

    First, since \(\mu(\lambda)\) is negligible, we get that for \(\lambda\) large enough 
    \[
        C^\prime\paren*{ \sqrt{\frac{8m^{(\lambda)} \max_{\tilde \ell}\abs{\gamma^{(\lambda)}_{\tilde\ell}}}3+1}}\mu(\lambda)^{1/4} \leq \frac{\kappa(\lambda)}{16}.
    \]
    Next, we get that 
    \[
        C^\prime \sqrt{\frac{8 m^{(\lambda)} \max_{\tilde \ell} \abs{\gamma^{(\lambda)}_{\tilde\ell}}}3 + 1}k(\lambda) \leq {\frac{\kappa(\lambda)}{16}}
    \]
    for sufficiently large constant \(K\).
    Moreover, we get
    \[
        \sqrt{\frac{\ln 2}{p_\mathrm{Samp}^{(\lambda)}N^{(\lambda)}}} \leq \kappa(\lambda) \varepsilon(\lambda) \sqrt{\frac{q(\lambda) \ln 2}{8192 \lambda}} \leq \frac{\kappa(\lambda)}{8}.
    \]
    It remains to show that
    \[
        \exp(-\frac{(\Delta_{\eta(\lambda)}^{(\lambda)})^2N^{(\lambda)}}{2}) + \frac{2\eta(\lambda)}{p_\mathrm{Samp}^{(\lambda)}} \leq \frac{\kappa(\lambda)}4.
    \]
    Recall that if a strategy succeeds in each of the Pauli Braiding Test and the Mixed-vs-Pure Basis Test with probability at least \( 1 - \hat\varepsilon(\lambda)\), then the probability of winning the Energy Test is upper-bounded by \cref{eq:conditional-upper-bound-energy-test}.
    Since the ground-state energy of the Hamiltonian is zero, this quantity is bounded above by
    \[
        1 - \frac{\sum_{\ell = 1}^{m^{(\lambda)}} \abs{\gamma^{(\lambda)}_{\ell}}}{2m^{(\lambda)} \max_{\tilde\ell} \abs{\gamma_{\tilde\ell}^{(\lambda)}}} + C_1( \hat\varepsilon(\lambda)^{1/4} + \sqrt{\mu(\lambda)})
    \]
    for some constant \(C_1\).
    Using this, observe that
    \begin{align*}
        \omega_{\mu(\lambda)}(\nonlocalgame^{(\lambda)}) - \thresholdprobability^{(\lambda)}
        &\leq \max_{0 \leq \hat\varepsilon_1(\lambda), \hat\varepsilon_2(\lambda) \leq 1} 
        \left(
        \begin{aligned}
        &- p_\mathrm{PBT}^{(\lambda)} \hat\varepsilon_1(\lambda) - p_\mathrm{MVP}^{(\lambda)} \hat\varepsilon_2(\lambda) \\
        &+ p_\mathrm{ET}^{(\lambda)} C_1 \paren*{ \max\{ \hat\varepsilon_1(\lambda), \hat\varepsilon_2(\lambda)\}^{1/4} + \sqrt{\mu(\lambda)}}
        \end{aligned}
        \right)\\
        &\leq \max_{0 \leq \hat\varepsilon(\lambda) \leq 1} \paren*{ - \frac{1-k(\lambda)^9}{3} \hat\varepsilon(\lambda) + k(\lambda)^9 C_1 \hat\varepsilon(\lambda)^{1/4}} + C_1 k(\lambda)^9 \sqrt{\mu(\lambda)}.
    \end{align*}
    For sufficiently large \(K\), the maximizer \(\hat \varepsilon(\lambda) = \paren*{\frac34 \frac{C_1k(\lambda)^9}{1 - k(\lambda)^9}}^{\frac 43}\) lies in \([0,1]\).
    Substituting this value gives
    \begin{align*}
        \omega_{\mu(\lambda)}(\nonlocalgame^{(\lambda)}) - \thresholdprobability^{(\lambda)}
        &\leq C_2 \frac{ k(\lambda)^{12}}{ (1-k(\lambda)^9)^{1/3}} + C_1 k(\lambda)^9 \sqrt{\mu(\lambda)} \\
        &\leq 2C_2 k(\lambda)\varepsilon(\lambda) + \frac{\kappa(\lambda)q(\lambda)k(\lambda)^{11}}{128}\\
        &\leq \frac{\kappa(\lambda) q(\lambda) k(\lambda)^{11}}{64} = \frac{\eta(\lambda)\varepsilon(\lambda)}{4}
    \end{align*}
    for sufficiently large \(K\) and \(\lambda\), where \( C_2 = \paren*{\frac 34C_1}^{ 4/3}\).
    In the second inequality we used that \((1-k(\lambda)^9)^{-1/3} \leq 2^{1/3} \leq 2\).
    Using this upper bound on the difference, we get that
    \[
        \Delta_{\eta(\lambda)}^{(\lambda)} = \eta(\lambda) \varepsilon(\lambda) - \frac{\eta(\lambda) \varepsilon(\lambda)}{4} - (1-\eta(\lambda))(\omega_{\mu(\lambda)}(\nonlocalgame^{(\lambda)}) - \thresholdprobability^{(\lambda)}) \geq \frac{\eta(\lambda) \varepsilon(\lambda)}{2} \geq 0
    \]
    and thus \(\eta(\lambda)\) is a valid choice.
    Therefore, we get
    \[
        \exp(-\frac{(\Delta_{\eta(\lambda)}^{(\lambda)})^2 N^{(\lambda)}}{2}) + \frac{2\eta(\lambda)}{p_\mathrm{Samp}^{(\lambda)}} \leq \exp(-4\lambda) + \frac{\kappa(\lambda)}8 \leq \frac{\kappa(\lambda)}{4}
    \]
    for sufficiently large \(\lambda\).
    Combining these estimates, the soundness error is at most
    \[
        \frac{\kappa(\lambda)}2 + \frac{\kappa(\lambda)}8 + \frac{\kappa(\lambda)}8 + \frac{\kappa(\lambda)}4 = \kappa(\lambda).
    \]

    The completeness error can be shown to be negligible:
    \begin{align*}
        &\exp(-\frac{\tilde \varepsilon(\lambda)^2 N^{(\lambda)}}{2 \thresholdprobability^{(\lambda)}}) + \exp(-\frac{p_\mathrm{Samp}^{(\lambda)}N^{(\lambda)}}{8}) \\
        &\leq \exp(-\frac{\kappa(\lambda)^2 q(\lambda)^2 \varepsilon(\lambda)^2}{2 \cdot 4096} \cdot \frac{8192 \lambda}{\kappa(\lambda)^2 q(\lambda)^2 \varepsilon(\lambda)^2}) + \exp(-\frac{1024 \lambda}{\kappa(\lambda)^2 q(\lambda) \varepsilon(\lambda)^2}) \\
        &\leq \exp(-\lambda) + \exp(-1024 \lambda).
    \end{align*}
    Here we used that \(\thresholdprobability^{(\lambda)} \leq 1\) and \(\kappa(\lambda), q(\lambda), \varepsilon(\lambda) \leq 1\) for sufficiently large \(\lambda\).
\end{proof}

\subsection{Information-Theoretic 2-Prover Protocol}

We adapt \cite[Definition~\(3.3\)]{chung2022constant} to the \(2\)-prover setting, that is, we define what it means for an interactive protocol between a classical verifier and two possibly entangled but noncommunicating provers to solve a sampling problem \((D_x)_{x \in \{0,1\}^*}\) in \(\sampbqp\).

\begin{definition}\label{def:SampBQP-Protocol}
    Let \(\Pi = (\verifier,\prover_1,\prover_2)\) be an interactive protocol between a \(\mathsf{PPT}\) verifier \(\verifier\) and two possibly entangled but noncommunicating provers \(\prover_1, \prover_2\).
    We say it is a \emph{protocol for the sampling problem \((D_x)_{x \in \{0,1\}^*}\) with completeness error \(c(\cdot)\) and statistical (resp.~computational) soundness} if the following conditions hold:
    \begin{itemize}
        \item On public inputs \(1^\lambda, 1^{\lceil 1/\kappa(\lambda)\rceil},\) and \(x \in \{0,1\}^{\mathsf{poly}(\lambda)}\), \(\verifier\) outputs \((d,z)\) where \(d \in \{\mathsf{Acc}, \mathsf{Rej}\}\).
        If \(d = \mathsf{Acc}\) then \(z \in \{0,1\}^{p(\abs{x})}\), otherwise \(z = \bot\).

        \item (Completeness): 
        There exist \(\mathsf{QPT}\) provers \((\prover_1,\prover_2)\) such that, for every inverse-polynomial accuracy parameter \(0 < \kappa(\lambda)<1\), every security parameter \(\lambda \in \N\), and every \(x \in \set{0,1}^{\poly(\lambda)}\),
        \[
            \Pr[d = \mathsf{Rej} \mid (d,z) \sample (\verifier,\prover_1,\prover_2)(1^\lambda, 1^{\lceil 1/\kappa(\lambda) \rceil},x)] \leq c(\lambda).
        \]

        \item (Statistical soundness): For all provers \((\prover_1^*, \prover_2^*)\), accuracy parameters \(\kappa(\lambda) = \frac{1}{\mathsf{poly}(\lambda)}\), sufficiently large \(\lambda \in \mathbb{N}\), and \(x \in \{0,1\}^{\mathsf{poly}(\lambda)}\), consider the following experiment:
        \begin{itemize}
            \item Let \( (d,z) \sample (\verifier,\prover_1^*, \prover_2^*)(1^\lambda, 1^{\lceil1/\kappa(\lambda)\rceil}, x)\).
            \item Define \( z_\mathrm{ideal}\) by
            \[
                \begin{cases} z_\mathrm{ideal} = \bot & d = \mathsf{Rej} \\ z_\mathrm{ideal} \sample D_x & d = \mathsf{Acc} \end{cases}
            \]
        \end{itemize}
        It holds that \( \totalvariationdistance((d,z) ,(d,z_\mathrm{ideal})) \leq \kappa(\lambda)\).

        \item (Computational soundness): For all \(\mathsf{QPT}\) provers \((\prover_1^*, \prover_2^*)\), \(\mathsf{QPT}\) distinguishers \(\mathcal{D}\), accuracy parameters \(\kappa(\lambda) = \frac{1}{\mathsf{poly}(\lambda)}\), sufficiently large \(\lambda \in \mathbb{N}\), and all \(x \in \{0,1\}^{\mathsf{poly}(\lambda)}\), let us define \(d,z,z_\mathrm{ideal}\) by the same experiment as above.
        It holds that
        \[
            \left| \Pr[\mathcal D\paren*{1^\lambda, 1^{\lceil 1/\kappa(\lambda)\rceil},x,d,z}=1] - \Pr[\mathcal D\paren*{1^\lambda, 1^{\lceil 1/\kappa(\lambda)\rceil},x,d,z_{\mathrm{ideal}}} = 1] \right| \leq \kappa(\lambda).
        \]
    \end{itemize}
\end{definition}

From \cref{cor:efficient-sampling-protocol-sampbqp} it follows that there exists a polynomial-time interactive protocol between a classical verifier \(\verifier\) and two possibly entangled but noncommunicating provers for the sampling problem \( (D_x)_{x \in \{0,1\}^*}\) with negligible completeness error and statistical soundness.

\begin{corollary}
    For every sampling problem \((D_x)_{x \in \set{0,1}^*}\) in \(\sampbqp\),
    there exists an interactive protocol between a PPT classical verifier \(\verifier\) and two possibly entangled but noncommunicating provers, with QPT honest provers, negligible completeness error and statistical soundness against computationally unrestricted noncommunicating provers.
\end{corollary}

\begin{proof}
    Use the protocol parameters from \cref{cor:efficient-sampling-protocol-sampbqp} and choose \(r^{(\lambda)} = \lambda + \left\lceil \log_2 N^{(\lambda)} \right\rceil\).
    By item~(iv) of \cref{sampbqp-to-hamiltonian}, applied with sampling accuracy \(\kappa(\lambda) /2\), Alice can prepare in each round a state whose trace distance from the ideal history state \(\ket{\psi^\mathrm{hist}_{x, \kappa(\lambda)/2}}\) is at most \(2^{-r^{(\lambda)}}\).
    Together with fresh shared EPR pairs and the exactly implementable honest measurements, this gives QPT honest provers.

    Contractivity of trace distance and a hybrid argument over the rounds imply that the ideal and implemented protocol outputs differ in total variation distance by at most
    \[
        N^{(\lambda)}2^{-r^{(\lambda)}} \leq 2^{-\lambda}.
    \]
    Thus, the completeness error is at most
    \[
        \min\set*{1, \exp(-\lambda) + \exp(-1024\lambda) + 2^{-\lambda}}
    \]
    which is negligible.
    Statistical soundness is unchanged and follows directly from \cref{cor:efficient-sampling-protocol-sampbqp}.
\end{proof}

\subsection{Computational 1-Prover Protocol}

In this section we will use the Hamiltonian Sampling Game introduced earlier and compile it under the generalized KLVY compiler.
We construct a sampling protocol by sequentially repeating the compiled game, 
with the verifier using fresh, independent randomness for question sampling and delegation in each round.
A malicious prover may retain quantum memory and correlate its behavior across rounds.
By the soundness of the compilation procedure, we can transfer the results from the information-theoretic two-prover setting to the single-prover setting under computational assumptions.

\paragraph{Generalized KLVY Compiler.}
The KLVY compiler \cite{kalai2023quantum} uses QFHE to compile any nonlocal game into a single-prover computational protocol.
Follow-up work \cite{bartusek2025power,bacho2025compiled} showed that the KLVY compiler can also be instantiated using blind delegation, allowing a broader range of computational assumptions.
We follow \cite{bartusek2025power} and recall the notion of \emph{generalized} KLVY compiler.
Without loss of generality, assume in the following that Alice's questions in the sampling game have the same length.

We recall the definition of blind classical delegation from \cite{bartusek2025power}.

\begin{definition}[Blind Classical Delegation of Quantum Computation]
    Let \(Q\) be a quantum circuit that takes as input a classical string \(x\) and a state on register \(\mathsf I\), and outputs a state on register \(\mathsf O\).
    The circuit size, classical input length, and numbers of qubits in these registers are polynomially bounded in the parameter \(\lambda\).
    A protocol for blind classical delegation of quantum computation consists of an interaction
    \[
        (\mathsf{O}, (r,s)) \leftarrow \left\langle \mathcal{S}\paren*{1^\lambda, Q, \abs{x}, \mathsf{I}}, \mathcal{C}\paren*{1^\lambda, Q, x} \right\rangle
    \]
    between
    \begin{itemize}
        \item a QPT server \( \mathcal{S}\paren*{1^\lambda, Q, \abs{x}, \mathsf{I}}\) with input the security parameter \( 1^\lambda \), circuit \(Q\), length \(\abs{x}\) of the classical string \(x\), and state on register \(\mathsf{I}\), and
        \item a PPT client \( \mathcal{C}\paren*{1^\lambda, Q, x}\) with input the security parameter \( 1^\lambda \), circuit \(Q\), and classical string \(x\).
    \end{itemize}
    At the end of the interaction, the server outputs a state on register \(\mathsf{O}\) and the client outputs classical strings \( (r,s)\).
    The protocol must satisfy the following properties.
    \begin{itemize}
        \item \emph{Correctness.} For any admissible quantum circuit \(Q\) and input \(x\), let \(\mathsf{IDEAL}[Q,x]\) be the map from \(\mathsf{I} \to \mathsf{O}\) defined by \( Q(x, \cdot)\), and let \( \mathsf{REAL}[Q,x]_\lambda\) be the map from \( \mathsf{I} \to \mathsf{O}\) induced by running the protocol
        \[
            (\mathsf{O}, (r,s)) \leftarrow \left \langle \mathcal{S}\paren*{1^\lambda, Q, \abs{x}, \mathsf{I}}, \mathcal{C}\paren*{1^\lambda, Q, x} \right\rangle
        \]
        and then applying \( \sigma_X(r) \sigma_Z(s)\) to register \(\mathsf{O}\).
        For every polynomial \(p\), there exists a negligible function \(\mathsf{negl}\) such that, for every \(\lambda\) and every admissible circuit \(Q\) and input \(x\) whose circuit size, input length, and input and output register sizes are at most \(p(\lambda)\),
        \[
        D_\Diamond(\mathsf{REAL}[Q, x]_\lambda, \mathsf{IDEAL}[Q, x]) \leq \mathsf{negl}(\lambda).
        \]
     
        Here \(D_\Diamond\) denotes the diamond distance, that is, given two quantum operations \(Q_0, Q_1\) that take as input a state on register \(A\), their diamond distance is defined as
        \[
            D_\Diamond(Q_0, Q_1) = \sup_{B} \max_{\rho_{AB}} \norm{(Q_0 \otimes I_B)\rho_{AB} - (Q_1 \otimes I_B)\rho_{AB}}_1.
        \]
        Note that the diamond distance upper-bounds the trace distance between the outputs of \(Q_0\) and \(Q_1\) on any input.
        
        \item \emph{Security.} 
        For every polynomial \(p\) and every nonuniform QPT adversary \(\mathcal A = \set{\mathcal A_\lambda}_\lambda\), there exists a negligible function \(\mathsf{negl}\) such that the following holds for every \(\lambda\).
        For every admissible circuit \(Q\), every pair of classical inputs \(x_0,x_1\) with \(\abs{x_0} = \abs{x_1}\), and every auxiliary state \(\rho_\lambda\), with all circuit, input, and register sizes bounded by \(p(\lambda)\), define
        \[
            (b_i, (r_i, s_i)) \leftarrow \left\langle \mathcal A_\lambda(1^\lambda, Q, \abs{x_i}, \rho_\lambda), \mathcal C(1^\lambda, Q, x_i)\right\rangle, \quad i \in \set{0,1}.
        \]
        Then
        \[
            \abs{\Pr[b_0 = 1] - \Pr[b_1 = 1]} \leq \mathsf{negl}(\lambda).
        \]
        Here, \(b_i\) is the bit output by the adversary after the interaction, including any QPT postprocessing.
        The auxiliary state \(\rho_\lambda\) may be arbitrary and need not be efficiently preparable.
    \end{itemize}
\end{definition}
As discussed in \cite{bartusek2025power}, the above definition implies that, 
if \(Q\) has a classical output, then the client can obtain this output with one extra message from the server using a one-time pad.
In the following definition we consider efficient quantum strategies for a family of sampling games, that is, the family of states is QPT-preparable and there exist QPT algorithms that perform the Alice and Bob measurements.

\begin{definition}[Generalized KLVY Compiler]
    Let \( \mathcal{G} = \set{(\mathcal{G}^{(\lambda)}, \functionsampling^{(\lambda)})}_{\lambda \in \N}\) be a family of sampling games, let \( \Pi = \langle \mathcal{S}, \mathcal{C}\rangle\) be a blind classical delegation of quantum computation protocol, and let \( \strategy = \set{\strategy^{(\lambda)}}_{\lambda \in \N}, \strategy^{(\lambda)} = (\set{\povmalice^{(\lambda)}_{x,a}}, \set{\povmbob^{(\lambda)}_{y,b}}, \rho^{(\lambda)})\) be an efficient strategy for \(\nonlocalgame\).
    Assume that the question sampling, deciding membership in \(\Gamma^{(\lambda)}\), evaluating the sampling function, and implementing the verifier's acceptance rule are all efficient, and that questions and answers have polynomially bounded length in \(\lambda\).
    Let \( A_\strategy = \set{A^{(\lambda)}_S}_\lambda\) (resp.~\(B_\strategy = \set{B_\strategy^{(\lambda)}}_\lambda\)) denote the QPT algorithm that performs the Alice (resp.~Bob) measurement of \(\set{\strategy^{(\lambda)}}_\lambda\).
    The generalized KLVY-compiled protocol \( \mathsf{KLVY}[\nonlocalgame, \Pi, \strategy]\) is an interaction between a QPT prover \(\prover\) and a PPT verifier \(\verifier\) parameterized by \(\lambda\) and operates as follows:
    \begin{enumerate}
        \item The honest prover prepares the state \(\rho^{(\lambda)}\) on registers \(\mathcal H_A^{(\lambda)} \otimes \mathcal{H}_B^{(\lambda)}\).
        \item The verifier samples \( (x,y) \leftarrow \distributionquestions^{(\lambda)}\).
        \item The prover and verifier engage in a blind classical delegation of quantum computation protocol (with classical output)
        \[
            a \leftarrow \left\langle \mathcal{S}\paren*{1^\lambda, A_\strategy^{(\lambda)}, t^{(\lambda)}, \rho^{(\lambda)}}, \mathcal{C}\paren*{1^\lambda, A_\strategy^{(\lambda)}, x} \right \rangle
        \]
        with the prover playing the role of the server \(\mathcal{S}\) and the verifier playing the role of the client \(\mathcal{C}\), where \( t^{(\lambda)}\) denotes the length of the questions in \(\inputsetalice^{(\lambda)}\).
        The delegated circuit \(A_\strategy^{(\lambda)}\) acts only on \(\mathcal H_A^{(\lambda)}\) and produces the classical answer \(a\).
        In the honest execution, the server does not act on the reference register \(\mathcal H_B^{(\lambda)}\), which is used for the subsequent measurement.
        \item The verifier sends \(y\) to the prover.
        \item The prover runs \( b \leftarrow B_\strategy^{(\lambda)}(y)\) on \(\mathcal{H}_B^{(\lambda)}\) and sends \(b\) to the verifier.
        \item The verifier outputs \((w,z)\), where \(w =  \verificationfunction^{(\lambda)}(a,b \mid x,y)\) and 
        \[
            z = \begin{cases}
                s^{(\lambda)} (a,b,x,y) & \text{if }(x,y) \in \Gamma^{(\lambda)},\\
                \bot & \text{otherwise}.
            \end{cases}
        \]
    \end{enumerate}
    This interaction is denoted
    \[
        (w,z) \leftarrow \left \langle \prover(1^\lambda, \nonlocalgame^{(\lambda)}), \verifier(1^\lambda, \nonlocalgame^{(\lambda)}) \right \rangle
    \]
    where \(w\) is the score and \(z\) is the sample, or \(\bot\) when the questions are outside the sampling set.
\end{definition}

We next show that every QPT prover in the compiled protocol induces a strongly \(\mu\)-signaling strategy for negligible \(\mu\), and establish the corresponding statement for sequential repetition.

\begin{lemma}\label{lem:klvy-mu-signaling}
    Let \( \mathcal{G} = \set{(\mathcal{G}^{(\lambda)}, \functionsampling^{(\lambda)})}_{\lambda \in \N}\) be a family of sampling games and let \( \strategy = \set{\strategy^{(\lambda)}}_{\lambda \in \N}\) be an efficient quantum strategy for \(\{\nonlocalgame^{(\lambda)}\}\), and let \( \Pi = \langle \mathcal{S}, \mathcal{C}\rangle\) be a blind classical delegation of quantum computation protocol. 
    Then, for every QPT prover in \(\mathsf{KLVY}[\nonlocalgame, \Pi, \strategy]\), there exists a negligible function \(\mu_1\) such that the prover and verifier implement a strongly \(\mu_1\)-signaling quantum strategy.
    Moreover, for every polynomially bounded number of repetitions \(N^{(\lambda)}\) and every QPT prover in the sequentially repeated protocol, there exists a negligible function \(\mu_2\) such that the prover and verifier implement a sequential strongly \(\mu_2\)-signaling strategy.
    Here, questions and answers have polynomially bounded length, and the verifier uses fresh, independent randomness for question sampling and delegation in each round.
\end{lemma}

\begin{proof}
    Similarly to the proof of \cite[Theorem 6.23]{bartusek2025power}, we consider the purification of the interaction between the prover and the verifier during the blind delegation step, and then measure the verifier's output \(a\).
    For each verifier input \(x\), this defines a unitary \(U_x^{(\lambda)}\) that is applied to the initial state \( \ket{0}_A \ket{\psi^{(\lambda)}}_B\) where \(\ket{\psi^{(\lambda)}}\) is the initial state of the prover, \(\mathcal{H}_B^{(\lambda)}\) includes the working register of the prover along with the register that holds the transcript of communication between the prover and verifier, and \(\mathcal{H}_A^{(\lambda)}\) is the register required to implement the operations of the verifier.
    Then, \(\povmalice^{(\lambda)}_{x,a}\) is defined as \((\ket{a}\!\bra{a} \otimes I) U_x^{(\lambda)}\).

    We implement the prover's measurements coherently, using fresh ancillas.
    The resulting projective measurements have efficiently implementable associated binary observables.
    Indeed, a product of at most six of Bob's associated binary observables is an efficiently implementable unitary, and a Hadamard test, implementable to negligible implementation error, can measure the real or imaginary part of its expectation.
    Appending this test to the prover's delegation interaction gives a QPT adversary in the security experiment.
    A nonnegligible difference between these expectations for two Alice questions would therefore contradict the security of the blind classical delegation protocol.
    By nonuniformly hardcoding the question pair, product, and choice of real or imaginary part, this argument gives a single negligible bound.
    Thus, there exists a negligible function \(\mu_1\) such that the induced strategy is strongly \(\mu_1\)-signaling.

    The same argument establishes that the strategy is a sequential strongly \(\mu_2\)-signaling strategy for some negligible function \(\mu_2\).
    Fix a QPT prover and a polynomially bounded number of rounds.
    For every round \(j\) and positive-probability preceding history \(h\), the conditional prover state \(\rho_{j,h}^{(\lambda)}\) occupies polynomially many qubits and can be supplied as quantum auxiliary input.
    Since the current client uses fresh randomness, the same auxiliary state is admissible in both security experiments.
    If the maximum signaling violation over rounds, histories, question pairs, and products were nonnegligible, a nonuniform adversary could hardcode the corresponding labels, receive \(\rho_{j,h}^{(\lambda)}\) as auxiliary input, and run the Hadamard test above, contradicting the security of the blind classical delegation protocol.

    Thus, the interaction of verifier and prover in the sequentially repeated game, with fresh independent verifier randomness in each round, gives rise to a sequential strongly \(\mu_2\)-signaling strategy.
\end{proof}

\paragraph{Protocol for SampBQP.}

We recall the definition of a single-prover verification protocol for \(\mathsf{SampBQP}\) from \cite{chung2022constant}.
\begin{definition}[{\cite[Definition~\(3.3\)]{chung2022constant}}]
    Let \( \Pi = (\verifier, \prover)\) be an interactive protocol between a classical verifier \(\verifier\) and a quantum prover \(\prover\).
    We say it is a \emph{protocol for the sampling problem \( (D_x)_{x \in \{0,1\}^*}\) with completeness error \(c(\cdot)\) and statistical (resp.~computational) soundness} if the following conditions hold:
    \begin{itemize}
        \item On public inputs \(1^\lambda, 1^{\lceil 1/\kappa(\lambda)\rceil}\) and \(x \in \{0,1\}^{\poly(\lambda)}\), \(\verifier\) outputs \( (d,z) \) where \( d \in \set{\mathsf{Acc}, \mathsf{Rej}}\).
        If \( d = \mathsf{Acc}\), then \( z \in \set{0,1}^{p(\abs{x})}\), otherwise \( z = \bot\).
        \item (Completeness): 
        There exists a \(\mathsf{QPT}\) prover \(\prover\) such that, for every inverse-polynomial accuracy parameter \(0 < \kappa(\lambda)<1\), every security parameter \(\lambda \in \N\), and every \(x \in \set{0,1}^{\poly(\lambda)}\),
        \[
            \Pr[d = \mathsf{Rej} \mid (d,z) \sample \Pi(1^\lambda, 1^{\lceil 1/\kappa(\lambda) \rceil},x)] \leq c(\lambda).
        \]
        
        \item (Statistical soundness): For all provers \(\prover^*\), accuracy parameters \( \kappa(\lambda) = \frac{1}{\poly(\lambda)}\), sufficiently large \( \lambda \in \N\), and \( x \in \set{0,1}^{\poly(\lambda)}\), consider the following experiment:
        \begin{itemize}
            \item Let \( (d,z) \sample (\verifier, \prover^*)(1^\lambda, 1^{\lceil 1/\kappa(\lambda)\rceil}, x)\).
            \item Define \( z_\mathrm{ideal}\) by
            \[
                \begin{cases}
                    z_\mathrm{ideal} = \bot & d = \mathsf{Rej} \\
                    z_\mathrm{ideal} \sample D_x & d = \mathsf{Acc}
                \end{cases}.
            \]
            It holds that \( \totalvariationdistance((d,z), (d, z_\mathrm{ideal})) \leq \kappa(\lambda)\).
        \end{itemize}
        \item (Computational soundness): For all \(\mathsf{QPT}\) provers \( \prover^*\), \(\mathsf{QPT}\) distinguishers \(\mathcal{D}\), accuracy parameters \( \kappa(\lambda) = \frac{1}{\poly(\lambda)}\), sufficiently large \( \lambda \in \N\), and all \( x \in \set{0,1}^{\poly(\lambda)}\), let us define \( d, z, z_\mathrm{ideal}\) by the same experiment as above.
        Then
        \[
            \left| \Pr[\mathcal D\paren*{1^\lambda, 1^{\lceil 1/\kappa(\lambda)\rceil},x,d,z}=1] - \Pr[\mathcal D\paren*{1^\lambda, 1^{\lceil 1/\kappa(\lambda)\rceil},x,d,z_{\mathrm{ideal}}} = 1] \right| \leq \kappa(\lambda).
        \]
    \end{itemize}
\end{definition}

We show that the Hamiltonian Sampling Game, when compiled through the generalized KLVY compiler, satisfies the above definition. 

\begin{corollary}
    For every sampling problem \( (D_x)_x\) in \(\sampbqp\), assuming the existence of oblivious state preparation (OSP) or trapdoor claw-free functions (TCFs) secure against nonuniform QPT adversaries with quantum advice, there exists a polynomial-time interactive protocol between a classical verifier \(\verifier\) and a \(\mathsf{QPT}\) prover with negligible completeness error and computational soundness.
\end{corollary}

\begin{proof}
    Consider the protocol where, given accuracy parameter \(\kappa(\lambda) = 1/\poly(\lambda)\) and input \(x^{(\lambda)}\), prover and verifier construct the local XZ-Hamiltonian \(H^{(\lambda)} = H_{x^{(\lambda)}, \kappa(\lambda)/2}\) from \cref{sampbqp-to-hamiltonian} with accuracy \(\kappa(\lambda)/2\), and run the sampling protocol with each round compiled using the generalized KLVY compiler instantiated from OSP or TCFs \cite{bartusek2025power,bacho2025compiled}.
    The sampling function is \( s^{(\lambda)}((u_x, u_z), v, (\mathrm{Teleport}, Z)) = (v \oplus u_x)\vert_{\mathrm{out}^{(\lambda)}}\) where \(\mathrm{out}^{(\lambda)}\) denotes the designated output positions.
    We choose the test probabilities, thresholds, and number of repetitions exactly as in the proof of \cref{cor:efficient-sampling-protocol-sampbqp} and we again may assume \(1/\kappa(\lambda) \in \N\).
    Set \(\Lambda = \lambda + \abs{x^{(\lambda)}} + \lceil 1/\kappa(\lambda)\rceil\).
    In each blind delegation call, we use security parameter \(\Lambda\) instead of \(\lambda\).
    The test probabilities, thresholds, and number of repetitions remain as chosen above.
    For completeness, compare with the ideal honest strategy using the exact history state.
    By item~(iv) of \cref{sampbqp-to-hamiltonian}, applied with sampling accuracy \(\kappa(\lambda)/2\) and precision \(r = \Lambda\), we can prepare a state \(\widetilde\rho^{(\lambda)}\) satisfying
    \[
        \tracedistance\left(\widetilde\rho^{(\lambda)}, \ket{\psi^{\mathrm{hist}}_{x^{(\lambda)}, \kappa(\lambda)/2}}\bra{\psi^{ \mathrm{hist}}_{x^{(\lambda)},\kappa(\lambda)/2}}\right) \leq 2^{-\Lambda}.
    \]
    In each round, the honest prover prepares this state on an Alice-only register, together with the required EPR pairs, and performs the honest measurements.
    Any state preparation workspace is retained as unused Alice ancillas, on which all subsequent honest measurements act trivially.
    The remaining operations, including the measurements for teleportation, are exactly implementable over the fixed gate set.

    Let \(\widetilde\strategy\) denote this implemented strategy.
    Its preparation and measurement circuits are constructible in polynomial time from the inputs, so we apply the generalized KLVY compiler to \(\widetilde\strategy\).
    By the contractivity of trace distance, replacing the ideal history state by \(\widetilde\rho^{(\lambda)}\) changes the uncompiled one-round output distribution by total variation distance at most \(2^{-\Lambda}\).
    The implemented honest strategy, using this state preparation circuit in place of the ideal state, is efficient in the sense required by the compiler.
    Since the construction runs in polynomial time in \(\lambda, \abs{x^{(\lambda)}}\), and \(\lceil 1/\kappa(\lambda)\rceil\), there is a fixed polynomial \(P\) bounding the number of repetitions and the sizes of all delegated computations by \(P(\Lambda)\).
    By the correctness of the blind delegation scheme, there is a negligible function \(\nu\) such that every delegated computation differs from its ideal implementation by diamond distance at most \(\nu(\Lambda)\).
    Here, diamond-distance correctness is applied to \(\mathcal H_A^{(\lambda)}\), with \(\mathcal H_B^{(\lambda)}\) as a reference register.
    It therefore bounds the trace-norm difference between the real and ideal joint states of the classical answer \(a\) and Bob's register \(\mathcal H_B^{(\lambda)}\).
    Bob's subsequent measurement and the verifier's classical postprocessing cannot increase this distance, so the same negligible bound controls the total variation distance between the real and ideal output distributions of the round.
    A hybrid argument over the \(N^{(\lambda)} \leq P(\Lambda)\) rounds bounds the additional completeness error by \(P(\Lambda) (\nu(\Lambda) + 2^{-\Lambda})\).
    Define \(\eta(\lambda) \coloneq \sup_{\substack{t \in \N, t \geq \lambda}}\min\set*{1, P(t)(\nu(t) + 2^{-t})}\).
    Since \(P(t)(\nu(t) + 2^{-t})\) is negligible, so is \(\eta(\lambda)\).
    Together with the ideal completeness estimate from the proof of \cref{cor:efficient-sampling-protocol-sampbqp}, and using \(\Lambda \geq \lambda\), we obtain \(\Pr[d = \mathsf{Rej}] \leq \min \set*{1, \exp(-\lambda) + \exp(-1024\lambda) + \eta(\lambda)} \eqcolon c(\lambda)\).
    Thus, \(c(\lambda)\) is negligible.

    For every polynomially bounded family of public inputs, \(\lambda \leq \Lambda \leq \poly(\lambda)\), so the protocol remains efficient.
    Applying the security argument of \cref{lem:klvy-mu-signaling} with security parameter \(\Lambda\) gives a sequential strongly \(\mu\)-signaling strategy, where \(\mu\) is negligible in \(\lambda\).
    Thus, computational soundness follows from \cref{cor:efficient-sampling-protocol-sampbqp}.
\end{proof}

%% file: GH.tex
\appendix
\crefalias{section}{appendix}
\section{Effective Gowers--Hatami Theorem}\label{app:GH}

Let $G$ be a finite group (a generalization of the results in this section to compact topological groups can be found in \cite{kulpe2026grothendieck}).
We denote by $\ell^2(G)$ the Hilbert space of complex-valued functions on~$G$, with computational basis~$\ket g$ for $g \in G$.
There is a unitary representation of $G$ on $\ell^2(G)$, given by right multiplication with the inverse:
\[ R(g) \ket h := \ket{h g^{-1}} \qquad (g, h \in G). \]

For any finite-dimensional Hilbert space $\mathcal H$, we can identify $\ell^2(G) \ot \mathcal H$ with~$\ell^2(G, \mathcal H)$, the Hilbert space of $\mathcal H$-valued functions.
For a quantum state~$\rho$ on~$\mathcal H$ and any Hilbert space~$\mathcal K$, we will also use the state-weighted (positive semidefinite) inner product~$\braket{A}{B}_\rho := \tr (A^\dagger B \rho)$ on the space of linear operators $\mathcal H \to \mathcal K$, with associated (semi)norm~$\norm{A}_\rho := \braket{A}{A}_\rho^{1/2} = \tr[A^\dagger A \rho]^{1/2}$.
We observe that $\norm{W A}_\rho \leq \norm{A}_\rho$ for any contraction~$W \colon \mathcal K \to \mathcal L$ (i.e., $\norm{W} \leq 1$ or $W^\dagger W \leq I$).

The following variant of the Gowers--Hatami theorem shows that an approximate representation can always be rounded into an exact one on a larger space, by a simple universal formula, with pointwise (worst-case) guarantees that hold for any state-weighted norm.

\begin{theorem}\label{thm:compGH}
For any function $f \colon G \to \mathrm U(\mathcal H)$, the linear map $V \colon \mathcal H \to \ell^2(G) \ot \mathcal H$ defined by
\begin{align*}
  V = \frac1{\sqrt{\abs{G}}} \sum_{g \in G} \ket g \ot f(g)
\end{align*}
is an isometry.
Moreover, for every $g \in G$ and any state $\rho$ on $\mathcal H$:
\begin{align*}
  \norm{ V f(g) - ( R(g) \ot I_{\mathcal H} ) V }_\rho^2 = \E_{h \in G} \norm{ f(h) f(g) - f(hg) }_\rho^2
\end{align*}
and hence
\begin{align*}
  \norm{ f(g) - V^\dagger ( R(g) \ot I_{\mathcal H} ) V }_\rho^2 \leq \E_{h \in G} \norm{ f(h) f(g) - f(hg) }_\rho^2.
\end{align*}
\end{theorem}
\begin{proof}
Because each $f(g)$ is unitary, it is immediate that $V$ is an isometry.
Next, we observe:
\begin{align*}
  V f(g) - ( R(g) \ot I_{\mathcal H} ) V
&= \frac1{\sqrt{\abs{G}}} \sum_{h \in G} \left( \ket h \ot f(h) f(g) - \ket{h g^{-1}} \ot f(h) \right) \\
&= \frac1{\sqrt{\abs{G}}} \sum_{h \in G} \ket h \ot \left( f(h) f(g) - f(h g) \right),
\end{align*}
and hence
\begin{align*}
  \norm{ V f(g) - ( R(g) \ot I_{\mathcal H} ) V }_\rho^2
= \frac1{\abs{G}} \sum_{h \in G} \norm{f(h) f(g) - f(h g)}_\rho^2.
\end{align*}
This proves the desired equality.
The inequality follows from this and the fact that $V$ is an isometry, so $V^\dagger$ is a contraction.
\end{proof}

We note that our proof is distinct from the one given recently in \cite{metger2024succinct}; we construct the isometry explicitly rather than implicitly as a Stinespring dilation.
In fact, it is not hard to see that our isometry is equivalent to the one given in \cite{vidicknotes}, up to a noncommutative Fourier transform.
By avoiding the latter, it becomes transparent that the isometry has a direct algorithmic interpretation.
Indeed:

\begin{lemma}\label{lem:efficient_V}
The isometry~$V$ in \cref{thm:compGH} can be implemented by the composition of the following two subroutines:
\begin{enumerate}[noitemsep]
    \item Add a register with Hilbert space~$\ell^2(G)$ in the uniform superposition:
    $\frac1{\sqrt{\abs{G}}} \sum_{g \in G} \ket{g}$.
    \item Apply the controlled approximate representation:
    $U_f \left( \ket g \ot \ket\psi \right) = \ket g \ot f(g) \ket \psi$.
\end{enumerate}
In particular, $V$ can be implemented by a polynomial-time algorithm if this is the case for these subroutines (for the same suitable input model).
\end{lemma}

In applications, we are typically interested in rounding towards an irreducible representation of a specific type (e.g., the fundamental representation of the Weyl--Heisenberg group).
The following theorem provides a general criterion to this end.

\begin{theorem}\label{thm:effGH}
Let $\lambda \colon G \to \mathrm{U}(\mathcal H_\lambda)$ be an irreducible representation of~$G$ with character~$\chi_\lambda$ and dimension~$d_\lambda$, and denote by $\ket{\Phi^+_\lambda} \in \mathcal H_\lambda \ot \mathcal H_\lambda^*$ the normalized maximally entangled state.
Let $f \colon G \to \mathrm{U}(\mathcal H)$ be a function such that $\frac {d_\lambda}{\abs{G}} \sum_{h \in G} \overline{\chi_\lambda(h)} f(gh) = f(g)$ for all~$g \in G$.
Then, the linear map $W \colon \mathcal H \to \mathcal H_\lambda \ot \mathcal H_\lambda^* \ot \mathcal H$ defined by
\begin{align*}
  W = \frac{d_\lambda}{\abs{G}} \left( \sum_{g \in G} \lambda(g^{-1}) \ot I_{\mathcal H_\lambda^*} \ot f(g) \right) ( \ket{\Phi^+_\lambda} \ot I_{\mathcal H} )
\end{align*}
is an isometry.
Moreover, for every $g \in G$ and any state $\rho$ on $\mathcal H$:
\begin{align*}
  \norm{ W f(g) - ( \lambda(g) \ot I_{\mathcal H_\lambda^*} \ot I_{\mathcal H} ) W }_\rho^2
= \E_{h \in G} \norm{ f(h) f(g) - f(hg) }_\rho^2
\end{align*}
and hence
\begin{align*}
  \norm{ f(g) - W^\dagger ( \lambda(g) \ot I_{\mathcal H_\lambda^*} \ot I_{\mathcal H} ) W }_\rho^2
\leq \E_{h \in G} \norm{ f(h) f(g) - f(hg) }_\rho^2.
\end{align*}
\end{theorem}
\begin{proof}
By the Peter--Weyl theorem, the representation~$R$ decomposes as $\ell^2(G) \cong \bigoplus_{\lambda \in \Lambda} \mathcal H_\lambda \ot \mathcal H_\lambda^*$, where $\Lambda$ is a complete set of pairwise-inequivalent irreducible unitary representations of~$G$; we use the convention that $R(g)$ corresponds to the action $\lambda(g)\otimes I_{\mathcal H_\lambda^*}$ in each summand.
Then, $P_\lambda = \frac{d_\lambda}{\abs{G}} \sum_{g \in G} \overline{\chi_\lambda(g)} R(g)$ is the orthogonal projection on the summand $\mathcal H_\lambda \ot \mathcal H_\lambda^*$.
If we let $V$ denote the isometry from \cref{thm:compGH}, then
\begin{align*}
  (P_\lambda \ot I_\mathcal H) V
&= \frac{d_\lambda}{\abs{G}^{3/2}} \sum_{g, h\in G} \overline{\chi_\lambda(g)} \ket{h g^{-1}} \ot f(h) \\
&= \frac1{\sqrt{\abs{G}}} \sum_{g \in G} \ket{g} \ot \frac{d_\lambda}{\abs{G}} \sum_{h\in G} \overline{\chi_\lambda(g^{-1}h)} f(h)
= V,
\end{align*}
where we used the assumption on the approximate representation in the last step.
Thus the range of the isometry is exactly contained in the $\lambda$-isotypical subspace, which can be identified with $\mathcal H_\lambda \ot \mathcal H_\lambda^* \ot \mathcal H$.
We claim that this yields the desired formula for~$W$.
Indeed, the basis vector~$\ket e \in \ell^2(G)$ corresponding to the identity element of the group can be written as $\ket e \cong \bigoplus_{\lambda \in \Lambda} \frac{d_\lambda}{\sqrt{\abs{G}}} \ket{\Phi^+_\lambda}$, hence $\ket g \cong \bigoplus_{\lambda \in \Lambda} \frac{d_\lambda}{\sqrt{\abs{G}}} ( \lambda(g^{-1}) \ot I_{\mathcal H_\lambda^*} ) \ket{\Phi^+_\lambda}$, and thus we recover the following formula for the isometry in the Fourier basis (cf.\ \cite{vidicknotes}):
\begin{align*}
    V \cong \sum_{g \in G} \bigoplus_{\lambda \in \Lambda} \frac{d_\lambda}{\abs{G}} ( \lambda(g^{-1}) \ot I_{\mathcal H_\lambda^*} \ot I_{\mathcal H} ) ( \ket{\Phi^+_\lambda} \ot f(g) ).
\end{align*}
Since $(P_\lambda \ot I_{\mathcal H}) V = V$, only one summand contributes and we obtain the desired claim from \cref{thm:compGH}.
\end{proof}

By \cref{lem:efficient_V}, the isometry \(V\) can be implemented efficiently whenever the controlled approximate representation \(U_f\) can be implemented efficiently and the superposition over all group elements can be prepared efficiently.
The additional step required to obtain \(W\) is the restriction to the \(\lambda\)-isotypical component.
Because $(P_\lambda \ot I) V = V$, no projection is needed: applying the quantum Fourier transform for the group $G$ will always yield the label $\lambda$, which can be simply discarded.
Accordingly:

\begin{lemma}\label{lem:effGHspecifiv}
    The isometry \(W\) in \cref{thm:effGH} can be implemented by the composition of the following subroutines:
    \begin{enumerate}[noitemsep]
        \item Add a register with Hilbert space \(\ell^2(G)\) in the uniform superposition: \( \frac{1}{\sqrt{\abs{G}}} \sum_{g \in G} \ket{g}\).
        \item Apply the controlled approximate representation: \(U_f(\ket{g} \otimes \ket{\psi}) = \ket{g} \otimes f(g)\ket{\psi}\).
        \item Apply the group quantum Fourier transform on the register $\ell^2(G)$ and discard the label denoting the irreducible representation (or measure it; the result will always be $\lambda$).
        The remaining two registers correspond to $\mathcal H_\lambda \otimes \mathcal H_\lambda^*$.
    \end{enumerate}
    In particular, \(W\) can be implemented by a polynomial-time algorithm if this is the case for these subroutines.
\end{lemma}

Now consider the $n$-qubit Weyl--Heisenberg group~$W_n$, which is generated by the Pauli operators~$\sigma_X$ and~$\sigma_Z$ on each of the $n$ qubits.
That is, $W_n = \{ \pm \sigma_X(a)\sigma_Z(b) : a,b\in\{0,1\}^n\}$, a group of order $2^{2n+1}$.
If we apply \cref{thm:effGH} with $\lambda \colon W_n \to \mathrm{U}((\C^2)^{\ot n})$ the defining representation, i.e., $\lambda(P) = P$, then we obtain the following corollary of \cref{thm:effGH}:

\begin{theorem}\label{thm:compWH}
  Let $f \colon W_n\to \mathrm U(\mathcal H)$ be any function with $f(-P)=-f(P)$ for every $P \in W_n$.
  Then there exists an explicit isometry $W \colon \mathcal H \to (\C^2)^{\ot n} \ot (\C^2)^{\ot n} \ot \mathcal H$, namely
  \begin{align*}
    W = \frac1{2^{n+1}} \left( \sum_{P \in W_n} P^\dagger \ot I_{2^n} \ot f(P) \right) ( \ket{\Phi^+} \ot I_{\mathcal H} ),
  \end{align*}
  such that the following holds for every quantum state $\rho$ on $\mathcal H$ and for every $P \in W_n$:
\begin{align*}
  \norm{ f(P) - W^\dagger ( P \ot I_{2^n} \ot I_{\mathcal H} ) W }_\rho^2
\leq \E_{Q \in W_n} \norm{ f(Q) f(P) - f(QP) }_\rho^2.
\end{align*}
Moreover, this isometry is efficient whenever $U_f$ is efficient.
\end{theorem}

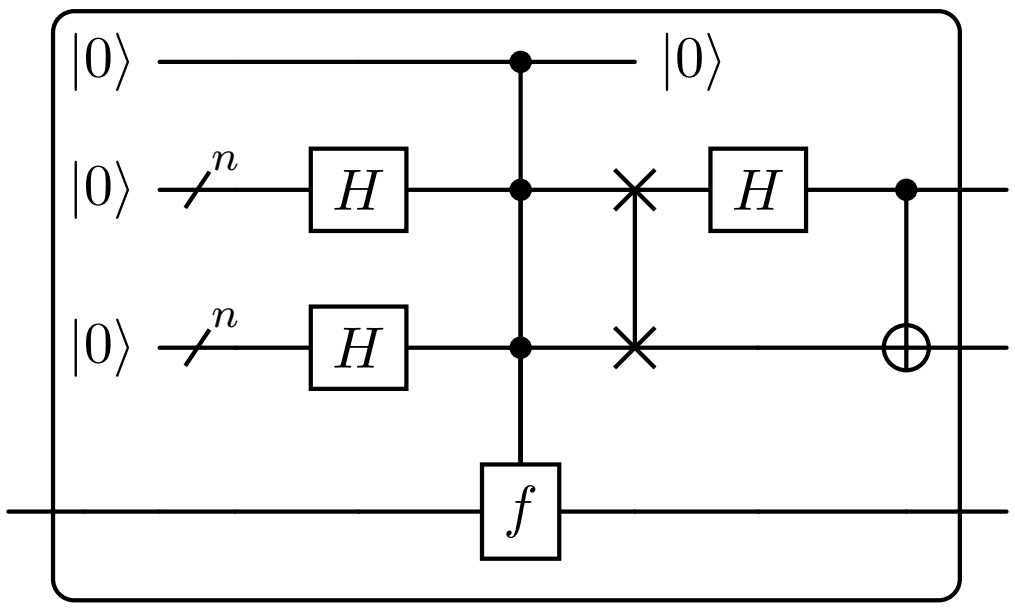
\begin{figure}[t]
\centering
\begin{quantikz}[wire types={q, q, q}, classical gap=0.03cm]
  & \wireoverride{n} \gategroup[4,steps=8,style={rounded corners, inner xsep=2pt},background,label style={label position=below,anchor=north,yshift=-0.2cm}]{} & \wireoverride{n} \lstick{$\ket0$} & & & \ctrl{3} & \rstick{$\ket0$} \\
  & \wireoverride{n} & \wireoverride{n} \lstick{$\ket0$} & \qwbundle{n} & \gate{H} & \ctrl{2} & \swap{1} & \gate{H} & \ctrl{1} & \\
  & \wireoverride{n} & \wireoverride{n} \lstick{$\ket0$} & \qwbundle{n} & \gate{H} & \ctrl{1} & \targX{} & & \targ{} & \\
  & & & & & \gate{f} & & & &
\end{quantikz}
\caption{Circuit implementing the isometry $W$ in \cref{thm:compWH} for a general approximate representation. We denote by the controlled-$f$ gate the unitary~$U_f$, which is controlled on three registers that jointly encode an element of the Weyl--Heisenberg group:
the sign qubit (initialized in the zero state) and two $n$-qubit registers (initialized in uniform superpositions) indicating the Pauli X and Z components, respectively.}
\label{fig:implement-isometry-general}
\end{figure}

\noindent
Note that the formula for the isometry in \cref{thm:compWH} is simply the $n$-qubit generalization of the one in \cite[Ex.~13]{vidicknotes}.
To see that it can be implemented efficiently whenever $U_f$ is efficient, note that, using $f(-P) = -f(P)$, we have
\begin{align*}
  W
&= \frac1{2^n} \left( \sum_{a, b \in \{0,1\}^n} \sigma_Z(b) \sigma_X(a) \ot I_{2^n} \ot f(\sigma_X(a) \sigma_Z(b) ) \right) ( \ket{\Phi^+} \ot I_{\mathcal H} ) \\
&= \left( B^{\ot n} \ot I_{\mathcal H} \right) \left( \frac1{2^n} \sum_{a, b \in \{0,1\}^n} \ket{a,b} \ot f(\sigma_X(a) \sigma_Z(b)) \right),
\end{align*}
where the unitary $B = \mathrm{CNOT} (H \ot I) \mathrm{SWAP}$ implements the basis change between the two-qubit computational basis and the Bell basis states (with the above ordering of Pauli X and Z).
The above can be implemented by a three-step procedure: prepare a uniform superposition over~$\ket{a,b}$, apply the controlled representation for $\sigma_X(a) \sigma_Z(b)$ (i.e., with the sign bit set to zero), and finally apply the Bell basis change~$B$ to each pair of qubits between the first and second registers. See \cref{fig:implement-isometry-general}.

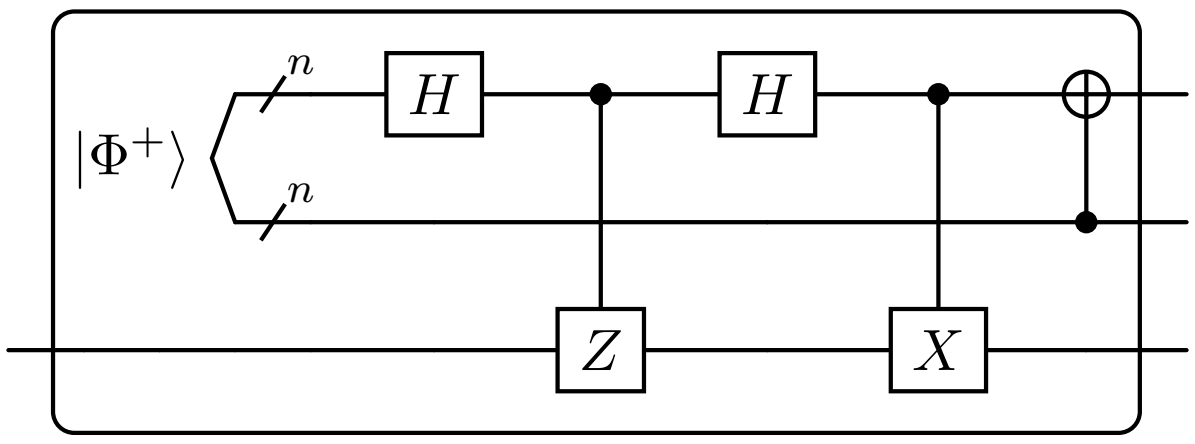
\begin{figure}[t]
\centering
\begin{quantikz}[wire types={q, q, q}, classical gap=0.03cm]
  & \wireoverride{n} \gategroup[3,steps=9,style={rounded corners, inner xsep=2pt},background,label style={label position=below,anchor=north,yshift=-0.2cm}]{}
    & \wireoverride{n} & \wireoverride{n} \makeebit[angle=-20]{$\ket{\Phi^+}$} & \qwbundle{n} & \gate{H} & \ctrl{2} & \gate{H} & \ctrl{2} & \targ{} & \\
  & \wireoverride{n}
    & \wireoverride{n} & \wireoverride{n} & \qwbundle{n} & & & & & \ctrl{-1} & \\
  & & & & & & \gate{Z} & & \gate{X} & &
\end{quantikz}
\caption{Circuit implementing the isometry $W$ in \cref{thm:compWH} in the special case that the approximate representation takes the form $f(\sigma_X(a)\sigma_Z(b))=X(a)Z(b)$.
Similarly to \cref{fig:implement-isometry-general}, we denote the controlled unitary $\sum_a \ket a \bra a \ot X(a)$ by a controlled-X gate, and similarly for Z.
This circuit was derived in \cite[\S{}5.1]{broadbent2025classical}. It can be obtained from \cref{fig:implement-isometry-general} by using well-known circuit identities.}
\label{fig:implement-isometry}
\end{figure}

When $f(\sigma_X(a)\sigma_Z(b))=X(a)Z(b)$ for binary observables $X(a)$ and $Z(b)$, which is common in self-testing applications, the isometry can also be written as follows:
\begin{align*}
W &= \frac1{2^n} \left( \sum_{a, b \in \{0,1\}^n} \sigma_Z(b) \sigma_X(a) \ot I_{2^n} \ot X(a) Z(b) \right) ( \ket{\Phi^+} \ot I_{\mathcal H} ) \\
  &=\frac1{\sqrt{2^{3n}}} \sum_{a, b, c \in \{0,1\}^n} (-1)^{b\cdot c} \ket{c,c+a} \ot X(a) Z(b) \\
  &= (\mathrm{SWAP} \, \mathrm{CNOT} \ot I_{\mathcal H}) (I \ot U_X) (I \ot H \ot I_{\mathcal H}) (I \ot U_Z) (I \ot H \ot I_{\mathcal H}) (\ket{\Phi^+} \ot I_{\mathcal H}),
\end{align*}
where $U_X = \sum_{a \in \{0,1\}^n} \ket a \bra a \ot X(a)$ and $U_Z = \sum_{b \in \{0,1\}^n} \ket b \bra b \ot Z(b)$.
Thus we recover the circuit derived in \cite[\S{}5.1]{broadbent2025classical} as a special case.
See \cref{fig:implement-isometry}.

